\documentclass[quantum]{quantum-stylesheet}

\bibliography{references.bib}
\begin{document}
\title{Quantum-inspired media data processing}

\author{Daniel J. Spencer\texorpdfstring{{\color{themecolor}\textsuperscript{$\dagger$}}}{*}}
\affiliation{Joint Center for Quantum Information and Computer Science, NIST/University of Maryland, College Park, MD 20742, USA}
\affiliation{Joint Quantum Institute, NIST/University of Maryland, College Park, MD 20742, USA}
\affiliation{Department of Physics, University of Maryland, College Park, MD 20742, USA}
\orcid{0000-0003-1547-2935}
\email{djspence@umd.edu}

\author{Zhi-Yuan Wei \texorpdfstring{(\begin{CJK*}{UTF8}{gbsn}魏志远\end{CJK*})}{}\texorpdfstring{{\color{themecolor}\textsuperscript{$\dagger$}}}{*}}
\affiliation{Joint Center for Quantum Information and Computer Science, NIST/University of Maryland, College Park, MD 20742, USA}
\affiliation{Joint Quantum Institute, NIST/University of Maryland, College Park, MD 20742, USA}
\email{zywei@umd.edu}

\author{Xie-Hang Yu}
\affiliation{Max-Planck-Institut f\"{u}r Quantenoptik, Hans-Kopfermann-Str. 1, 85748 Garching, Germany}

\author{Zidu Liu}
\affiliation{Max-Planck-Institut f\"{u}r Quantenoptik, Hans-Kopfermann-Str. 1, 85748 Garching, Germany}

\author{Alexey V. Gorshkov}
\affiliation{Joint Center for Quantum Information and Computer Science, NIST/University of Maryland, College Park, MD 20742, USA}
\affiliation{Joint Quantum Institute, NIST/University of Maryland, College Park, MD 20742, USA}
\orcid{0000-0003-0509-3421}

\maketitle

\begin{abstract}
    Audio data and video data comprise a vast amount of data and are the input for many tasks including identification, denoising, and various applications in machine learning. Audio and video data are high-dimensional but also highly structured, and are thus prime candidates for compact representations such as tensor networks. In this paper, we investigate the use of matrix product states (MPS), also called tensor trains, and matrix product operators (MPO) as a unified quantum-inspired framework for representing and processing audio and video data, or, collectively, multimedia data. For audio data, we show that the short-time Fourier transform (STFT) admits a more efficient MPS representation compared to a direct amplitude encoding of the audio signal. We then demonstrate the utility of this MPS encoding of short-time Fourier transformed audio data through several useful audio processing tasks, including denoising, audio retrieval, and temporal shift identification using a cross-correlation function. While task-specific classical dimensionality reduction approaches outperform our MPS-based techniques for some tasks like audio retrieval, our approach retains the data in such a way that it can remain encoded and compressed to be used later on for a diverse set of operations. We then consider video data, where we demonstrate low-entanglement MPS encodings, and then we assess the utility of these representations by considering a spatiotemporal shift identification to identify shifts in both space and time between two video samples. Our results establish that tensor network techniques such as MPS are a promising compressed representation of audio and video data for efficient quantum-inspired multimedia processing.
\end{abstract}

\clearpage
\tableofcontents
\clearpage

\section{Introduction}\label{sec:intro}
The processing of audio~\cite{oppenheim2009discrete-time}, image~\cite{gonzalez2018digital}, and video data~\cite{tekalp2015digital}---collectively, \emph{multimedia data}---is a vitally important task in the modern technological ecosystem, which is filled with such data that impact both society and individuals on a daily basis. Audio and video signals are frequently encoded as large arrays that feature a decent amount of structure. Audio signals exhibit correlations across time and across neighboring time and frequency bins when transformed into a time-frequency representation. Video shows spatial correlations within individual frames and temporal correlations across frames. The well-established classical signal processing literature takes advantage of these structures using tools like Fourier transforms, wavelets, predictive coding, and task-specific feature extraction~\cite{oppenheim2009discrete-time,tekalp2015digital}. Different downstream tasks may favor different representations. For example, one encoding designed for retaining overlaps between signals may discard information needed for signal reconstruction. This motivates the primary guiding question of this paper, namely, finding a common compressed representation that remains approximately reversible and also retains enough structure to be able to handle several distinct multimedia processing operations.

In this work, we make use of \emph{tensor networks}~\cite{orus2014practical,cruz2022preparation}, in particular \emph{matrix product states} (MPS, also known as tensor trains)~\cite{ran2020encoding,rudolph2023decomposition,melnikov2023quantum}, to encode audio and video data and to perform useful quantum-inspired processing tasks demonstrating the utility of such a representation. While multimedia consist of audio, image, and video data, image data have received significant attention in the tensor network literature already~\cite{venegas-andraca2003quantum,venegas-andraca2003storing,le2011flexible,zhang2013neqr,caraiman2013image,sang2016quantum,li2016quantum,yao2017quantum,li2019block-based,anand2022quantum,amankwah2022quantum,allegra2025tensor,kiwit2025typical}, so we focus on audio and video data, which have received considerably less attention. After a large array is tensorized into a sequence of smaller indices, an MPS factorizes it into locally connected tensors, and we can control the approximation accuracy and computational cost using the bond dimension dictating the compression of the data. Quantics tensor-train data structures further decompose coordinate axes into binary or other small-dimensional indices~\cite{khoromskij2011quantics}. If the bond dimension $\chi$ required for accurate compression remains small enough as the input data size grows (e.g., $\chi = \bigOh{1}$ or $\chi = \bigOh{\polylog(N)}$), an $N$-element array can be stored using $\bigOh{\chi^2\log{N}}$ parameters instead of $\bigOh{N}$~\cite{verstraete2006matrix}. That is, if $\chi = \bigOh{1}$ or $\chi = \bigOh{\polylog(N)}$, then the memory scales as $\bigOh{\polylog(N)}$. As a result, much of our analysis in this work investigates how $\chi$ scales with $N$. While MPS have their origins in many-body physics, they have also been successfully demonstrated as useful computational tools for large-scale numerics, dimensionality reduction, and machine learning~\cite{cichocki2016tensor,bengua2017efficient,loeschke2024coarse-to-fine}. When encoded as MPS, we can also perform operations on the encoded data while keeping it compressed; the quantics tensor train Fourier transform is one such example of this~\cite{dolgov2012superfast}.

The same formalism also has a quantum interpretation. After normalizing, a classical vector can be interpreted as the amplitudes of a quantum state and an MPS representation of that vector can be prepared by a quantum circuit~\cite{cruz2022preparation,ran2020encoding,rudolph2023decomposition,melnikov2023quantum}. In general, quantum gate counts preparing arbitrary quantum states on $n$ qubits scale exponentially in $n$~\cite{plesch2011quantum-state,poulin2011quantum}. This leads to the so-called \emph{data-loading problem}~\cite{aaronson2015read,cortese2018loading,harrow2020small,jumade2023data,marin-sanchez2023quantum,agliardi2024quantum,miranskyy2024comparing,zhao2026exponential,zhang2026bits,pagni2026scalable}, which is a significant bottleneck in quantum applications for machine learning~\cite{lloyd2013quantum,schuld2014introduction,biamonte2017quantum,dunjko2018machine,perdomo-ortiz2018opportunities,schuld2019quantum,cerezo2022challenges,ramezani2020machine,zaman2023survey,wang2024comprehensive,acampora2025quantum}, chemistry~\cite{lanyon2010towards,cao2019quantum,bauer2020quantum,mcardle2020quantum,motta2021emerging}, fluid dynamics~\cite{lloyd2020quantum,meng2023quantum,su2026quantum}, and finance~\cite{orus2019quantum,bouland2020prospects,herman2023quantum}.  However, there have been various techniques proposed to load arbitrary classical data more efficiently~\cite{zoufal2019quantum,araujo2021divide-and-conquer,gleinig2021efficient,korzekwa2022encoding,bausch2022fast,larose2020robust,wu2023efficient,zhang2024practical,daimon2024quantum,ramacciotti2024simple,li2025adaptive}. Examples include state preparation algorithms~\cite{holmes2020efficient,zhang2021low-depth,zhang2022quantum,marin-sanchez2023quantum,shirakawa2024automatic} for encoding classical vectors and smooth functions, block-encoding algorithms~\cite{martyn2021grand,camps2022fable,camps2022explicit,rattew2022preparing,clader2023quantum,sunderhauf2024block-encoding} for encoding classical matrices, and approximate methods~\cite{zhang2026aqer}. These approaches sometimes rely on things like quantum random access memory (QRAM)~\cite{giovannetti2008quantum}, which appears to be challenging to realize in practice, as well as scalable error correction and fault tolerance, so these approaches are not feasible for near-term applications. It often helps to find certain structural elements of data that can be utilized to make the loading process more efficient, and several previous studies have investigated various approaches for loading specific types of data structures, including audio data~\cite{aher2024audio}, video data~\cite{blekos2022quantum3D,blekos2022quantumdata}, image data~\cite{venegas-andraca2003quantum,venegas-andraca2003storing,le2011flexible,zhang2013neqr,caraiman2013image,sang2016quantum,li2016quantum,yao2017quantum,li2019block-based,anand2022quantum,amankwah2022quantum,allegra2025tensor,kiwit2025typical}, natural language data~\cite{zeng2016quantum,wiebe2019quantum,coecke2020foundations,panahi2020word2ket,meichanetzidis2021quantum,lorenz2023qnlp,meichanetzidis2023grammar-aware,widdows2024quantum,pallavi2025quantum,tangpanitanon2022explainable,su2024language}, financial and time series data~\cite{jumade2023data,moore2025using}, and functions~\cite{iaconis2024quantum,ritter2024quantics,bohun2025entanglement}, as well as for various applications, most notably machine learning~\cite{biamonte2017quantum,liang2020variational,dilip2022data,haug2023quantum}. When the data admits an accurate low bond-dimension representation, tensor networks can be utilized for efficient state preparation, and such methods have been thoroughly studied~\cite{malz2023preparation,tang2026weighted,wei2025state,wei2023efficient,scheer2025renormalization,iaconis2023tensor,shirakawa2023approximate,manabe2025state,wang2025quantum,szoldra2026scalable,green2026quantum,lin2026structured} as a promising method of preparing quantum states on quantum devices.

Quantum representations and algorithms for audio data processing remain relatively underexplored, although several encodings and generative or signal processing methods have been proposed~\cite{uranga2019schrodingerrnn,wang2016qrda,yan2018flexible,itaborai2022quantum}. Video data processing is likewise underexplored, though some approaches for classification~\cite{blekos2022quantumdata,blekos2022quantum3D}, visual tracking~\cite{yu2019quantum}, and moving target segmentation~\cite{liu2023quantum} have been proposed. In the tensor network literature, there has been some work in exploring the encoding, Fourier structure, and conversion into quantum circuits of classical image data~\cite{allegra2025tensor,kiwit2025typical,jobst2024efficient,iaconis2023tensor}. In this work, we explore MPS and MPO representations for both audio and video data. We explore the entanglement entropy properties of MPS-encoded audio and video data and assess the feasibility of encoding these data types using MPS. Then, for each data type, we perform useful quantum-inspired tasks. For audio data, we consider three tasks: denoising, audio retrieval, and a temporal shift identification using cross-correlation. For video data, we consider the task of spatiotemporal shift identification. Throughout, we attempt to make fair comparisons to the competitive classical techniques and qualify the benefits of our tensor network-based approaches.

Although there exist classical techniques (e.g., Fourier transforms, wavelet analysis) that can also be reused across downstream tasks, they preserve different structural properties and make different classes of operations efficient. Our experiments demonstrate that a single MPS representation can support a heterogeneous collection of audio and video processing tasks while retaining substantial compression. Our MPS compression approach is advantageous when the chosen tensorization produces sufficiently small bond dimensions and when the operations of interest preserve this compressibility. Thus, we do not claim that MPS methods should replace the well-established classical audio and video processing techniques that we consider in this work, but we instead identify the regimes in which a reusable compressed computational representation supports a collection of heterogeneous operations. We quantify the power of these representations via, for example, accuracy-memory tradeoffs. Our results also have implications for the loading of multimedia data onto quantum devices; in particular, the multimedia data that remain low-rank throughout a useful processing pipeline are good candidates for efficiently preparable quantum states encoding classical audio and/or video data and subsequent use in a quantum algorithm.

There has been some work in using tensor decompositions for encoding audio data, such as for multichannel audio compression~\cite{wang2013multichannel}, while tensor network models have been applied to audio classification~\cite{reyes2021multi-scale}, tagging~\cite{yang2022neural}, and generative modeling~\cite{uranga2019schrodingerrnn}, as well as quantum neural network-based techniques~\cite{aher2024audio}. Separately, there has been some work in loading audio data into quantum states using more traditional classical data-loading pipelines, such as the quantum representation of digital audio (QRDA)~\cite{wang2016qrda} and flexible representation of quantum audio (FRQA)~\cite{yan2018flexible}. Video data has not received as much attention in the quantum literature. In Ref.~\cite{blekos2022quantum3D}, the authors develop a quantum analog of a 3D convolutional neural network for video classification, and in Ref.~\cite{blekos2022quantumdata}, the authors introduce a quantum-classical hybrid approach for video classification.

The rest of this paper is organized as follows. In~\cref{sec:prelims}, we give some background theory on concepts needed to understand our work, including tensor networks, audio data processing, and video data processing. Then, in~\cref{sec:quantum-inspired-audio-processing}, we present our results on quantum-inspired audio processing. Likewise, in~\cref{sec:quantum-inspired-video-processing}, we present our results for quantum-inspired video processing. We comment on the implications of our results for the data-loading problem in~\cref{sec:data-loading-implications}. Finally, we offer some concluding remarks in~\cref{sec:discussion}.

\section{Preliminaries}\label{sec:prelims}
In this preliminaries section, we give the background needed to understand our results. We begin by providing an introduction to tensor network methods in~\cref{subsec:tn-mps-mpo}. Then, we give an overview of audio data processing in~\cref{subsec:audio-data-background} and of video data processing in~\cref{subsec:video-data-processing}.

\subsection{Tensor networks, matrix product states, and matrix product operators}\label{subsec:tn-mps-mpo}
Tensor networks are a tool that gives a structured representation of high-dimensional arrays by factorizing a large tensor into a collection of lower-rank tensors connected through contracted indices~\cite{orus2014practical,schollwock2011density-matrix,perez-garcia2007matrix}. Tensor networks allow for a controllable amount of compression mediated through the \emph{bond dimension}, where a larger bond dimension allows for more accurate representation of the underlying data but requires more memory and computational cost to manipulate. While tensor networks were first introduced for applications in quantum many-body physics, they have subsequently been expanded to be used for classical low-rank representations of structured, high-dimensional data. Here, we specifically consider matrix product states (MPS).

To encode data into an MPS, we start with a length-$N$ vector $x \in \CC^{N}$. For simplicity, we assume that $N = d^n$, where $n$ is the number of tensor sites we have of local dimension $d$. We map the scalar index $j$ into $n$ base-$d$ digits:
\begin{equation}
    j \leftrightarrow (\sigma_1, \ldots, \sigma_n),\qquad \sigma_i \in \{0, \ldots, d-1\}.
\end{equation}
For example, one possible convention is
\begin{equation}
    j = \defsum{k=1}{n}{\sigma_kd^{n-k}}.
\end{equation}
This reshapes the vector into an order-$n$ tensor: $x_j \to x_{\sigma_1\cdots\sigma_n}$, where for the qubit case (i.e., $d=2$), this is simply binary tensorization. The choice of tensorization and the ordering of the indices affects the properties of the resulting MPS; we compare different orderings in the various applications we consider later on in this work. After we normalize the encoded vector, we can interpret the same object as an amplitude-encoded quantum state:
\begin{equation}
    \ket{x} = \frac{1}{\norm{x}_2}\defsum{\sigma_1, \ldots, \sigma_n}{}{x_{\sigma_1\cdots\sigma_n}\ket{\sigma_1 \cdots \sigma_n}}.
\end{equation}
Even though we will largely be working with classical data in this work, this notation is convenient to work with. Thus, the "quantum state" is simply a normalized representation of the underlying classical data that we are encoding and manipulating. The norm $\norm{x}_2$ can be stored separately and used later to recover the original, unnormalized data. An open-boundary MPS factorizes the coefficient tensor as
\begin{equation}
    x_{\sigma_1 \cdots \sigma_n} = \defsum{\alpha_1, \ldots, \alpha_{n-1}}{}{A_{\alpha_1}^{[1]\sigma_1} A_{\alpha_1\alpha_2}^{[2]\sigma_2} \cdots A_{\alpha_{n-2}\alpha_{n-1}}^{[n-1]\sigma_{n-1}} A_{\alpha_{n-1}}^{[n]\sigma_n}},
\end{equation}
where $A^{[k]} \in \CC^{\chi_{k-1} \times d \times \chi_k}$ is a rank-three tensor at each interior site with one physical index $\sigma_k$ and two virtual indices $\alpha_{k-1}$ and $\alpha_k$. If we define $\chi_k$ as the dimension of the $k\numth$ virtual index and we set $\chi_0 = \chi_n = 1$, then the number of parameters that we must store in classical memory is
\begin{equation}
    N_\mathrm{MPS} = \defsum{k=1}{n}{d\chi_{k-1}\chi_k}.
\end{equation}
If we bound all bond dimensions by some chosen dimension $\chi$, then this becomes $N_\mathrm{MPS} \leq nd\chi^2$. For a fixed $d$ (e.g., $d=2$ for qubits as we consider in this work) and taking $n = \log_d{N}$, we have $N_\mathrm{MPS} = \bigOh{\chi^2\log{N}}$. Contrast this with the $d^n$ parameters that would be required to store the full tensor. For a length-$N$ vector tensorized into $n = \log_d{N}$ sites, the storage cost is then $\bigOh{\chi^2\log{N}}$, which is a substantial compression if the bond dimension grows slowly with $N$ (e.g., constant or polylogarithmically).

Every finite tensor has an exact MPS representation, which we can construct using a sequence of matrix reshaping and singular-value decompositions~\cite{schollwock2011density-matrix,perez-garcia2007matrix,oseledets2011tensor-train}. The bond dimension that we need across a particular cut is determined by the rank of the corresponding matrix unfolding. If the normalized data is bipartitioned after site $k$, it admits a Schmidt decomposition
\begin{equation}
    \ket{x} = \defsum{\alpha=1}{r_k}{s_\alpha^{(k)}\ket{L_\alpha^{(k)}}\ket{R_\alpha^{(k)}}},
\end{equation}
where the left and right Schmidt vectors $\ket{L_\alpha^{(k)}}$ and $\ket{R_\alpha^{(k)}}$ are orthonormal and where the Schmidt coefficients $s_\alpha^{(k)} \geq 0$ satisfy
\begin{equation}
    \defsum{\alpha}{}{\parens*{s_\alpha^{(k)}}^2} = 1.
\end{equation}
The minimal exact MPS bond dimension across this cut is the Schmidt rank $r_k$, where for a system of $n$ sites of local dimension $d$, we have
\begin{equation}
    r_k \leq d^{\min(k,n-k)},
\end{equation}
such that a completely generic tensor requires a maximum bond dimension
\begin{equation}
    \chi_{\max} = d^{\floor*{n/2}}.
\end{equation}
If the data that we are encoding have some amount of structure, though, then the Schmidt rank may be much smaller and we can therefore accurately represent the data using a much smaller bond dimension.

Throughout this work, we calculate the \emph{entanglement entropy} of the resulting MPS encoding our classical data. A small von Neumann entropy alone does not guarantee an efficient MPS representation of the data, where a sufficient condition is that, for some fixed $0 < \alpha < 1$, the R\'{e}nyi entropy grows at most logarithmically in $n$ across every cut. This guarantees approximation to fixed accuracy with bond dimension scaling polynomially in $n$~\cite{verstraete2006matrix,schuch2008entropy}. We restrict the analysis in this work to the von Neumann entropy ($\alpha=1$) as a conventional measure of entanglement that allows for comparison with prior work on classical data encodings~\cite{jobst2024efficient}. We numerically confirmed that the R\'{e}nyi entropy for $\alpha = 0.2, 0.6$ is only modestly higher than the von Neumann entropy, though we do not include those results here as our focus in this work is on von Neumann entropy.

The Schmidt spectrum gives us a natural connection between MPS compressibility and entanglement, where we calculate the bipartite von Neumann entanglement entropy across bond $k$ as
\begin{equation}
    S_k = -\defsum{\alpha}{}{p_\alpha^{(k)}\log_2{p_\alpha^{(k)}}},\qquad p_\alpha^{(k)} = \parens*{s_\alpha^{(k)}}^2,\label{eqn:von-neumann-entropy}
\end{equation}
where $S_k \leq \log_2{\chi_k}$ for an MPS of bond dimension $\chi_k$. Thus, if the entanglement entropy grows slowly as a function of the data size, then we expect that the data can be well-represented by a relatively small MPS. Since we are working with classical data like audio or video data in this work, we do not claim that this entanglement is a fundamental feature of the data, rather it is just a result of the encoding. We will see later how different choices for the tensorization and ordering of the physical indices affect the resulting entanglement entropy.

We mentioned above that the bond dimension dictates the amount of compression we obtain from the MPS. If the Schmidt coefficients are arranged in decreasing order, then truncating a bond to dimension $\chi$ translates to retaining only the $\chi$ largest coefficients. The discarded Schmidt weight is
\begin{equation}
    \epsilon_k^2(\chi) = \defsum{\alpha>\chi}{}{\parens*{s_\alpha^{(k)}}^2}.
\end{equation}
This gives us the best rank-$\chi$ approximation of the corresponding unfolding in Frobenius norm. Sequential singular-value decomposition truncations can therefore be used to give us a compressed MPS with a directly controllable parameter dictating the approximation error~\cite{schollwock2011density-matrix,oseledets2011tensor-train}. Throughout this work, we take the maximum bond dimension $\chi$ as the tunable compression parameter that controls tradeoffs between accuracy and memory.

All of the above discussion dealt with the encoding of classical data vectors into an MPS, but there is an analogous encoding of linear operators called a \emph{matrix product operator} (MPO)~\cite{schollwock2011density-matrix,crosswhite2008finite}. For an operator $O$ acting on $n$ sites, we have
\begin{equation}
    O = \defsum{\substack{\sigma_1, \ldots, \sigma_n\\\tau_1, \ldots, \tau_n}}{}{O_{\sigma_1,\cdots\sigma_n,\tau_1\cdots\tau_n}\ket{\sigma_1\cdots\sigma_n}\bra{\tau_1\cdots\tau_n}},
\end{equation}
and an MPO decomposition takes the form
\begin{equation}
    O_{\boldsymbol{\sigma},\boldsymbol{\tau}} = \defsum{\beta_1,\ldots,\beta_{n-1}}{}{W_{1,\beta_1}^{[1]\sigma_1\tau_1}W_{\beta_1\beta_2}^{[2]\sigma_2\tau_2} \cdots W_{\beta_{n-1},1}^{[n]\sigma_n\tau_n}}.
\end{equation}
Each local MPO tensor has two physical indices, which correspond to the input and output degrees of freedom. If the maximum MPO bond dimension is $D$, then we require $\bigOh{nd^2 D^2}$ storage cost, instead of the $\bigOh{d^{2n}}$ coefficients for the generic, dense operator. For a fixed $d$ and again taking $n = \log_d{N}$, this becomes $\bigOh{D^2\log{N}}$. In this work, we take the local information carrier to be a qubit, so $d = 2$.

We can use MPOs to perform data processing operations on MPS-encoded data directly in the tensor network representation. If we apply an MPO of bond dimension $D$ to an MPS of bond dimension $\chi$, then we produce an MPS whose uncompressed bond dimension is at most $D\chi$, which we can subsequently truncate as we would any other MPS. We can also calculate quantities like norms, overlaps, correlations, and expectation values by contracting tensor networks without needing to reconstruct the full, dense representation.

This gives rise to several \emph{quantum-inspired} processes, where we make use of mathematical descriptions of quantum states, entanglement, and operators, but we work entirely on classical data and without the need for a quantum computer; all calculations are performed on classical computers~\cite{orus2014practical,schollwock2011density-matrix}. However, a benefit of having the classical data encoded into MPS objects is that there exist efficient classical algorithms to compile low-entanglement MPS into quantum circuits for state preparation on a quantum computer~\cite{malz2023preparation,tang2026weighted,wei2025state,wei2023efficient,scheer2025renormalization,jumade2023data,shirakawa2023approximate,manabe2025state,wang2025quantum,szoldra2026scalable,green2026quantum,lin2026structured}. While we focus on quantum-inspired tasks in this work, the readiness of audio and video data encoded into MPS for loading onto a quantum computer is a nice by-product of our analysis.

\subsection{Audio data processing}\label{subsec:audio-data-background}
\begin{figure*}[tb]
    \centering
    \subfloat[]{\includegraphics[width=0.5\linewidth]{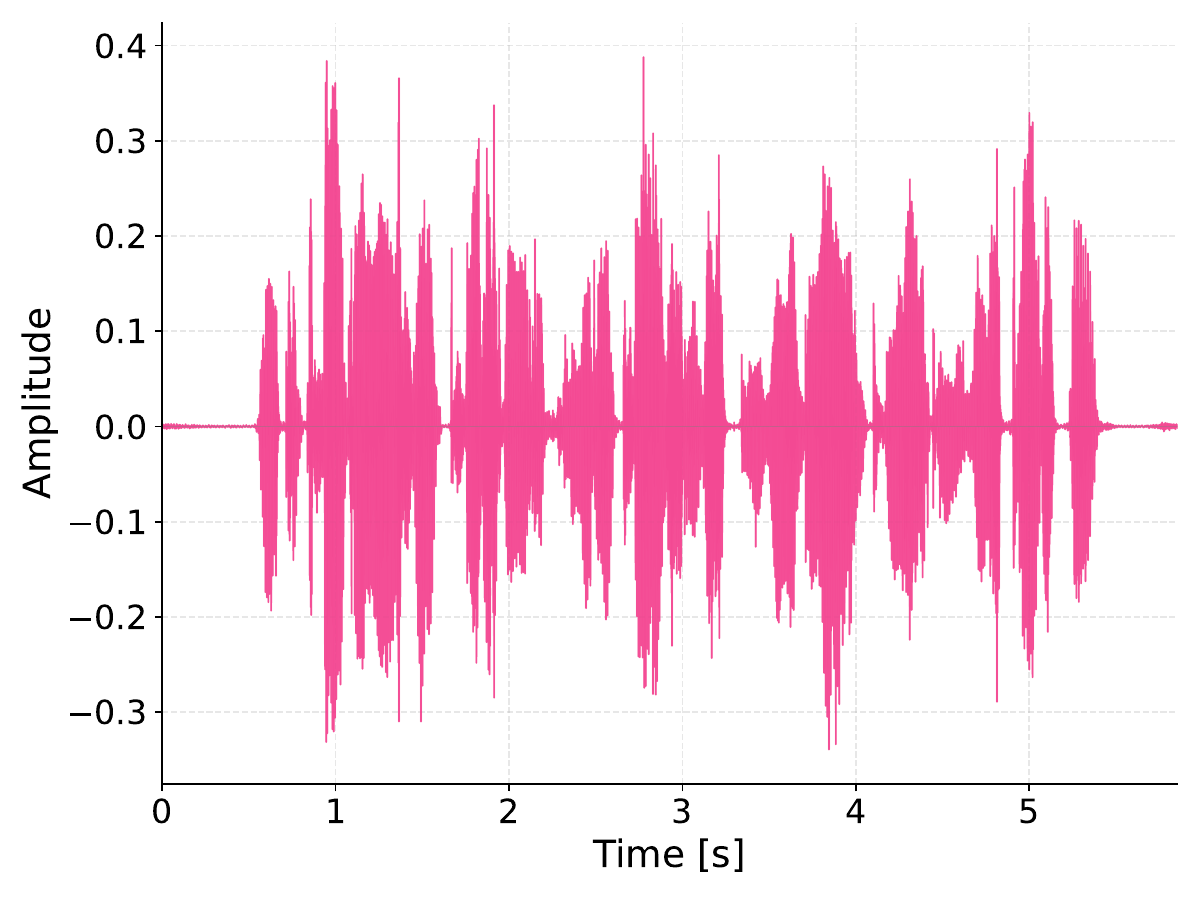}\label{subfig:waveform}}
    \hfill
    \subfloat[]{\includegraphics[width=0.5\linewidth]{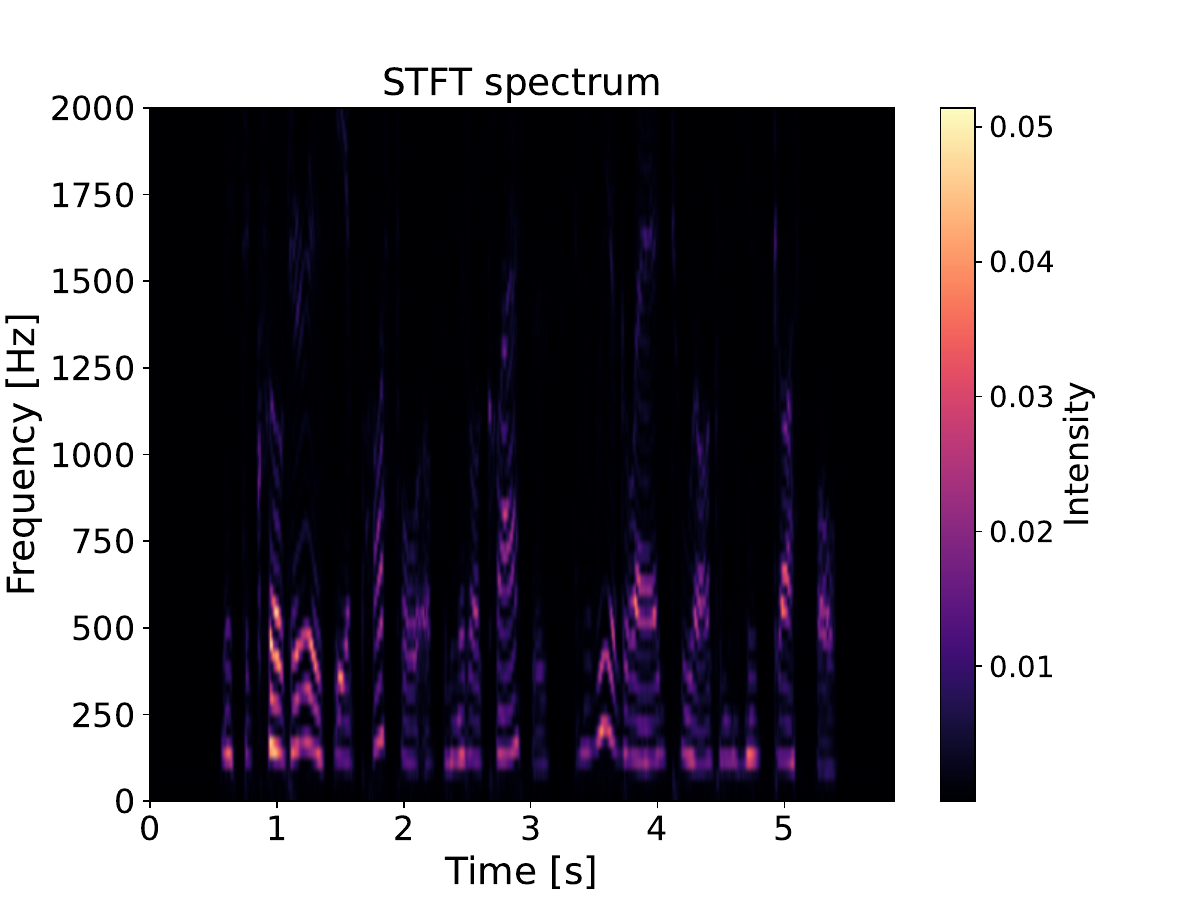}\label{subfig:stft-spectrogram}}
    \caption{(a) A raw waveform of an audio sample from the LibriSpeech~\cite{panayotov2015librispeech} dataset. (b) STFT spectrogram of the same signal.}
    \label{fig:audio-visualization}
\end{figure*}

We now give some basic background on audio data and its representation. In this work, we represent an audio signal as a one dimensional (1D) time series, which is just a real-valued vector $x[t] = (x[0], x[1], \ldots, x[L-1]) \in \RR^L$. Here, $x[t]$ is the \emph{amplitude} of the analog signal sampled at discrete time step $t$, where the analog signal is \emph{digitized} to the nearest value in a range of digital steps. See~\cref{subfig:waveform} for an example of a 1D time series waveform of an audio signal. We sample the signal at a fixed rate $f_s$. Common sampling rates include 16 kHz for speech recognition applications, 44.1 kHz for CD audio, and 48 kHz for video/audio pipelines. For a sampling rate of $f_s = 44.1$ kHz and a duration of 60 s, this gives us $L = 44,\!100 \text{ Hz} \times 60 \text{ s} \approx 2.65 \times 10^6$ samples. Thus, audio signals are often quite large and can become computationally intensive to work with unless further processing of the raw signals is done.

A Fourier transform gives us a \emph{frequency representation}, most commonly a \emph{spectrogram}. A spectrogram presents the frequency domain on the vertical axis, the time domain on the horizontal axis, and the intensity or amplitude along a color scale. A Fourier transform, however, does not retain information about when individual spectral components occur, so instead we make use of the short-time Fourier transform (STFT)~\cite{allen1977unified}. See, for example, the STFT spectrogram in~\cref{subfig:stft-spectrogram}. The underlying assumption of the STFT is that the spectral content of the signal is approximately stationary over a sufficiently short window. Thus, we can break an audio signal up into many overlapping frames, where we need to define the \emph{window length}, which is the length of time each segment of the total signal is broken up into (e.g., if we use 1024 samples at a 44.1 kHz sampling rate, then each window length is $1024 / (44100 \text{ Hz}) \approx 23 \text{ ms}$) and the \emph{hop length}, the number of samples by which the window advances (e.g., if we use a hop length of 256, then this gives us $(1024-256)/(1024) = 75\%$ overlap). For a real-valued window length $W$, hop length $h$, and a $K$-point discrete Fourier transform with $K \geq W$, we define the STFT as
\begin{equation}
    X[\omega,\tau] = \defsum{r=0}{W-1}{x[r+\tau h]W[r]e^{-2\pi i\omega r/K}},\label{eqn:stft}
\end{equation}
where $\tau = 0, \ldots, T-1$ labels time frames and $\omega$ indexes the $K$ frequency bins of each frame's discrete Fourier transform. For a real-valued signal, the nonnegative frequency coefficients form an array $X \in \CC^{F \times T}$, where $F = \floor*{\frac{K}{2}} + 1$. The retained bins $\omega = 0, \ldots, F-1$ correspond to frequencies $f_\omega = \omega f_s/K$. We control the sampled frequency grid via the parameter $K$; if we choose $K > W$, then we zero-pad each frame and sample its spectrum more densely, but this does not improve its intrinsic frequency resolution. If we retain only complete frames without boundary padding, then for $L \geq W$, the number of frames is
\begin{equation}
    T = 1 + \floor*{\frac{L-W}{h}}.
\end{equation}
When boundary padding is used, $L$ is replaced by the padded signal length, and~\cref{eqn:stft} is understood to act on the padded signal. Thus, $T$ is determined by the signal length, window length, hop length, and boundary convention. For fixed choices of these quantities, if we change $K \geq W$, then we change the frequency sampling within each frame without changing the number of frames.

We can write the complex STFT coefficients as
\begin{equation}
    X[\omega,\tau] = A[\omega,\tau]e^{i\phi[\omega,\tau]},\qquad A[\omega,\tau] = \abs{X[\omega,\tau]},
\end{equation}
where we call $A$ the magnitude spectrogram and can use it to define the power spectrogram as
\begin{equation}
    P[\omega,\tau] = \abs{X[\omega,\tau]}^2 = A[\omega,\tau]^2.
\end{equation}
The quantity $e^{i\phi[\omega,\tau]}$ is the phase factor. With access to both the magnitude and the phase, we can reconstruct the original signal exactly using the inverse STFT, provided that every original sample is covered by a nonzero part of at least one shifted window including at the signal boundaries. The fact that the signal is real-valued makes the negative frequency coefficients redundant through conjugate symmetry, but it does not make the retained phases redundant. Given just the magnitude part of the STFT, we can iteratively estimate the phase using the Griffin-Lim algorithm~\cite{griffin1984signal} and then apply the inverse STFT to obtain a waveform, though recovery of the exact original signal is not guaranteed.

\subsection{Video data processing}\label{subsec:video-data-processing}
Video data are naturally represented as multi-dimensional arrays with strong local and temporal structure. We can represent a grayscale (i.e., a monochannel representation ignoring color) video file as a tensor $V \in \RR^{L \times H \times W}$, where $L$ is the number of frames and $H$ and $W$ are the height and width, respectively, of each frame. The entry $V[t,y,x]$ denotes the pixel intensity at row $y$ and column $x$ in frame $t$. In this work, we work directly with pixel arrays instead of specialized compressed representations to store or transmit video; we seek a fundamental understanding of raw video data encoded as MPS.

Video data commonly exhibit spatial structure within individual frames and temporal structure across frames. Conventional video codecs use these features through intra-frame and inter-frame prediction~\cite{wiegand2003overview}. It is this redundancy and correlation between pixels along both space and time axes that we investigate in this work.

To construct an MPS encoding of video data, we arrange the $N = LWH$ pixel values into a vector and reshape its index into the local indices of the MPS. The choice of index ordering and tensorization determines the encoded relationships between different spatial and temporal features of the MPS representation of the video data, and these choices influence the resulting entanglement across different bonds, which in turn changes the bond dimensions required to faithfully represent the video at a given accuracy. In~\cref{sec:quantum-inspired-video-processing}, we explore different orderings and their implications for the entanglement entropy of the MPS-encoded videos and the downstream quantum-inspired tasks we perform with these MPS representations.

\begin{figure*}[tb]
    \centering
    \subfloat[]{\includegraphics[width=0.33\linewidth]{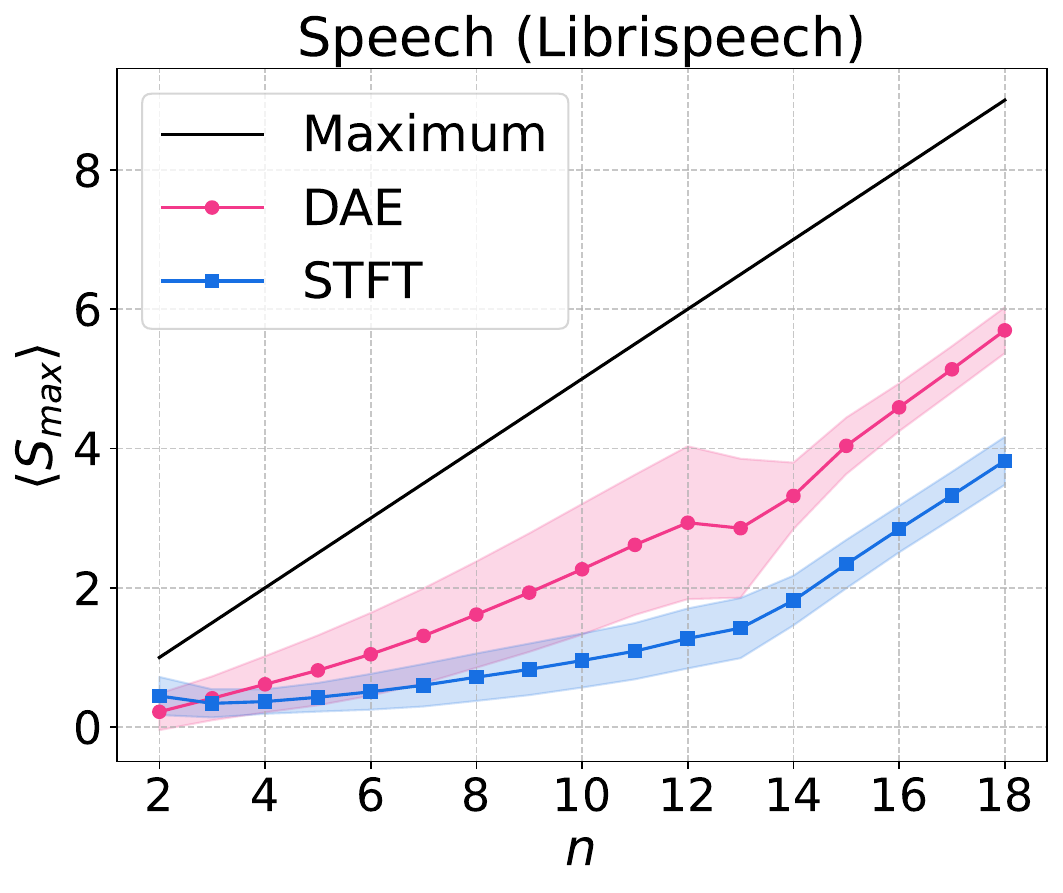}}
    \hfill
    \subfloat[]{\includegraphics[width=0.33\linewidth]{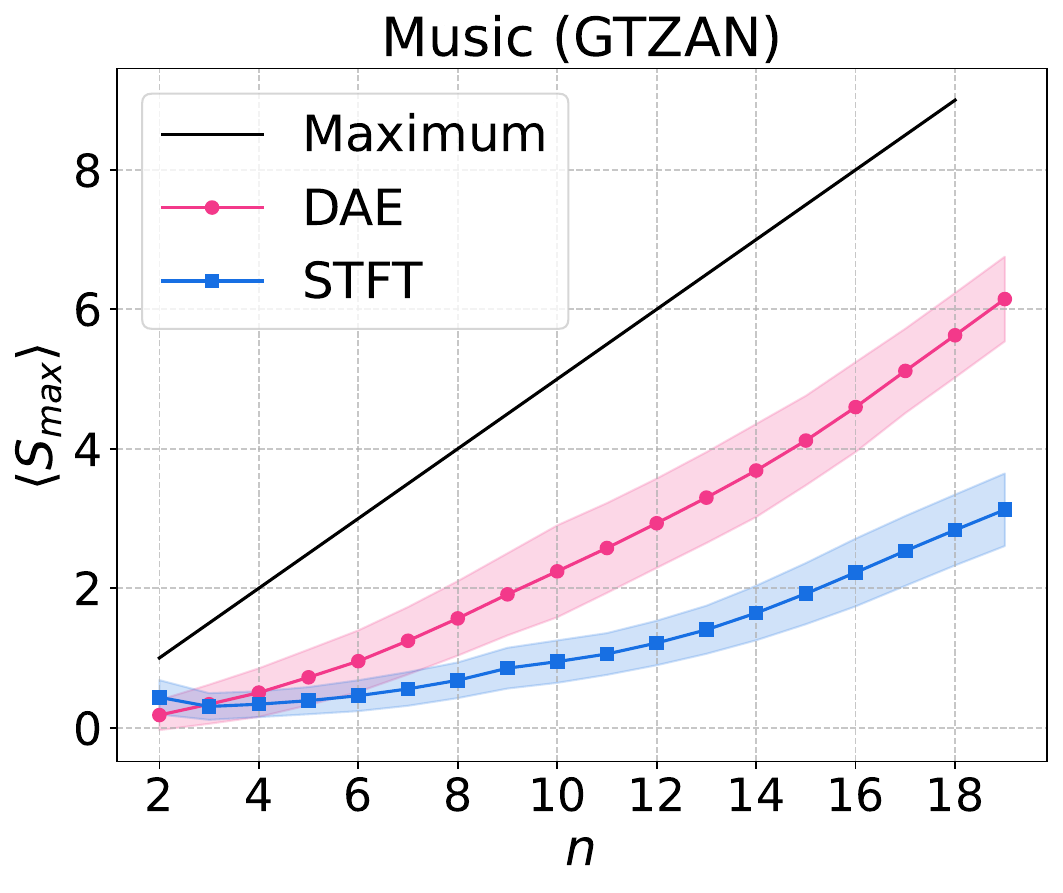}}
    \hfill
    \subfloat[]{\includegraphics[width=0.33\linewidth]{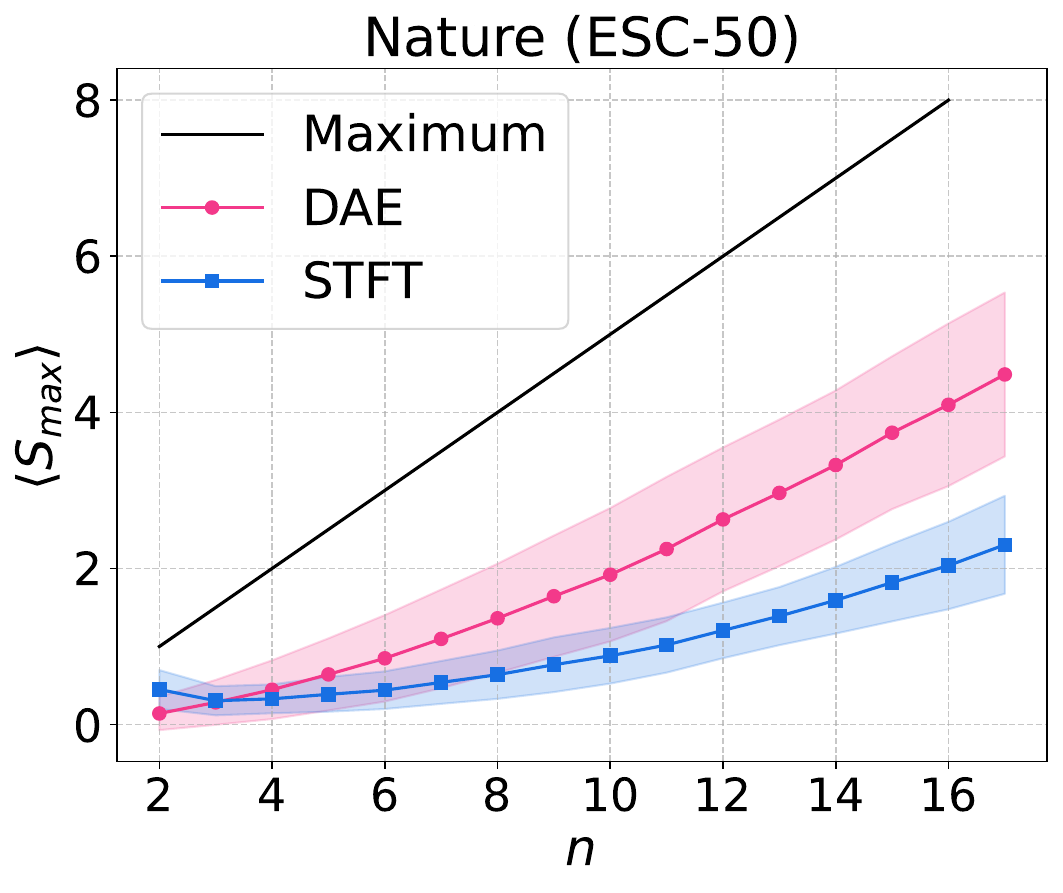}}
    \caption{Entanglement entropy for slices of length $2^n$ of waveforms for several types of audio data using both direct amplitude encoding (DAE) of the raw audio waveforms and encoding the short-time Fourier transform (STFT) of the signal. (a) Natural language speech using the LibriSpeech dataset~\cite{panayotov2015librispeech}, (b) Music using the GTZAN dataset, and (c) Environmental sounds using the ESC-50 dataset~\cite{piczak2015esc}. For each dataset, results were averaged over 500 randomly sampled audio files. For the STFT, a Hann window was used, a window size of $W = \min\{256, L/2\}$ was used with a hop length of $h = W/2$. The STFT magnitude was flattened in row-major order (i.e., consecutive elements of rows are stored next to each other in the vector), and shaded bands denote $\pm 1$ standard deviation.}
    \label{fig:audio-ee-profile-signal-length}
\end{figure*}

\section{Quantum-inspired audio processing}\label{sec:quantum-inspired-audio-processing}
We now explore audio data using tensor network techniques, namely MPS and MPO. We first explore the entanglement entropy properties of audio data encoded into MPS, which sets the stage for the quantum-inspired tasks that we perform on the encoded audio data later on in the section. We also investigate the Fourier spectrum decay of audio data. Then, we consider three quantum-inspired audio processing tasks: spectral gate denoising, audio retrieval, and temporal shift identification using a cross-correlation score.

\subsection{Entanglement properties of audio data}\label{subsec:audio-entanglement}
We begin by investigating how to encode audio data into matrix product states (MPS) and the resulting entanglement entropy of these representations. Recall from~\cref{subsec:audio-data-background} that an audio signal is a length-$L$ vector $x[t] \in \RR^L$, where $t$ indexes time. We assume that $L = 2^n$. We consider two encodings to explore the entanglement entropy: encoding the signal directly into the amplitudes of the MPS, which we call \emph{direct amplitude encoding} (DAE), and encoding the short-time Fourier transform (STFT).

Direct amplitude encoding gives us the normalized state
\begin{equation}
    \ket{x} = \frac{1}{\norm{x}_2}\defsum{t=0}{L-1}{x[t]\ket{t}},
\end{equation}
where the sample index $t$ is decomposed into $n$ binary indices according to the convention that we introduced in~\cref{subsec:tn-mps-mpo}. Note that this encoding retains both the magnitude and sign of the waveform. For the STFT encoding, we first compute the STFT $X[\omega,\tau]$, calculate its magnitude $A[\omega,\tau] = \abs{X[\omega,\tau]}$, and flatten the resulting array into a vector $\vb{a}$, giving us the following state:
\begin{equation}
    \ket{A} = \frac{1}{\norm{A}_F}\defsum{j=0}{FT-1}{a_j\ket{j}}.
\end{equation}
Here, $F$ and $T$ are the number of frequency bins and time frames, respectively. We pad the vector with zeros as needed for binary tensorization, as $F$ and $T$ depend on the STFT parameters that we discussed in~\cref{subsec:audio-data-background}. Note that in this encoding, we discard the phase, however, recall that we can estimate a waveform from the retained magnitude spectrogram by estimating the phase using, for example, the Griffin-Lim algorithm~\cite{griffin1984signal} and then applying the inverse STFT.

For each encoded sample, we calculate the bipartite von Neumann entropy $S_k$ across every internal MPS bond dimension, as defined in~\cref{eqn:von-neumann-entropy}, and we store
\begin{equation}
    S_{\max} = \max_{1 \leq k \leq m-1}{S_k},
\end{equation}
where $m$ is the number of binary sites in the encoding. We then average $S_{\max}$ over all of the audio samples that we consider in the tested dataset. In~\cref{fig:audio-ee-profile-signal-length}, we show how the maximum entanglement entropy scales as a function of the length of the signal. We do this for samples of length $2^n$ for $n \in \{2, 3, \ldots, 18\}$. We do this for three different types of audio data: speech, music, and nature sounds. As can be seen in~\cref{fig:audio-ee-profile-signal-length}, the STFT encoding results in an MPS representation with lower entanglement entropy, though both show an increase with system size.

\begin{figure*}[tb]
    \centering
    \subfloat[]{\includegraphics[width=0.33\linewidth]{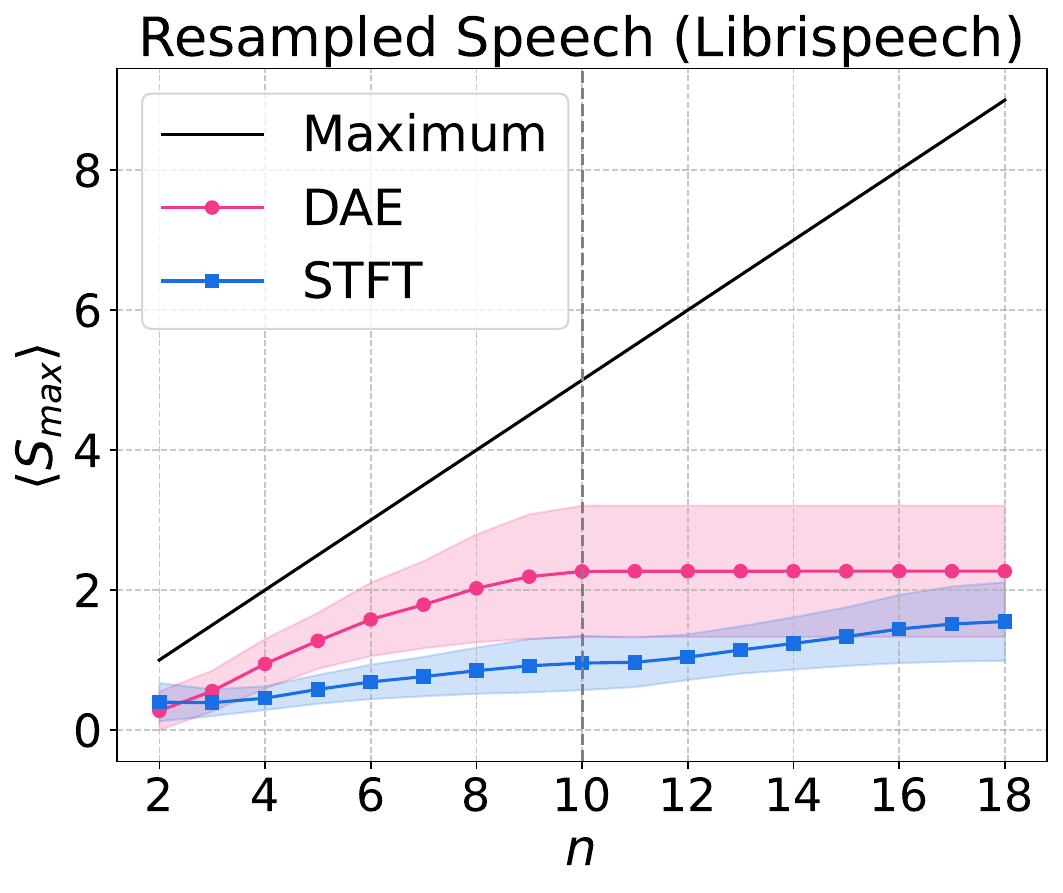}}
    \hfill
    \subfloat[]{\includegraphics[width=0.33\linewidth]{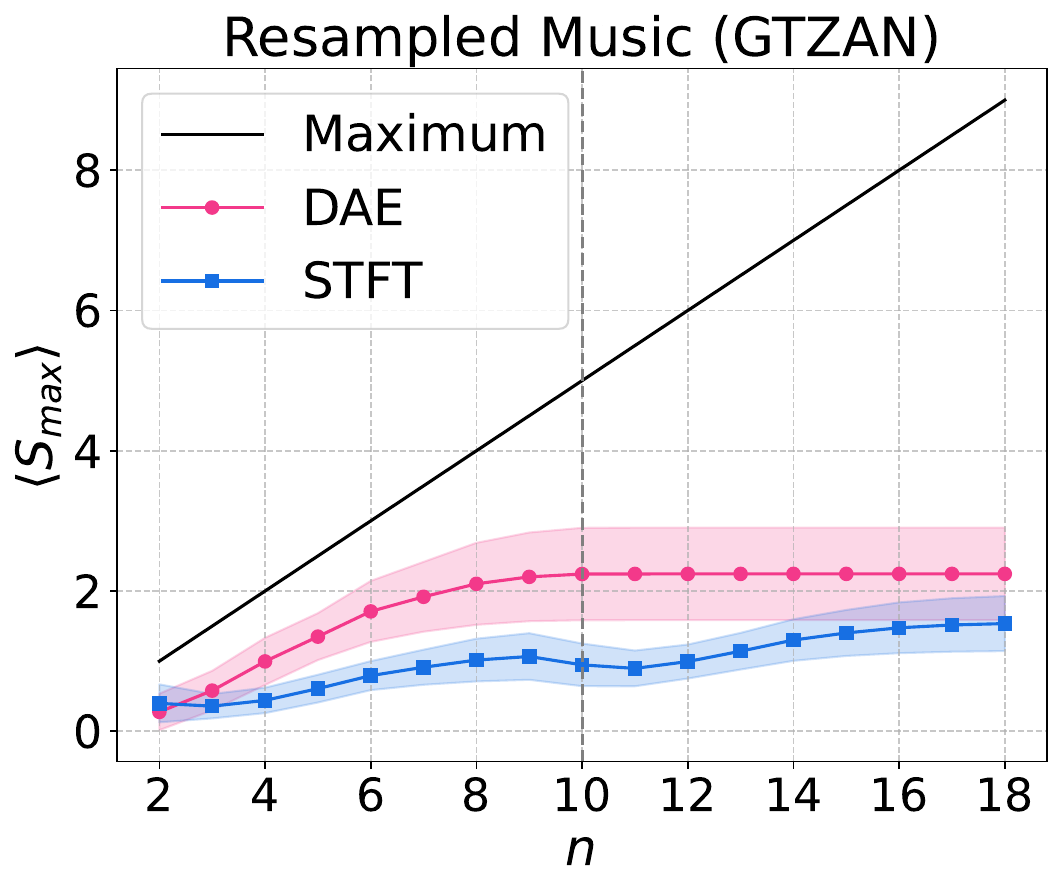}}
    \hfill
    \subfloat[]{\includegraphics[width=0.33\linewidth]{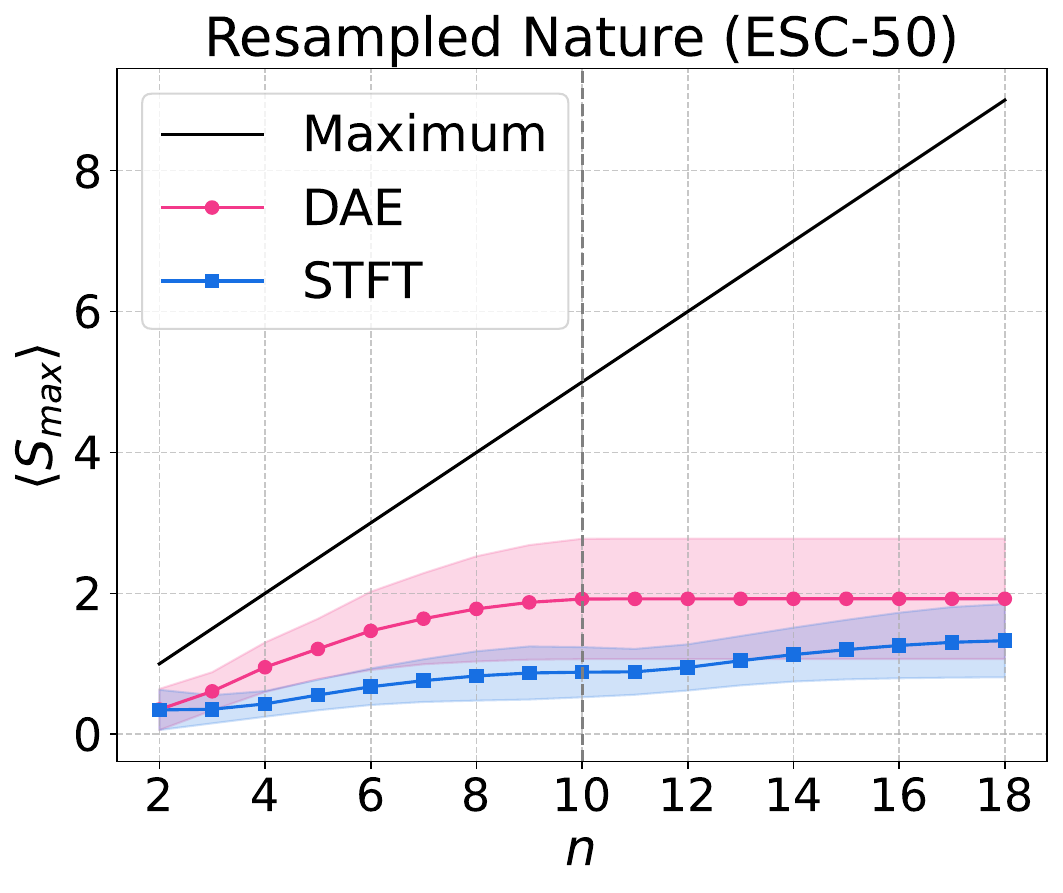}}
    \caption{Entanglement entropy for resampling original audio waveforms of size $2^{10}$ (indicated with vertical, dashed line), where we downsample from $2^{10}$ down to size $2^9$, downsample from $2^{10}$ down to $2^8$, etc., and likewise we upsample from size $2^{10}$ up to size $2^{11}$, from size $2^{10}$ up to size $2^{12}$, etc. The smallest $n$ value we consider in downsampling is $n=2$ and the largest $n$ value we consider in upsampling is $n=18$. We do this using DAE and STFT encoding for (a) Natural language speech using the LibriSpeech dataset~\cite{panayotov2015librispeech}, (b) Music using the GTZAN dataset, and (c) Environmental sounds using the ESC-50 dataset~\cite{piczak2015esc}. The same parameters as in~\cref{fig:audio-ee-profile-signal-length} were used here.}
    \label{fig:entanglement-entropy-resampling}
\end{figure*}

\begin{figure}[tb]
    \centering
    \subfloat[]{\includegraphics[width=0.5\linewidth]{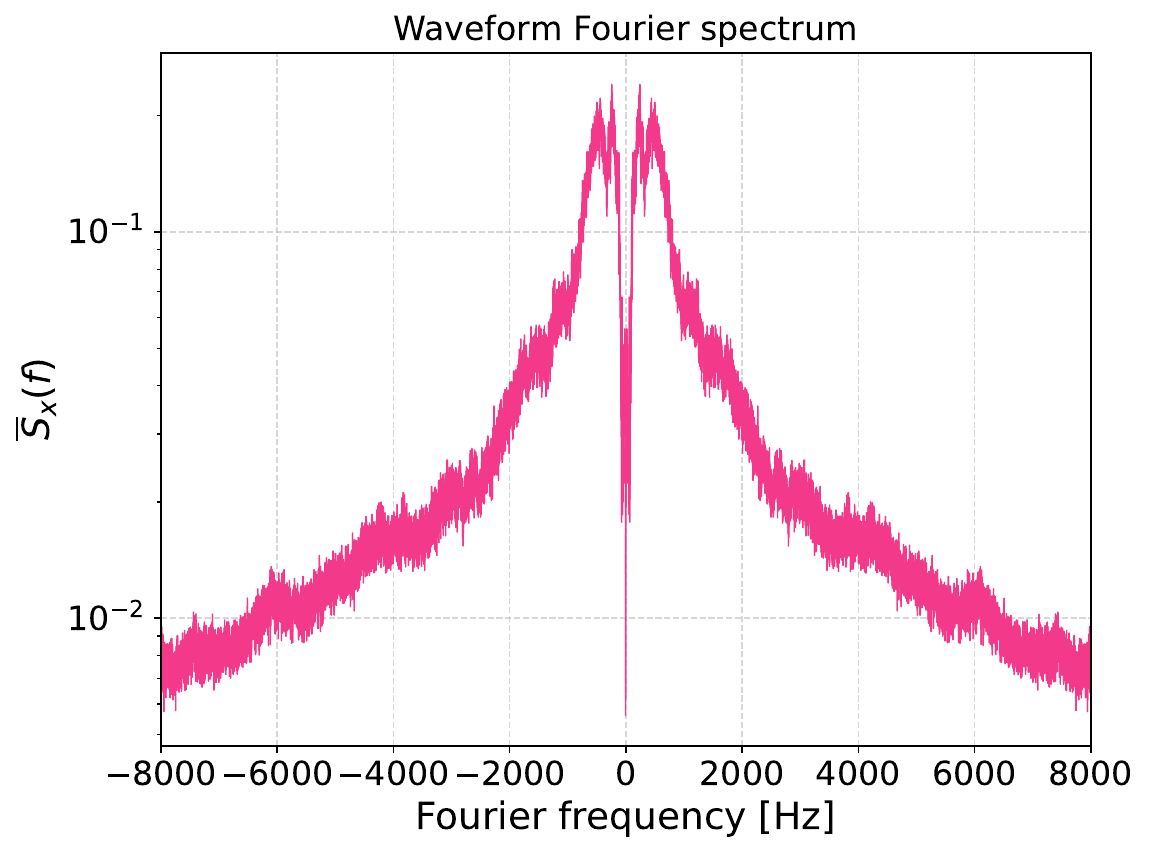}\label{subfig:1d-audio-fourier-spectrum}}
    \hfill
    \subfloat[]{\includegraphics[width=0.5\linewidth]{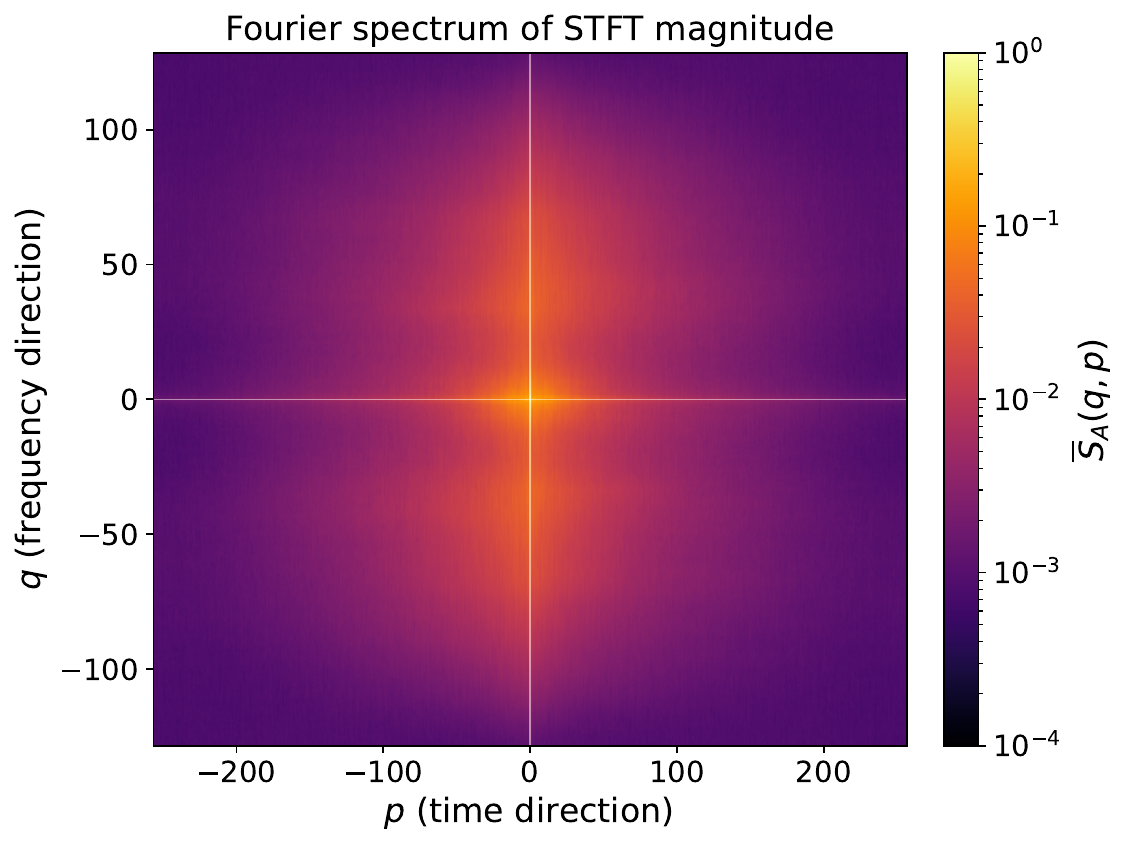}\label{subfig:2d-stft-fourier-spectrum}}
    \hfill
    \subfloat[]{\includegraphics[width=0.6\linewidth]{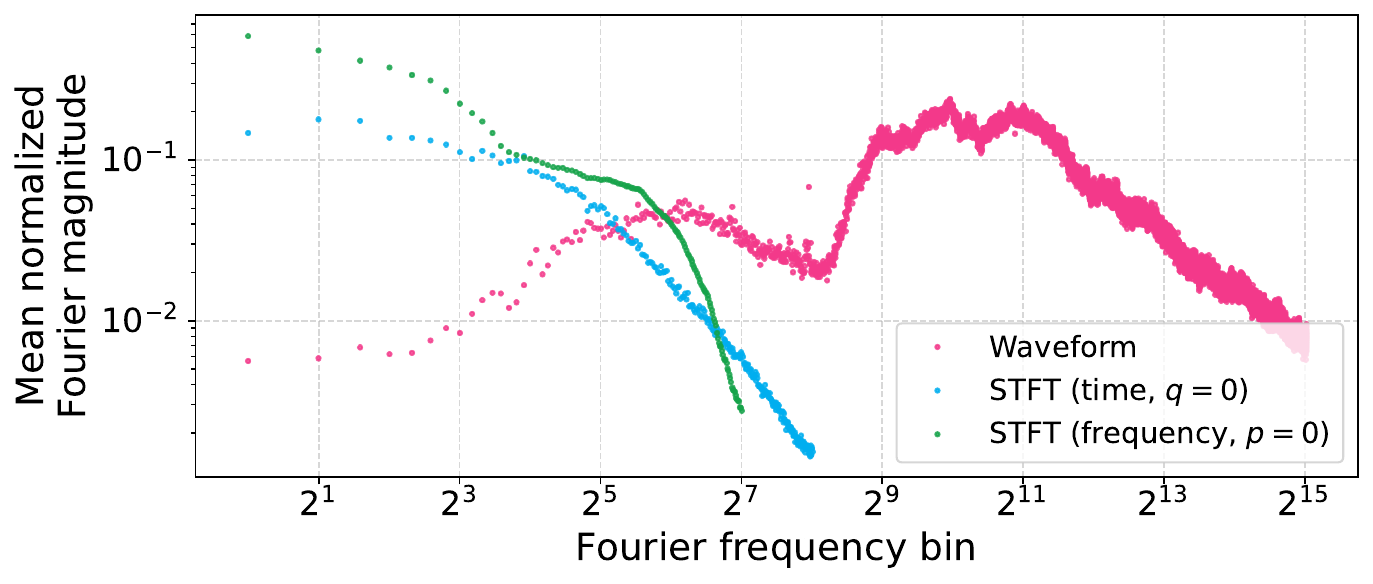}\label{subfig:audio-fourier-decay}}
    \caption{Fourier spectrum analysis of 100 recordings from the LibriSpeech dataset~\cite{panayotov2015librispeech}, using the first $2^{16}$ samples of each recording at $16\ \mathrm{kHz}$. Fourier magnitudes are normalized by their maximum value separately for each recording and representation, then averaged across recordings. (a) Mean normalized Fourier magnitude of the raw waveform, plotted against frequency. (b) Mean normalized magnitude of the two-dimensional Fourier transform of the STFT magnitude spectrogram $A[\omega,\tau]$, with colors indicating magnitude. The STFT uses a Hann window of length 512 and a hop length of 128, yielding 257 frequency bins and 513 time frames, where $p$ and $q$ denote Fourier modes across the time and frequency directions, respectively. (c) Comparison of the waveform spectrum (pink) with the central STFT spectrum profiles $\overline{S}_A(0,p)$ (blue) and $\overline{S}_A(q,0)$ (green). Magnitudes at positive and negative modes of equal absolute index are averaged, and each profile is plotted against its own positive Fourier mode index.}
    \label{fig:audio-fourier-analysis}
\end{figure}

In our second analysis in~\cref{fig:entanglement-entropy-resampling}, we show for the same encodings and the same datasets, that downsampling (i.e., making the audio signal length shorter) decreases the entanglement entropy, while upsampling does not change it. Here, starting from a waveform $x^{(L_0)}$ containing $L_0 = 2^{10}$ samples, we construct a waveform of length $L = 2^n$ using Fourier resampling:
\begin{equation}
    x^{(L)} = \frac{L}{L_0}\mathcal{F}_L^{-1}\mathcal{P}_{L \gets L_0}\mathcal{F}_{L_0}x^{(L_0)},
\end{equation}
where $\mathcal{F}_L$ is the $L$-point discrete Fourier transform and the operator $\mathcal{P}_{L \gets L_0}$ retains the low-frequency coefficients and removes frequencies above the new Nyquist frequency when $L < L_0$, or inserts zero coefficients at additional frequencies when $L > L_0$. We call these operations downsampling and upsampling, respectively. We again find that the STFT encoding yields a lower entanglement entropy compared to the direct amplitude encoding. We also find that downsampling reduces the observed entanglement entropy, while under upsampling, the direct amplitude-encoding entropy approximately saturates while the STFT encoding entropy shows a modest increase over the tested range.

\subsection{Fourier spectrum decay of audio data}\label{subsec:audio-fourier-decay}
We now investigate the Fourier structure of audio data, which complements the entanglement entropy analysis that we did in the previous subsection. We do so in analogy with the Fourier analysis done in Ref.~\cite{jobst2024efficient} for image data. We consider 100 randomly sampled recordings from the LibriSpeech dataset~\cite{panayotov2015librispeech}, where we retain the first $L = 2^{16}$ samples of each recording at $f_s = 16\ \mathrm{kHz}$, corresponding to around $4.10\ \mathrm{s}$. We compare the raw waveform $x[t]$ with its STFT magnitude spectrogram $A[\omega,\tau]$, which we obtain by performing an STFT on $x[t]$ using a Hann window of length 512 and a hop length of 128. The resulting STFT has $F = 257$ retained frequency bins and $T = 513$ time frames. For each recording, we calculate the one-dimensional Fourier transform of the waveform (see~\cref{subfig:1d-audio-fourier-spectrum}) and the two-dimensional Fourier transform of its magnitude spectrogram:
\begin{equation}
    F_x(f) = \defsum{t=0}{L-1}{x[t]e^{-2\pi ift/L}},\qquad F_A(q,p) = \defsum{\omega=0}{F-1}{\defsum{\tau=0}{T-1}{A[\omega,\tau]e^{-2\pi i(q\omega/F + p\tau/T)}}}.
\end{equation}
Here, $p$ describes variation across time frames and $q$ describes variation across frequency bins. We normalize the magnitude of each transform by its largest coefficient and then average across recordings, which gives us mean spectra $\overline{S}_x(f)$ and $\overline{S}_A(q,p)$. The averaged two-dimensional spectrum is concentrated near the origin (see~\cref{subfig:2d-stft-fourier-spectrum}), and we examine the directional decay through the profiles $\overline{S}_A(0,p)$ and $\overline{S}_A(q,0)$; see~\cref{subfig:audio-fourier-decay}. Both profiles decrease overall with increasing mode index, while the waveform spectrum exhibits a speech-band maximum followed by a decreasing high-frequency tail. The connection to MPS compressibility is that Fourier modes factor across binary coordinate indices, allowing a truncated Fourier expansion to admit a low bond dimension representation~\cite{jobst2024efficient}. The approximation error is controlled by the total squared magnitude of the discarded Fourier coefficients, and concentration of the spectrogram's Fourier energy in only a few modes thus provides a mechanism supporting MPS compression. The concentration that we see in~\cref{fig:audio-fourier-analysis} is consistent with this mechanism and the lower entropies that we observed in~\cref{subsec:audio-entanglement}. This motivates the use of STFT magnitudes for MPS-based audio processing, which we do now in the remainder of this section.

\subsection{Quantum-inspired spectral gate denoising}\label{subsec:qi-spectral-gate-denoising}
We now consider our first quantum-inspired audio processing task, which is one of the most basic signal processing tasks one can do: denoising. We are given a length-$L$ noisy signal
\begin{equation}
    y[t] = x[t] + \eta[t],
\end{equation}
where $t \in [L]_0 \coloneqq \{0,1,\ldots,L-1\}$ and where $x[t] \in \RR^L$ is a fixed, unknown clean speech segment. In our numerical experiments, we take the reference signals to be length-$L$ speech segments from the LibriSpeech dataset~\cite{panayotov2015librispeech}. We generate noisy observations by adding zero-mean white noise, where $\mathbb{E}[\eta[t]] = 0$ and $\mathbb{E}[\eta[t]\eta[t']] = \sigma^2\delta_{tt'}$, where $\sigma^2$ is a constant over each recording and the expectations are taken over noise realizations for a fixed clean signal. The denoising procedure receives only $y[t]$, where the clean reference $x[t]$ is used only to evaluate the reconstruction quality. We estimate the unknown noise level from low-energy frames, assuming that the recording contains intervals in which the speech contribution is sufficiently weak, and we assume that the noise model is known (i.e., uniformly sampled, zero-mean white noise). The spectral gate further exploits the uneven distribution of speech energy across time-frequency bins and the local persistence of many speech components. Our objective is to estimate the reference speech waveform under this corruption model.

To reduce the noise in our audio signal, we make use of a technique called \emph{spectral subtraction}~\cite{boll1979suppression,berouti1979enhancement,sainburg2025domain}. We use spectral subtraction in the time-frequency domain, meaning we make use of the short-time Fourier transform (STFT)~\cite{allen1977unified} from~\cref{subsec:audio-data-background}. For a signal $y[t]$, we calculate its STFT using~\cref{eqn:stft}. As we saw in~\cref{subsec:audio-entanglement}, considering only the magnitude part of the STFT results in MPS encodings that exhibit lower entanglement entropy. This is convenient, as many simple audio processing algorithms only require the magnitude part of the spectrum, where the phase is used at the end to reconstruct the signal. Alternatively, as we have also seen, the phase can be inferred given the magnitude using the Griffin-Lim algorithm~\cite{griffin1984signal}.

After taking the STFT, the transformed signal looks like
\begin{equation}
    Y[\omega,\tau] = X[\omega,\tau] + N[\omega,\tau],
\end{equation}
where $X[\omega,\tau]$ is the STFT of the signal and  $N[\omega,\tau]$ is the STFT of the noise. We define the \emph{power spectrogram} as
\begin{equation}
    P_Y[\omega,\tau] = \abs{Y[\omega,\tau]}^2,
\end{equation}
which will be a useful quantity to work with. Spectral subtraction is implemented using a \emph{denoising gate} where, at each time-frequency bin $(\omega,\tau)$, the gate determines whether the observed spectrum looks like signal-plus-noise, or just noise. If a bin seems to be signal-dominated, then it is retained, but if it seems to be noise-dominated, then it is attenuated. That is, the gate acts as
\begin{equation}
    G[\omega,\tau] \approx
    \begin{cases}
        1, & \text{signal likely present,}\\
        0, & \text{mostly noise}.
    \end{cases}
\end{equation}
Then, we simply apply the gate to the transformed signal $Y[\omega,\tau]$ to get an estimated spectrum $\widehat{X}[\omega,\tau]$, which we invert using the inverse STFT to get an approximation $\widehat{x}[t]$ to the original signal. We spend much of the rest of this section building up the gate $G[\omega,\tau]$.

The first obstacle we must overcome is estimating the noise floor. Assuming our noise is uniform white noise, we can estimate the noise floor by looking at \emph{quiet frames}, that is, the frames in which the signal contribution is absent or sufficiently weak. This can be done at the beginning or end of the audio file, where there is often no signal or at natural pauses. If, however, no such perfectly quiet frames exist, we can estimate the noise floor from the set of quietest frames. That is, we choose the quietest $q\%$ of frames, which we do by ranking them according to their power, and estimate the noise power spectrum as
\begin{equation}
    \widehat{P}_N[\omega] = \frac{1}{\abs{\mathcal{Q}}}\defsum{\tau\in\mathcal{Q}}{}{\abs{Y[\omega,\tau]}^2},\label{eqn:noise-power-estimate}
\end{equation}
where $\mathcal{Q}$ is the set of quietest frames. In our numerics below, we take $q = 10$, so we choose the quietest 10\% of frames. For white noise, the true noise power spectrum is frequency independent; the frequency dependence of this estimate arises from finite-sample fluctuations and any residual signal in the selected frames. This estimate assumes that the noise statistics remain approximately constant over the recording and that the selected frames contain little true signal.

Before implementing the gate, we make a few comments on why white noise provides a nontrivial denoising benchmark. Even though white noise has a constant expected power spectrum, this characterizes an ensemble average, whereas the noise in an individual recording has fluctuating magnitudes across time-frequency bins. Subtracting even the exact expected noise power therefore leaves fluctuations and signal-noise interference terms, and does not generally recover the clean spectrum. The spectral gate takes advantage of the time-frequency structure of the signal, where speech energy is distributed unevenly across frequencies and varies over time, so some bins contain a lot of signal power while others contain mainly noise. Thus, even for a constant noise floor, the gain varies across bins, largely retaining components sufficiently above the floor while attenuating those near it. Thus, our use of white noise provides a controlled setting in which to assess whether the denoising operation can be represented compactly using the toolkit of tensor networks while retaining signal reconstruction quality.

With this stated, and now with the noise power spectral density estimated, we can implement the spectral gate $G[\omega,\tau]$. A simple gate is based on a threshold and is called a \emph{hard} spectral gate. Choosing the threshold as $T[\omega] = \lambda\widehat{P}_N[\omega]$, where $\lambda > 1$, we define the spectral gate as a \emph{gain} function
\begin{equation}
    G[\omega,\tau] =
    \begin{cases}
        1, & P_Y[\omega,\tau] > T[\omega],\\
        G_{\min}, & P_Y[\omega,\tau] \leq T[\omega],
    \end{cases}
\end{equation}
where $G_{\min}$ is a small, positive floor that we choose (e.g., 0.01). However, abrupt changes in the gain across time-frequency bins can produce isolated tonal artifacts, commonly called musical noise~\cite{berouti1979enhancement}. A nonzero gain floor and subsequent smoothing can reduce these artifacts. Alternatively, we can opt for a \emph{soft spectral gate}. While the hard gate acted as an on/off switch for specific frames, the soft gate acts continuously. One way to do this is to construct a raw gain function as
\begin{equation}
    G_{\mathrm{raw}}[\omega,\tau] = 1 -\alpha\frac{\widehat{P}_N[\omega]}{P_Y[\omega,\tau] + \epsilon},
\end{equation}
where $\alpha \geq 1$ is called the \emph{over-subtraction parameter} and where $\epsilon$ is a small, positive regularization parameter that prevents dividing by zero where we have $P_Y[\omega,\tau] = 0$. $\alpha$ controls how aggressively we subtract the noise from the signal. If $\alpha > 1$, then we subtract \emph{more} than the estimated noise floor. Intuitively, a larger value for $\alpha$ removes more noise, but could also suppress weaker signals or make the signal sound muffled. Alternatively, a smaller value for $\alpha$ preserves the signal better, but could leave some static noise left over.

Next, we \emph{clip} the raw gain, where the clipping function is defined as
\begin{equation}
    \mathrm{clip}(z,a,b) =
    \begin{cases}
        a, & z < a,\\
        z, & a \leq z \leq b,\\
        b, & z > b.
    \end{cases}
\end{equation}
We clip the gain function as $G[\omega,\tau] = \mathrm{clip}(G_{\mathrm{raw}}[\omega,\tau], G_{\min}, 1)$, that is, we force the gain to lie between $G_{\min}$ and 1, where $G_{\min}$ can be chosen as discussed above for the hard gate. We upper bound the gain by 1 because anything greater than 1 would simply amplify the signal, which is not what we are trying to do; we are trying to suppress noise. We lower bound the gain by $G_{\min} > 0$.

After clipping, the final modification to the gain that we make is to \emph{smoothen} it. This further suppresses the musical noise that may be left over from the raw gain. We do this by defining the smooth gain as
\begin{equation}
    G_{\mathrm{smooth}}[\omega,\tau] = \defsum{\omega',\tau'}{}{H[\omega-\omega', \tau-\tau']G[\omega',\tau']},\label{eqn:smooth-gain}
\end{equation}
where $H$ is the smoothing function. A common choice is Gaussian smoothing:
\begin{equation}
    H[\omega,\tau] \propto \exp{\parens*{-\frac{\omega^2}{2\sigma_\omega^2} - \frac{\tau^2}{2\sigma_\tau^2}}},
\end{equation}
where we can choose $\sigma_\omega$ and $\sigma_\tau$, which specify the smoothing widths in frequency and time, respectively; we take $\sigma_\omega = 1$ and $\sigma_\tau = 2$ in our numerical experiments below. We normalize the smoothing function $H$ to have unit sum, so~\cref{eqn:smooth-gain} replaces each gain value by a weighted average of neighboring values in time and frequency. This reduces abrupt variations in attenuation and can suppress musical-noise artifacts~\cite{sainburg2025domain}. Thus, we now take the gain function to be $G[\omega,\tau] \gets G_{\mathrm{smooth}}[\omega,\tau]$ and we apply it to the STFT of the signal to obtain
\begin{equation}
    \widehat{X}[\omega,\tau] = G[\omega,\tau]Y[\omega,\tau].\label{eqn:mask-application}
\end{equation}
Inverting this using an inverse STFT then gives us an estimate for the original signal:
\begin{equation}
    x[t] \approx \widehat{x}[t] = \mathrm{ISTFT}(\widehat{X}).
\end{equation}

The next step is to cast the pipeline that we developed above into the language of MPS and MPO. That is, we encode $A[\omega,\tau] = \abs{Y[\omega,\tau]}$ as an MPS using the approach that we developed in~\cref{subsec:audio-entanglement} and we write $G[\omega,\tau]$ as an MPO. Written this way, the actual application of the denoising gate in~\cref{eqn:mask-application} becomes a compressed MPO/MPS calculation, which is where we expect a savings in memory. First, we denote the magnitude of the STFT of the signal as $A \in \RR^{F \times T}$, where $F$ is the number of frequency bins and $T$ is the number of time frames. Thus, the STFT magnitude has $N = FT$ entries; we take $N$ to be the parameter measuring the system size, so understanding how the required memory scales as a function of $N$ is our primary figure of merit.

While we can encode the one-dimensional raw audio signal $y[t]$ directly into the amplitudes of a quantum state, with the STFT, which is two-dimensional, we must consider the \emph{ordering} when collapsing it to a one-dimensional quantum state vector. There are two orderings that we consider: a simple \emph{row-major flattening} and a \emph{quantics-style interleaving}~\cite{khoromskij2011quantics}. Thus, starting from the indices $(\omega,\tau)$, we must determine a map
\begin{equation}
    (\omega,\tau) \longleftrightarrow i \longleftrightarrow (s_1, s_2, \ldots, s_n),
\end{equation}
where $s_k \in \{0,1\}$, $n$ is the number of binary tensor sites, and the row-major and quantics orderings are two well-known choices. For row-major ordering, we take $n = n_\mathrm{row}$ and we flatten $A \in \RR^{F \times T}_{\geq 0}$ as
\begin{equation}
    a_i = A[\omega,\tau],\qquad i = \omega T + \tau.
\end{equation}
We then pad the resulting vector with zeros to length $2^{n_\mathrm{row}}$, where $n_\mathrm{row} = \ceil*{\log_2(FT)}$, and express $i$ in binary. For the quantics ordering, we first pad the frequency and time dimensions to $2^{n_f}$ and $2^{n_t}$, where $n_f = \ceil*{\log_2{F}}$ and $n_t = \ceil*{\log_2{T}}$, and then we write the indices in binary, with the most significant bits first:
\begin{equation}
    \omega = (f_1 \cdots f_{n_f})_2,\qquad \tau = (t_1 \cdots t_{n_t})_2.
\end{equation}
Then, we arrange the tensor indices as $(f_1,t_1,f_2,t_2,\ldots)$. After this rewriting, and given $n = n_f + n_t$ sites, the STFT magnitude becomes an order-$n$ tensor $A_{s_1 s_2 \cdots s_n}$, whose MPS approximation is given by
\begin{equation}
    \ket{A} = A_{s_1 s_2 \cdots s_n} \approx \defsum{\alpha_1, \ldots, \alpha_{n-1}}{}{A^{[1]s_1}_{\alpha_0,\alpha_1}A^{[2]s_2}_{\alpha_1,\alpha_2} \cdots A^{[n]s_n}_{\alpha_{n-1},\alpha_n}},
\end{equation}
where $\alpha_0 = \alpha_n = 1$. We can control the level of compression using the maximum bond dimension $\chi_A = \max_{k}{\dim{\alpha_k}}$. A dense (but exact) representation requires $\bigOh{2^n}$ space, but the MPS allows us to use $\bigOh{n\chi_A^2}$ space, where, if $\chi_A$ scales slowly with the size of the data, we obtain a compression advantage. In terms of the size of the STFT $N$, where $n = \ceil*{\log_2{N}}$, the dense representation requires $\bigOh{N}$ space, while the MPS representation requires $\bigOh{\chi_A^2\log_2{N}}$.

We now turn to encoding $G[\omega,\tau]$ as an MPO by first flattening it and tensorizing it: $g_s = G[\omega(s),\tau(s)]$. Then, we represent $g_s$ as an MPS:
\begin{equation}
    g_{s_1 s_2 \cdots s_n} \approx \defsum{\beta_1, \ldots, \beta_{n-1}}{}{B^{[1]s_1}_{\beta_0,\beta_1}B^{[2]s_2}_{\beta_1,\beta_2} \cdots B^{[n]s_n}_{\beta_{n-1},\beta_n}},
\end{equation}
where $\beta_0 = \beta_n = 1$. Denote by
\begin{equation}
    \chi_G = \max_{k}{\dim{\beta_k}}
\end{equation}
the bond dimension for this MPS. We can now turn this MPS into an MPO by constructing the diagonal operator
\begin{equation}
    D_G = \defsum{s}{}{g_s\ketbra{s}},
\end{equation}
where, given that
\begin{equation}
    g_s \approx B^{[1]s_1} B^{[2]s_2} \cdots B^{[n]s_n},
\end{equation}
the local MPO tensor is
\begin{equation}
    W^{[k]s_k,s'_k}_{\beta_{k-1},\beta_k} = \delta_{s_k,s'_k}B^{[k]s_k}_{\beta_{k-1},\beta_k},
\end{equation}
where $\delta_{s_k,s'_k}$ enforces diagonality. Here, each local MPO tensor has one incoming physical leg $s'_k$, one outgoing physical leg $s_k$, a left virtual bond $\beta_{k-1}$, and a right virtual bond $\beta_k$. Thus, we have
\begin{equation}
    D_G\ket{A} = \defsum{s}{}{g_s a_s\ket{s}},
\end{equation}
where we define the shorthand notation
\begin{equation}
    a_s \approx A^{[1]s_1} A^{[2]s_2} \cdots A^{[n]s_n}
\end{equation}
for the MPS tensors for the STFT magnitude. Each coefficient in the summand is thus
\begin{equation}
    \widehat{a}_s = g_sa_s \approx \parens*{A^{[1]s_1} \otimes B^{[1]s_1}}\parens*{A^{[2]s_2} \otimes B^{[2]s_2}} \cdots \parens*{A^{[n]s_n} \otimes B^{[n]s_n}}
\end{equation}
and so the output MPS tensors are
\begin{equation}
    C^{[k]s_k} = A^{[k]s_k} \otimes B^{[k]s_k}.
\end{equation}
After applying the MPO, we reconstruct the output array to get $\widehat{A}[\omega,\tau]$, we reconstruct the denoised STFT $\widehat{X}[\omega,\tau]$ using the phase (either the original or the estimated phase), and then we invert this using the inverse STFT to get the denoised approximation $\hat{x}[t]$ to the original noiseless signal $x[t]$.

\begin{figure}[tb]
    \centering
    \subfloat[]{\includegraphics[scale=0.35]{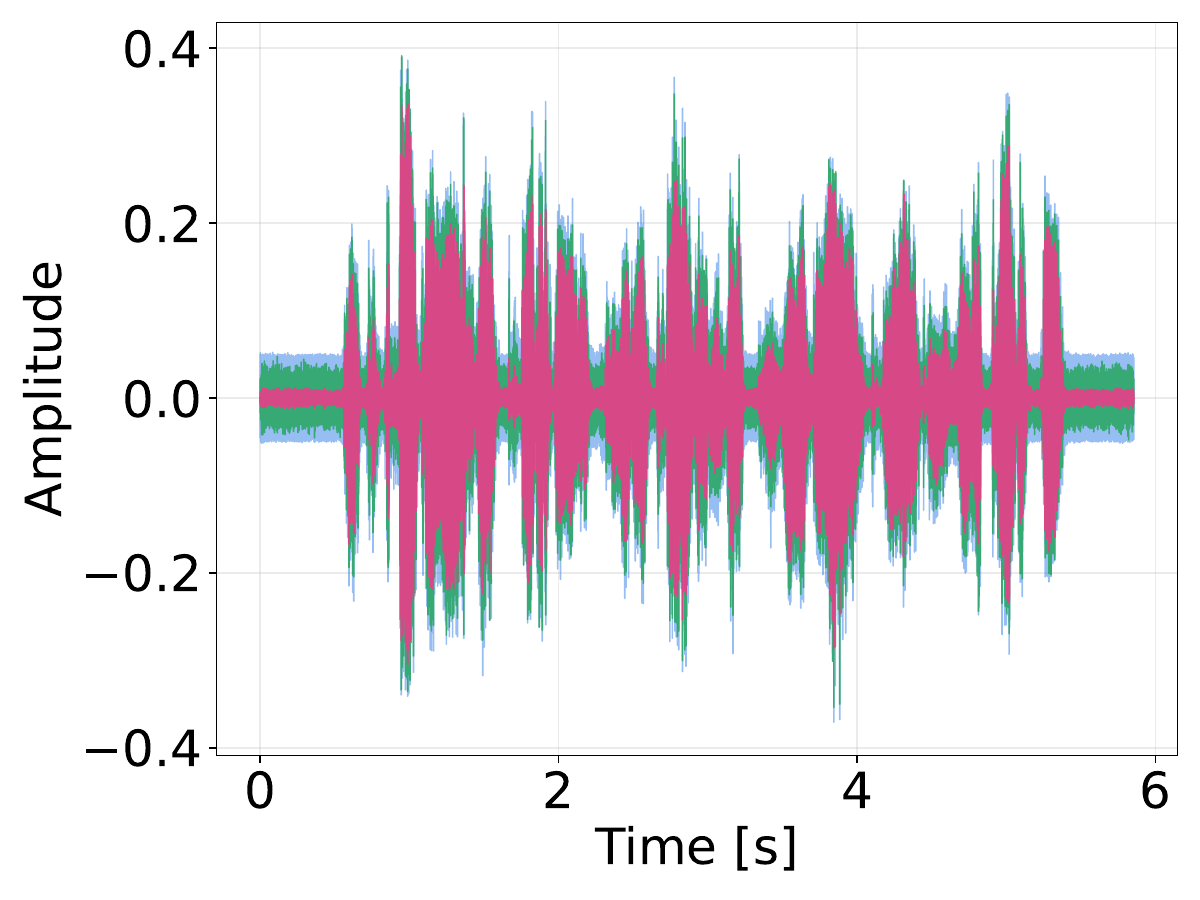}\label{subfig:denoising-classical-overlay}}
    \hfill
    \subfloat[]{\includegraphics[scale=0.35]{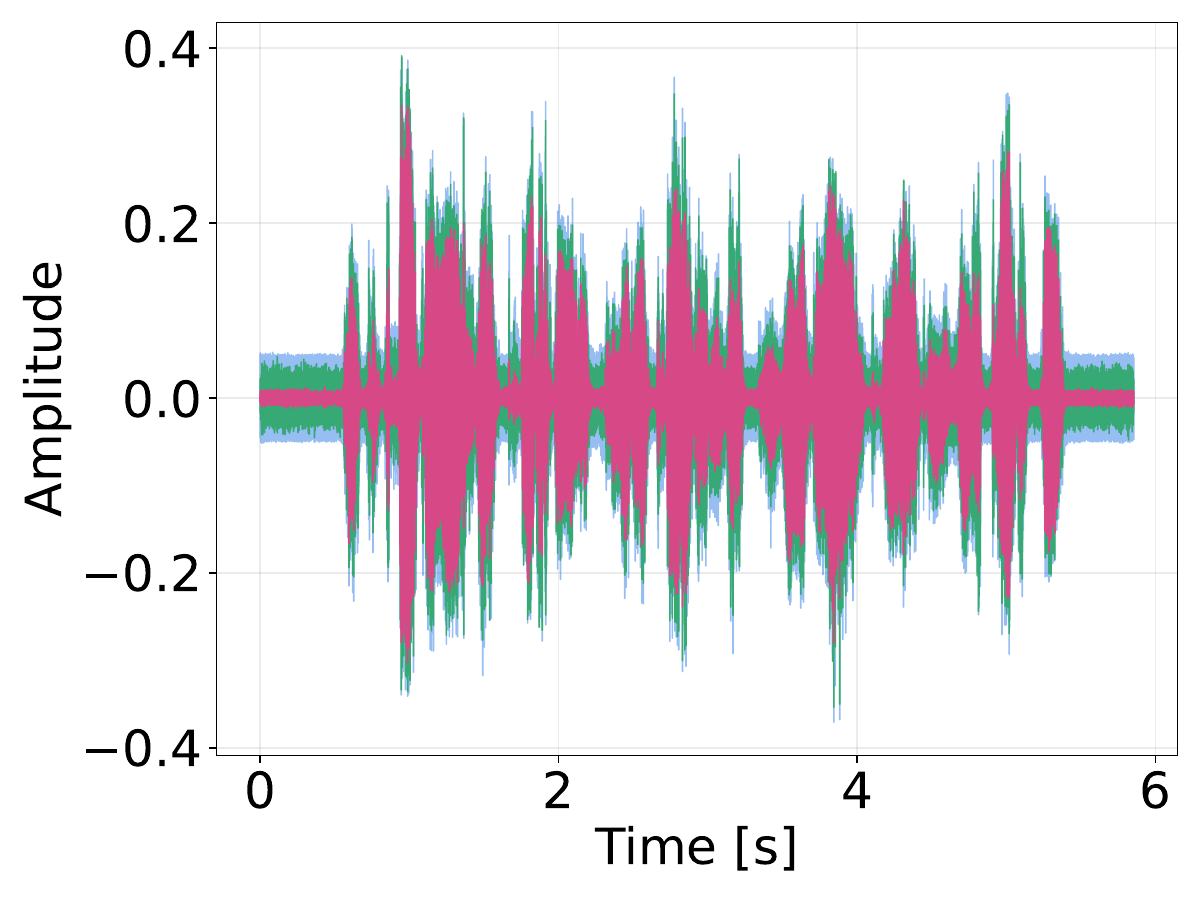}\label{subfig:denoising-qi-overlay}}
    \hfill
    \subfloat[]{\includegraphics[width=0.75\textwidth]{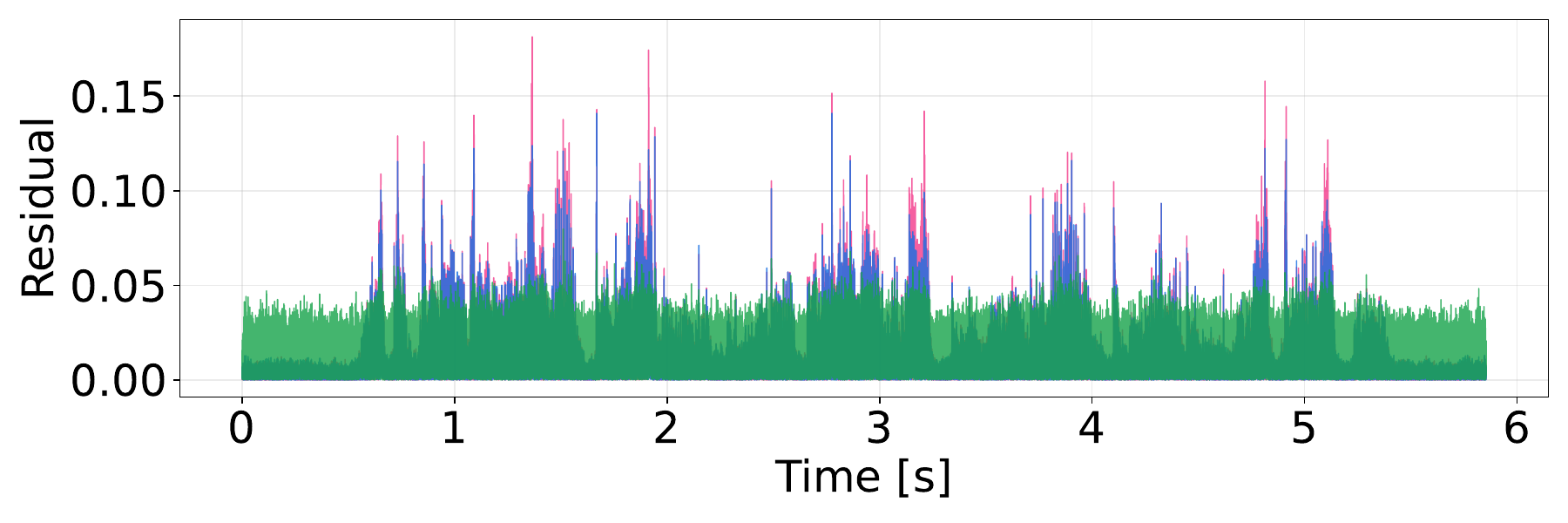}\label{subfig:denoising-residuals}}
    \caption{Overlay of original noisy audio signal (blue), denoised signal after subtracting a constant noise floor (green), and denoised signal (pink) after applying the (a) classical spectral gate and the (b) quantum-inspired spectral gate with maximum MPS bond dimension $\chi_\mathrm{MPS} = 128$, the smallest tested value for which the reconstruction SNR is within 2 dB of the classical gate’s SNR. (c) Comparison of residuals (i.e., absolute difference between original noiseless and denoised signals) for classical and quantum-inspired denoising protocols.}
    \label{fig:denoising-reconstructed-signal}
\end{figure}

To measure the operator entanglement~\cite{prosen2007operator} of the diagonal operator $D_G$, we vectorize it as
\begin{equation}
    \ket{D_G} = \frac{1}{\norm{g}_2}\defsum{s_1, \ldots, s_n}{}{g_{s_1 \cdots s_n}\bigotimes_{j=1}^{n}{\ket{s_j,s_j}}},
\end{equation}
where each site groups the operator's input and output indices. If $\mu_\alpha^{(k)}$ are the Schmidt coefficients of this normalized vector across the cut after site $k$, we define the von Neumann entropy of the vectorized operator as
\begin{equation}
    S_k^\mathrm{op} = -\defsum{\alpha}{}{(\mu_\alpha^{(k)})^2\log_2(\mu_\alpha^{(k)})^2},\label{eqn:operator-entanglement-definition}
\end{equation}
which we can calculate directly from its MPS representation:
\begin{equation}
    S_k^\mathrm{op}(D_G) = S_k\parens*{\frac{\ket{g}}{\norm{g}_2}}.
\end{equation}
We test this pipeline using both the exact, dense construction and the compressed MPS/MPO (quantum-inspired) representation of this construction on real audio samples from the LibriSpeech dataset. In~\cref{fig:denoising-reconstructed-signal}, we present a representative reconstructed signal using the dense pipeline (\cref{subfig:denoising-classical-overlay}) and the quantum-inspired pipeline (\cref{subfig:denoising-qi-overlay}), where we include the original noisy signal in blue, the denoised signal using the spectral gate technique developed above in pink, and a constant-floor subtraction baseline in green. For the baseline, we average the noise-power estimate in~\cref{eqn:noise-power-estimate} over frequency bins and construct the gain as
\begin{equation}
    \overline{P}_N = \frac{1}{F}\defsum{\omega=0}{F-1}{\widehat{P}_N[\omega]} = \frac{1}{F\abs{Q}}\defsum{\omega=0}{F-1}{\defsum{\tau \in Q}{}{\abs{Y[\omega,\tau]}^2}},
\end{equation}
where $Q$ is the same set of quiet frames used to construct the spectral gate and $F$ is the number of frequency bins. Then, we construct the gain as
\begin{equation}
    G_\mathrm{const}[\omega,\tau] = \sqrt{\frac{\max\{P_Y[\omega,\tau] - \overline{P}_N,0\}}{P_Y[\omega,\tau] + \epsilon}},
\end{equation}
where $P_Y[\omega,\tau] = \abs{Y[\omega,\tau]}^2$ and $\epsilon = 10^{-12}$ to prevent dividing by zero. Finally, we apply the gain as
\begin{equation}
    \widehat{X}_\mathrm{const}[\omega,\tau] = G_\mathrm{const}[\omega,\tau]Y[\omega,\tau].    
\end{equation}
The baseline subtracts the same estimated noise power from every time-frequency bin, clips negative power estimates to zero, and retains the noisy STFT phase before applying the inverse STFT. In this example, the spectral gates leave substantially smaller reconstruction errors during speech pauses, illustrating the benefit of additional suppression beyond subtraction of the mean noise floor. The larger error excursions that can occur during speech also emphasize the competing effect of signal distortion. Finally, we plot the residuals, that is, the absolute difference between the original noiseless and denoised signals, in~\cref{subfig:denoising-residuals}. Both the dense and the quantum-inspired approaches yield similarly denoised signals.

\begin{figure}[tb]
    \centering
    \subfloat[]{\includegraphics[width=0.5\textwidth]{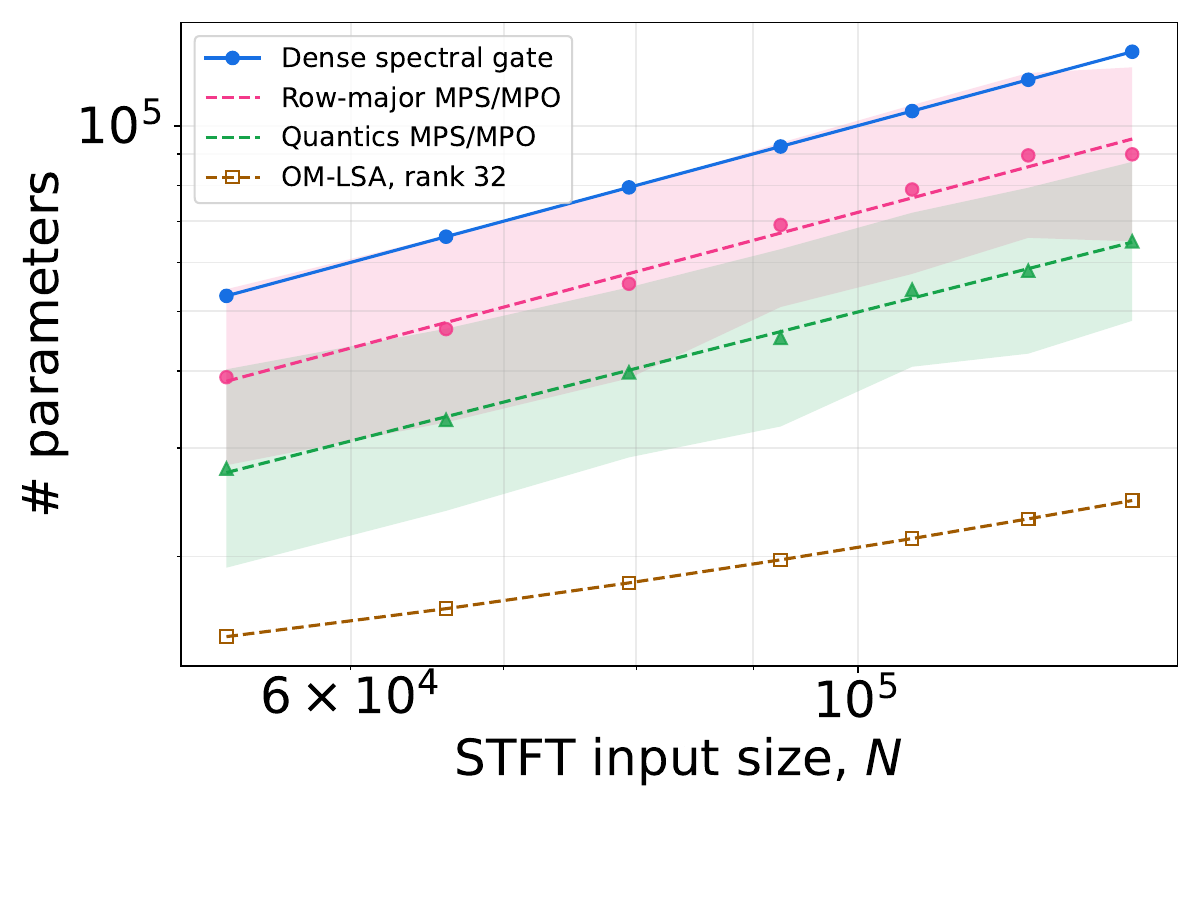}\label{subfig:denoising-memory-audio-size}}
    \hfill
    \subfloat[]{\includegraphics[width=0.5\textwidth]{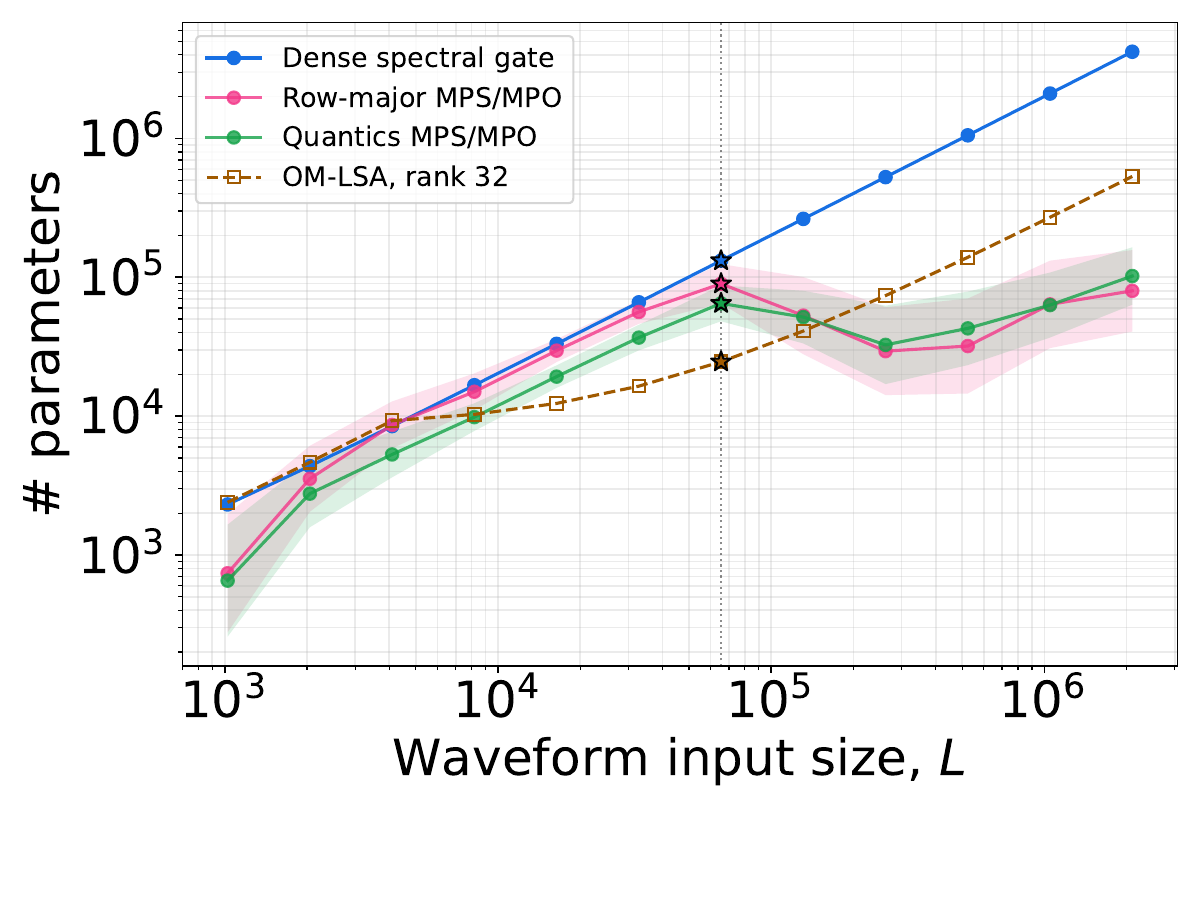}\label{subfig:denoising-resampling}}
    \hfill
    \subfloat[]{\includegraphics[width=0.5\textwidth]{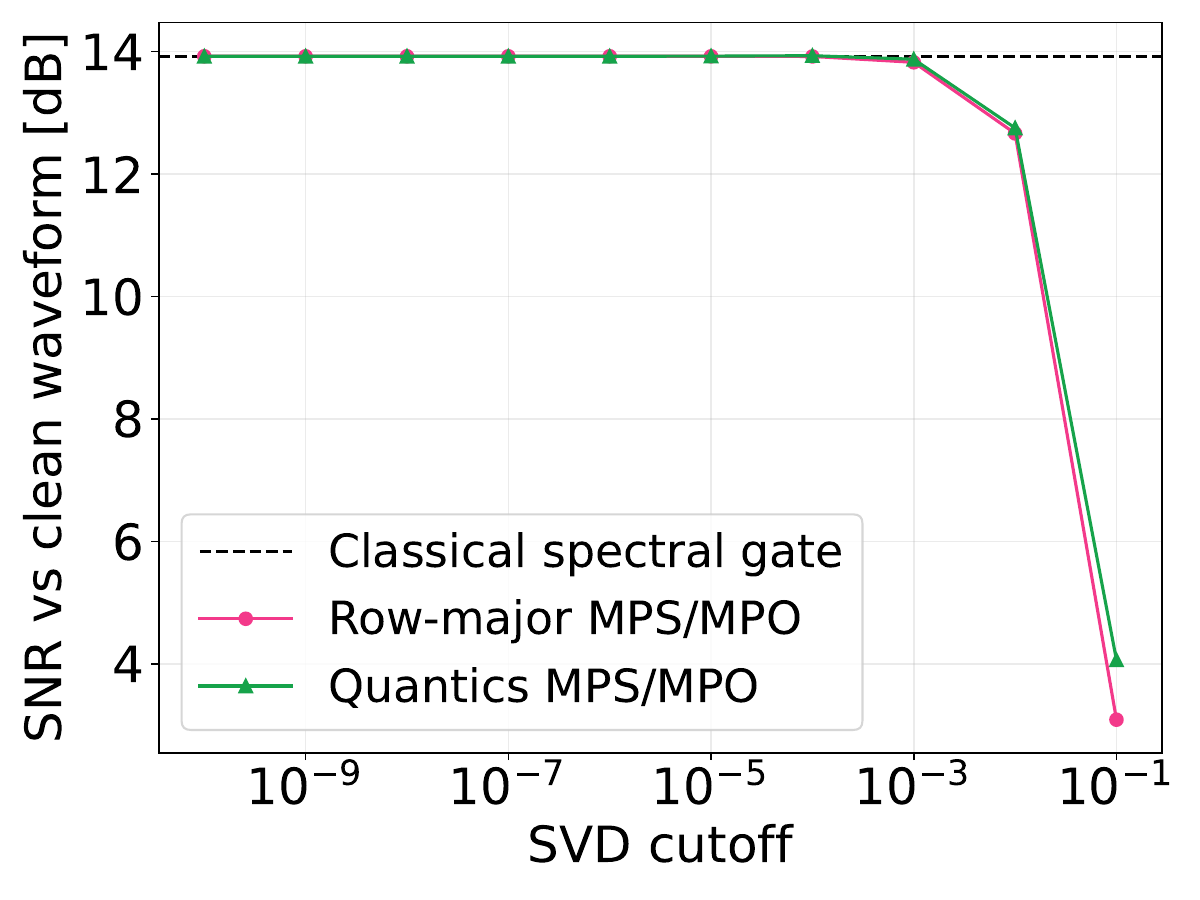}\label{subfig:denoising-snr}}
    \hfill
    \subfloat[]{\includegraphics[width=0.5\textwidth]{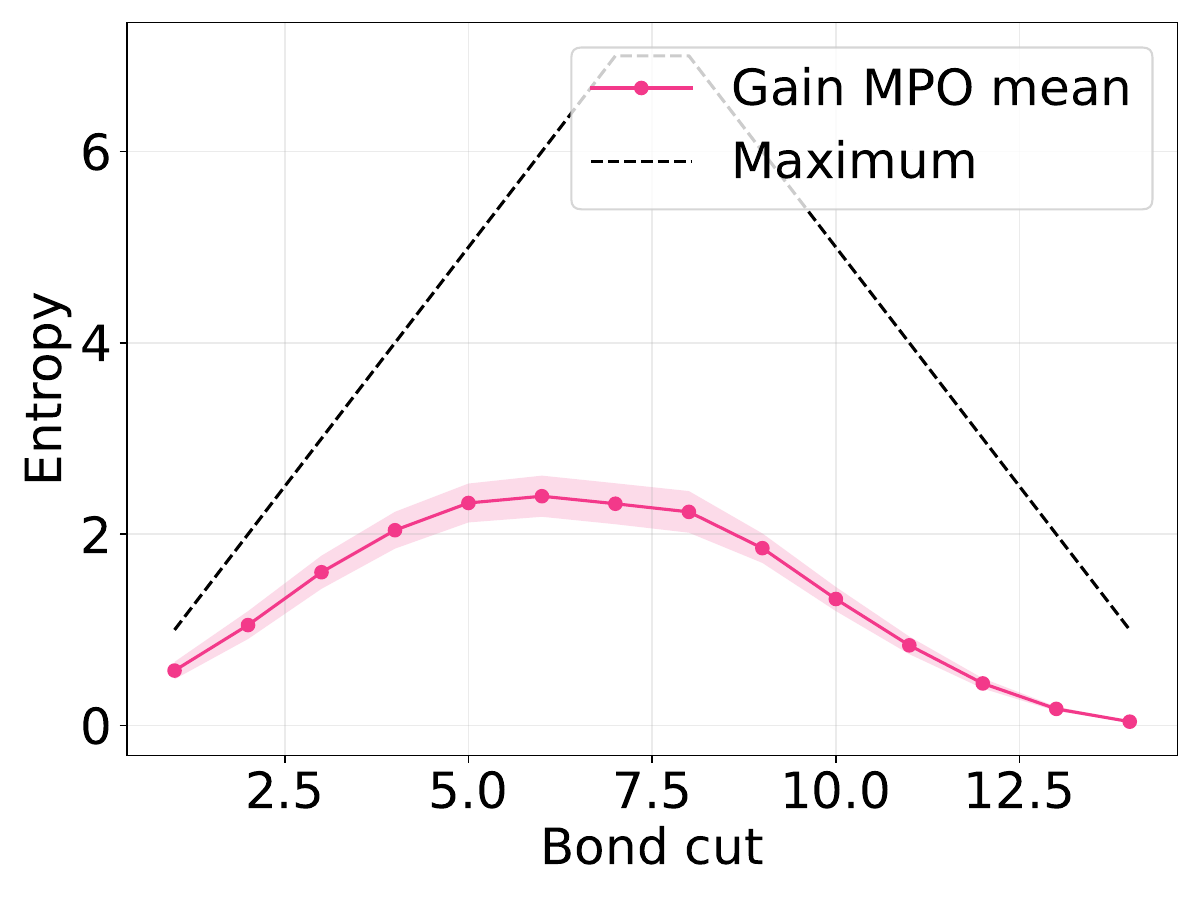}\label{subfig:mpo-ee-profile}}
    \caption{(a) Memory cost (number of stored scalar entries in the compressed MPS representation of the spectral gain mask) of classical and MPO spectral gates and a strong classical denoising algorithm (OM-LSA, compressed to rank 32), averaged across 100 randomly sampled files from the LibriSpeech dataset~\cite{panayotov2015librispeech}, with shading indicating one standard deviation. (b) Upsampling and downsampling analysis. (c) Resulting SNR as a function of the SVD cutoff. (d) Operator entanglement entropy (see~\cref{eqn:operator-entanglement-definition}) profile of diagonal MPO encoding the spectral gate. For the STFT, we used a Hann window, window and FFT length of 512, a hop length of 128, and $\alpha = 1.5$, $G_{\min} = 0.01$, and $\epsilon = 10^{-12}$.}
    \label{fig:denoising-memory-analysis}
\end{figure}

As an additional classical benchmark, we use the optimally modified log-spectral amplitude (OM-LSA) estimator, an established speech-enhancement method, as a strong benchmark for the specific task of denoising noisy speech data. It estimates the probability that speech is present in each time-frequency bin and uses this probability to combine a speech-present spectral gain with a minimum gain, balancing noise suppression against speech distortion~\cite{cohen2002optimal}. In our implementation, OM-LSA uses the same STFT and quiet-frame noise-power estimate as the spectral gate. For the storage comparisons in~\cref{subfig:denoising-memory-audio-size,subfig:denoising-resampling}, we compress the OM-LSA gain above its fixed floor using a rank-32 truncated singular value decomposition, storing the two resulting factors and the floor scalar. We observe strong memory savings using OM-LSA, as can be seen in~\cref{subfig:denoising-memory-audio-size}, and some memory savings in the resampling analysis in~\cref{subfig:denoising-resampling}, though our MPS approach shows more favorable scaling in the upsampling regime.

In~\cref{fig:denoising-memory-analysis}, we analyze how the required memory of each approach scales as a function of $N$, the size of the STFT. In~\cref{subfig:denoising-memory-audio-size}, we analyze how the memory requirements (measured in the number of stored scalar parameters) of the dense and MPO-based gates scale as we increase the size of the STFT, which we tune by considering longer and longer parts of the same audio file. We compare both the row-major and the quantics orderings for the encoding of the STFT magnitude as an MPS, where we see that the quantics ordering yields a notable cost savings in memory. More interestingly, we see a memory savings between the dense approach and both of the quantum-inspired approaches, suggesting that our quantum-inspired denoising pipeline can benefit from savings in memory. In~\cref{subfig:denoising-resampling}, we measure the same number of stored scalar parameters, but we tune the STFT size by resampling, either upsampling or downsampling from the original signal size indicated with a star. We perform the upsampling/downsampling using Fourier resampling, while keeping the STFT window and hop sizes fixed. At each resampled length, we adjust the SVD cutoff to target an SNR within $1\,\mathrm{dB}$ of the corresponding dense baseline and compare the number of parameters required to represent the denoising gate. Fourier upsampling introduces correlated samples without adding independent signal content, which can make the resulting spectral gate more compressible and is consistent with the initial decrease in MPO storage that we see in the dip in the plot. At larger upsampling factors, the storage cost increases again as the selected SVD cutoffs become tighter; because the STFT window and hop sizes remain fixed, resampling also changes the structure of the gain mask being compressed.

In~\cref{subfig:denoising-snr}, we compare the effectiveness of our quantum-inspired denoising pipeline to the dense denoising pipeline by comparing the signal-to-noise ratio (SNR), again considering both the row-major and quantics orderings. We tune the level of compression of the MPS/MPO approaches by changing the SVD cutoff; we can see in the figure that we can maintain an SNR that is very close to the dense baseline even up to large values of the SVD cutoff, further highlighting the memory advantages of this quantum-inspired approach to audio signal denoising. Finally, in~\cref{subfig:mpo-ee-profile}, we analyze the entanglement entropy profile of the denoising gate MPO, where we described above how to calculate the operator entanglement. As can be seen in the figure, the entropy remains quite low relative to the maximum possible entropy. These results, coupled with the favorable entanglement entropy scaling of MPS-encoded STFT magnitudes in~\cref{fig:audio-ee-profile-signal-length}, emphasize that tensor network techniques are well-suited for audio processing.

We emphasize that this denoising task is only a proof-of-principle demonstration of spectral gating within an MPS/MPO compressed representation. The dense and tensor network implementations use the same underlying denoising rule and our results show that the compressed implementation can closely reproduce the denoising performance of the dense gate. Our contribution is thus the compression of an established audio signal processing operation using tensor network techniques~\cite{oseledets2011tensor-train}. For additive white noise, there exist well-established classical approaches that include spectral subtraction~\cite{boll1979suppression,berouti1979enhancement} and statistical spectral estimators, such as the minimum mean square error spectral amplitude estimator~\cite{ephraim1984speech}. Our experiments therefore do not establish the superiority of tensor network-based techniques, but they do indicate that denoising can be incorporated into our tensor network framework while retaining performance close to a dense implementation. We will see the benefit of this, where the denoised magnitude spectrum can remain compressed for subsequent operations when we consider a multi-step pipeline later in~\cref{subsec:pipeline}.

\subsection{Quantum-inspired audio retrieval}\label{subsec:qi-audio-retrieval}
In this section, we explore quantum-inspired \emph{audio retrieval}, where the output is a measure of how close an audio sample is to a reference sample, which can be evaluated directly from compressed audio representations. This is in contrast to the denoising task from the previous subsection, where we had a full signal as both the input and output to the pipeline. Many quantum computing and quantum-inspired tasks have as their output a single number, so switching to such a task here is natural. There has been some work in the quantum literature dealing with similar audio processing tasks, for example, for time series anomaly detection~\cite{frehner2024applying} and audio deepfake detection~\cite{amin2026quantum}, where the output is an indicator that the input has certain features, rather than a full audio signal. Audio retrieval is useful across several different domains. For example, given a database of music samples, we can query the database with a noisy clip from a song in the database to determine which song the clip is from. This is the basis for the task that music identification apps like Shazam~\cite{wang2003industrial} and other audio fingerprinting systems~\cite{haitsma2010highly,chang2021neural} address, though in real-world applications one also has to contend with other issues like temporal alignment of the audio samples. We consider this problem later in~\cref{subsec:qi-temporal-shift-identification}.

We now formally introduce the audio retrieval task. Suppose we have a reference database
\begin{equation}
    \mathcal{D} = \curly*{x_1, x_2, \ldots, x_B}
\end{equation}
of $B$ audio clips. A query $q$ is a corrupted or otherwise modified version of one member $x_{j^\star}$ of the database, and the retrieval problem is to determine
\begin{equation}
    \widehat{j} = \arg\max_{j \in [B]}{S\parens*{q, x_j}},
\end{equation}
where $S$ is a similarity measure, such as an overlap. The retrieval task is considered a success if we find $\widehat{j} = j^\star$. We encode the audio data as we have been doing throughout this section, namely by taking the magnitude part of the STFT of an audio sample and then collapsing that into a vector $a \in \RR^N$ for $N = FT$, which we then write as an $\ell_2$-normalized amplitude-encoded state
\begin{equation}
    \ket{a} = \frac{1}{\norm{a}_2}\defsum{i=0}{N-1}{a_i\ket{i}}.
\end{equation}
Then, given two audio clips $a$ and $b$, we define the fidelity as
\begin{equation}
    K(a,b) = \abs{\braket{a}{b}}^2 = \frac{(a^\top b)^2}{\norm{a}_2^2\norm{b}_2^2},
\end{equation}
where $\braket{a}{b} \geq 0$ because the STFT magnitudes are real and nonnegative and where we recognize the second equality as the squared cosine similarity. This is our similarity measure; thus, for a given query $q$, we have
\begin{equation}
    \widehat{j} = \arg\max_{j}{K\parens*{q, x_j}}.
\end{equation}
MPS compression allows us to approximate the fidelity without first reconstructing the whole dense spectrogram vectors. If we have encoded the STFT magnitude of two signals into states $\ket{a}_\mathrm{MPS}$ and $\ket{b}_\mathrm{MPS}$, then their fidelity can be calculated directly by contracting the two MPS:
\begin{equation}
    K(a,b) = \abs{\braket{a}{b}_\mathrm{MPS}}^2.
\end{equation}
If the dense spectrogram contains $N$ elements and is tensorized into $n = \bigOh{\log{N}}$ binary physical indices, then an MPS with maximum bond dimension $\chi$ requires
\begin{equation}
    \bigOh{n\chi^2} = \bigOh{\chi^2\log{N}}
\end{equation}
parameters stored in memory. The inner product can thus be calculated in time $\bigOh{n\chi^3} = \bigOh{\chi^3\log{N}}$, whereas using a dense, classical approach requires storing $\bigOh{N}$ numbers and calculating an $\bigOh{N}$ inner product. Thus, if the bond dimension grows sufficiently slowly with the system size $N$, then MPS compression is a favorable approach compared to the dense implementation from both a memory and runtime perspective.

\begin{figure}[tb]
    \centering
    \subfloat[]{\includegraphics[width=0.49\linewidth]{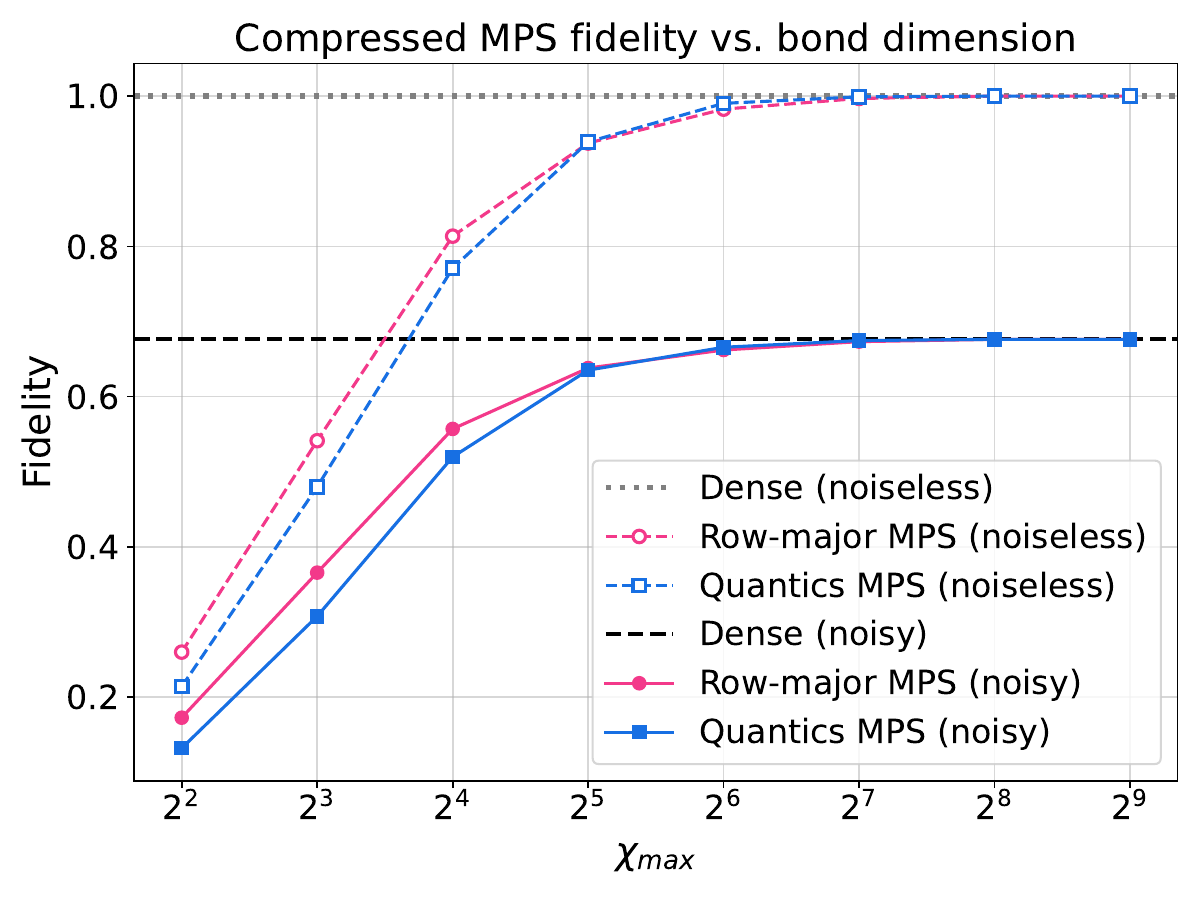}\label{subfig:fidelity-single-signal}}
    \subfloat[]{\includegraphics[width=0.49\linewidth]{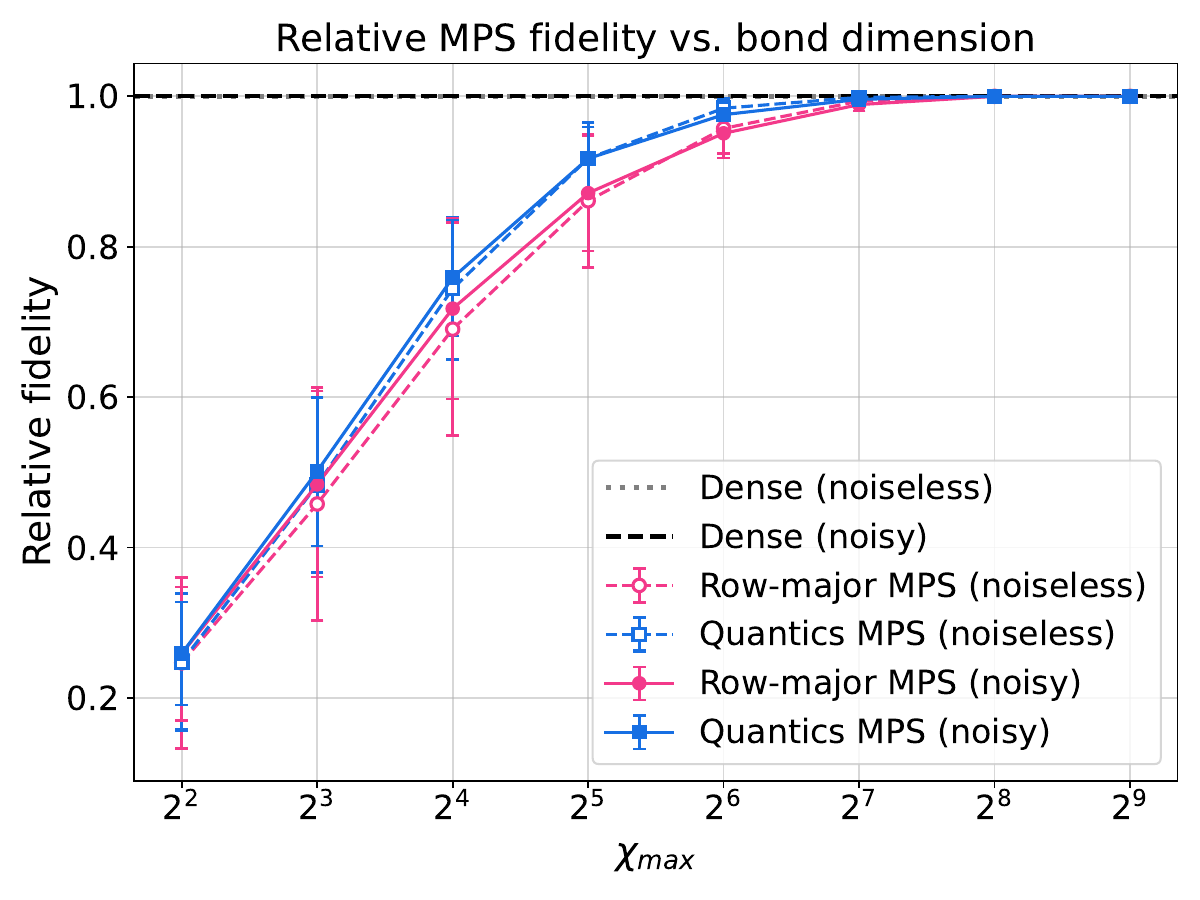}\label{subfig:relative-fidelity}}
    \caption{Fidelity between clean signals and the same signals without noise (dashed lines) and with noise added (solid lines), calculated using row-major MPS encoding (pink) and quantics encoding (blue) as a function of the maximum bond dimension, with the classical, dense fidelity plotted for reference (dotted gray line for noiseless signals and dashed black line for noisy signals). The fidelities are calculated with respect to the exact, uncompressed original signals. (a) A single audio sample with raw fidelity score plotted, (b) relative fidelity plotted with error bars indicating one standard deviation away from the average over 20 audio samples.}
    \label{fig:raw-fidelity}
\end{figure}

We now present some numerical results, where we first test the compressed fidelity calculations, again using the LibriSpeech dataset~\cite{panayotov2015librispeech}. For a randomly selected clean LibriSpeech signal $x[t]$, we construct a noisy query $y[t] = x[t] + \eta[t]$, where $\eta[t]$ is additive uniform white noise\footnote{The noise model does not particularly matter for the remaining tasks we consider in this work because we use the noise only to make each task harder and more realistic. That is, besides the multi-step pipeline in~\cref{subsec:pipeline}, we do not try to remove the noise; rather, we perform the task in the presence of the noise and see how well the task can be accomplished.} sampled from the same distribution at each time point $t_i \in [t]$. We encode both $x[t]$ and $y[t]$ using the STFT-magnitude encoding we have been using and then we construct the corresponding MPS representation using both a row-major encoding and the quantics encoding. We then calculate the fidelity between the clean and noisy signals as a function of the maximum allowed bond dimension $\chi_{\max}$. We present the results in~\cref{fig:raw-fidelity}. In~\cref{subfig:fidelity-single-signal}, we show this for a representative audio signal, while in~\cref{subfig:relative-fidelity} we plot the relative fidelity,
\begin{equation}
    \frac{K_\mathrm{MPS}}{K_\mathrm{dense}},
\end{equation}
averaged over 20 randomly sampled audio files from the LibriSpeech dataset. In these experiments, increasing the bond dimension brings the compressed fidelity toward the dense reference value, fully matching the dense approach for sufficiently high bond dimension. These results confirm that the fidelity between two MPS-encoded audio signals can be calculated in a compressed manner; this forms the basis for the actual audio retrieval task, which we move to next.

Recall from the discussion at the beginning of this subsection, audio retrieval is the task in which we are given a (potentially noisy) query audio sample, and we are asked which member of a known database the sample matches. Thus, all we need to do is determine which database element has the highest overlap with the query: the exact numerical value of the fidelity does not matter, only the relative fidelity compared to all other pairs.

\begin{figure}[tb]
    \centering
    \subfloat[]{\includegraphics[width=0.5\linewidth]{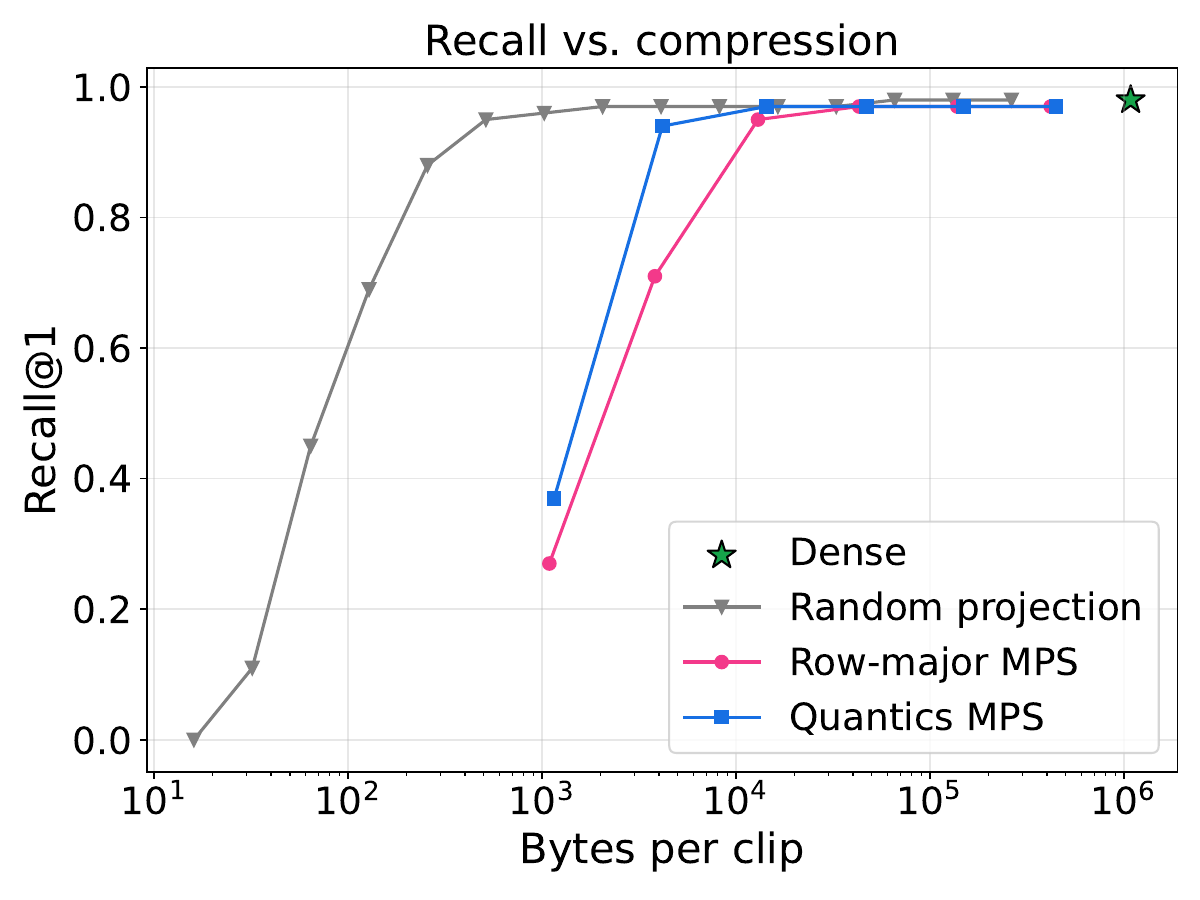}\label{subfig:audio-retrieval-recall-1}}
    \hfill
    \subfloat[]{\includegraphics[width=0.5\linewidth]{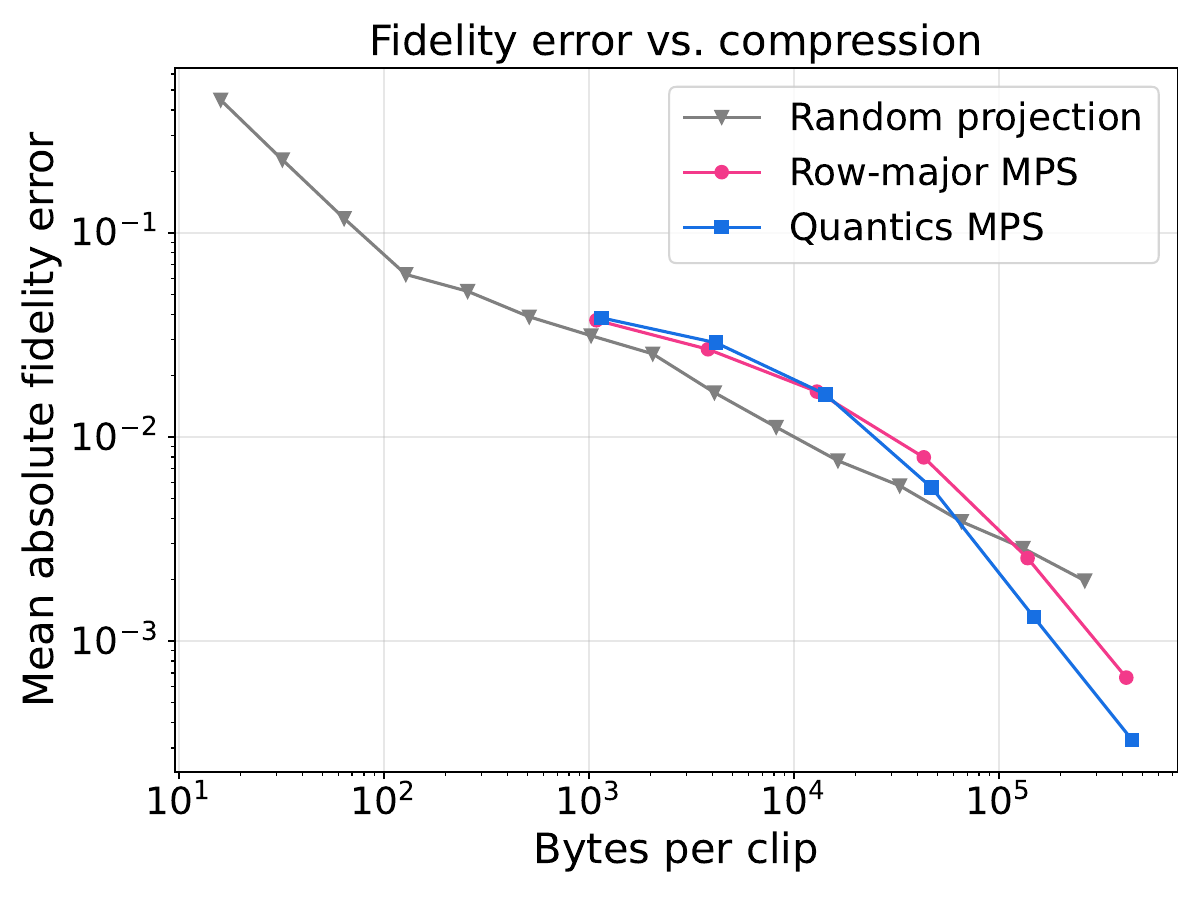}\label{subfig:audio-retrieval-error}}
    \hfill
    \subfloat[]{\includegraphics[width=0.5\linewidth]{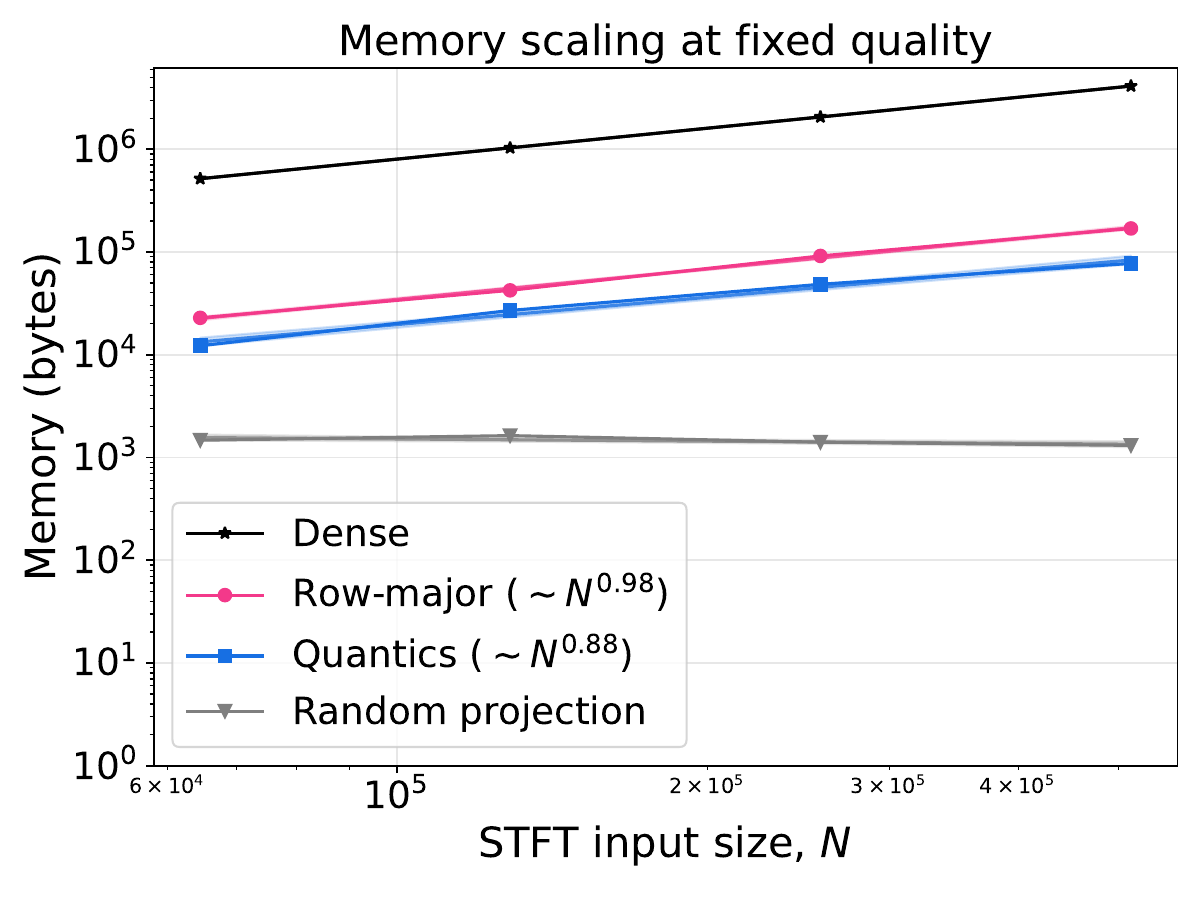}\label{subfig:audio-retrieval-memory-scaling}}
    \caption{(a) Recall@1 for each encoding, as well as the dense classical baseline indicated with a green star. (b) Mean absolute fidelity error as a function of storage per clip for two MPS encodings (row-major and quantics) and random projection. (c) Memory required for achieving absolute fidelity error $\leq \epsilon$ as a function of signal size, averaged across 20 samples. Here, $\epsilon = 0.02$.}
    \label{fig:audio-retrieval-quality}
\end{figure}

To measure how our tensor network machinery works for this task, we run a few different experiments. We start by directly measuring how well our quantum-inspired approach works. Here, for each noisy query $q_i$, we calculate the similarity with every clean database element $x_j$ and predict
\begin{equation}
    \widehat{j}_i = \arg\max_j{K(q_i, x_j)}.
\end{equation}
We measure the performance using a score called Recall@1, which is defined as the fraction of queries for which the correct clean database item is ranked first:
\begin{equation}
    \mathrm{Recall@1} \coloneqq \frac{1}{L_\mathrm{query}}\defsum{i}{}{\vb{1}[\widehat{j}_i = j_i^\star]},
\end{equation}
where $\vb{1}[\cdot]$ is an indicator function that is valued at 1 if the argument is true and 0 if it is false. We can analogously define scores like Recall@$c$, which quantifies the fraction of queries for which the correct database item appears among the $c$ highest-ranked candidates, and is thus a less strict requirement. We compare our MPS-based approach with the exact, dense baseline and, to be fair to the vast literature on classical techniques for audio processing, we also consider a strong generic classical approach for approximately preserving pairwise Euclidean geometry and inner products, called \emph{random projection}~\cite{achlioptas2003database-friendly}. Random projection is designed specifically to retain pairwise distances and thus inner products. Given a vector $a \in \RR^N$, a random projection maps it to a lower dimensional vector
\begin{equation}
    z_a = Ra,\qquad R \in \RR^{k \times N},
\end{equation}
where $k \ll N$. This technique preserves inner products using only $\bigOh{k}$ parameters per audio clip, instead of $\bigOh{N}$ parameters. We present the first result in~\cref{subfig:audio-retrieval-recall-1}, where we plot Recall@1 as a function of the memory required to store the clip, which we tune by increasing $k$ for the random projection method and by increasing the maximum bond dimension for each of the MPS methods. We indicate the dense, exact storage with a green star, which remains fixed. As can be seen in the plot, the quantics encoding outperforms the row-major encoding, and both enjoy memory savings for an almost perfect Recall@1 score, but both MPS encodings are outperformed by the random projection approach, where a higher retrieval accuracy is obtained using much lower memory.

In~\cref{subfig:audio-retrieval-error}, we measure the mean absolute fidelity error, which we define as the absolute value difference between the dense baseline fidelity and the fidelity of the indicated method (random projection or either of the two MPS encodings), averaged over 100 randomly sampled LibriSpeech audio samples. Again, we tune the memory requirements for the MPS encodings using the bond dimension and for the random projection approach, we tune $k$. As expected, as we allow for more memory, the fidelity error for all approaches goes down, where the error curves cross at sufficiently high memory for the MPS encodings compared to the random projection.

As a final measure, we evaluate how much memory is required to achieve a prescribed mean absolute fidelity error as the size of the audio representation (measured by the number of STFT parameters $N$) grows. To test this, we fix a target absolute fidelity error
\begin{equation}
    \abs{K_\mathrm{MPS} - K_\mathrm{dense}} \leq \epsilon,
\end{equation}
where we take $\epsilon = 0.02$ in our results in~\cref{subfig:audio-retrieval-memory-scaling}. We determine the memory (measured in bytes) required to achieve this accuracy level for each of the encodings, averaged over 20 randomly sampled audio samples from the LibriSpeech dataset. For the random projection, we increase $k$ until the desired error is achieved and, likewise, for each of the MPS encodings, we increase the bond dimension. From these, we then calculate the memory requirements given these parameters, which we report in bytes. The dense representation scales linearly with the spectrogram, as expected: $S_\mathrm{dense} \sim N$. Similarly, the MPS encodings scale as $\sim N^{0.98}$ and $\sim N^{0.88}$ for the row-major and quantics encodings, respectively, so almost linearly, though with a smaller constant as indicated by the vertical shift in the curves. The random projection again outperforms all of the methods, staying roughly constant as the audio signal length is increased.

This task clarifies the role of the MPS representation, a point we emphasize throughout this work. Namely, the appeal is not necessarily that our MPS-based techniques are optimal for a given specific task (such as audio retrieval), but instead that MPS retains a compressed representation of the full time-frequency data in a structured form that can be subsequently acted upon using tensor network methods for a host of different tasks. Thus, while random projection outperforms MPS-based audio retrieval here, it is well-suited to preserving inner products and distances, but it does not generically preserve other properties of the audio data, whereas the MPS representation approximates the magnitude spectrogram and supports the many operations that can be performed on that represented array. As such, the benefit of using tensor network methods for audio data is \emph{amortized} across the many downstream tasks that can be performed using this representation, even if any given one does not beat the best classical approaches. We explore this concept directly later in~\cref{subsec:pipeline}.

\subsection{Quantum-inspired temporal shift identification}\label{subsec:qi-temporal-shift-identification}
The raw fidelity analysis and subsequent audio retrieval that we performed in~\cref{subsec:qi-audio-retrieval} is a simple measure of similarity between two audio samples, but it has an underlying assumption that the two samples are already aligned in the given time-frequency representation. For example, if we have two audio signals that record the exact same underlying signal, but one is shifted in time relative to the other, then their measured overlap can be reduced, even though the only difference is a temporal shift. One way to address this sensitivity is thus to calculate the overlap of the two signals as a function of their relative displacement, which leads us to consider \emph{cross-correlation}.

Let $A[\omega,\tau]$ and $B[\omega,\tau]$ be the STFT magnitudes of two audio signals $a[t]$ and $b[t]$. We define the two-dimensional cross-correlation as
\begin{equation}
    C[\Delta\omega, \Delta\tau] \coloneqq \defsum{\omega,\tau}{}{A[\omega,\tau]B[\omega + \Delta\omega, \tau + \Delta\tau]},
\end{equation}
where $\Delta\omega$ and $\Delta\tau$ denote relative frequency and time shifts, respectively. Thus, the cross-correlation produces a complete similarity landscape over possible relative displacements~\cite{knapp1976generalized}. If the two signals differ primarily by a shift $(\Delta\omega^\star, \Delta\tau^\star)$, then we can estimate
\begin{equation}
    (\widehat{\Delta\omega}, \widehat{\Delta\tau}) = \arg\max_{\Delta\omega, \Delta\tau}{C[\Delta\omega, \Delta\tau]}.
\end{equation}
A common task is thus to find $(\widehat{\Delta\omega}, \widehat{\Delta\tau})$, which we call \emph{time-frequency shift identification}. This task is useful when the relative alignment of two signals is unknown and has several real-world applications. For example, two microphones may record the same audio signal but begin recording at different times, or a short query may occur at an unknown time within a longer audio recording. Similar ideas arise in bioacoustics when aligning and comparing complex animal sounds to find similarities over time~\cite{mellinger2000recognizing}, in telecommunications and radar when determining propagation delays, and in seismology when comparing signals arriving at separated sensors. Likewise, frequency alignment can be useful when comparing animal vocalizations that occur at different frequencies~\cite{ren2009framework}, or in telecommunications, where mismatched transmitter and receiver oscillators introduce a carrier frequency offset~\cite{chen2023deep}.

For the proof-of-principle experiments that we detail below, we focus on the temporal part and set $\Delta\omega = 0$; thus, we assume that we have no relative displacement along the frequency axis, and so we consider the problem of \emph{temporal shift identification}. We define the temporal cross-correlation as
\begin{equation}
    C[\Delta\tau] \coloneqq \defsum{\omega,\tau}{}{A[\omega,\tau]B[\omega, \tau + \Delta\tau]}.
\end{equation}
We can directly calculate the complete correlation function, but it is expensive if we separately calculate every possible shift. However, the cross-correlation theorem~\cite{oppenheim2009discrete-time} gives a more efficient classical algorithm. Denoting the discrete Fourier transform by $\mathcal{F}$, we have
\begin{equation}
    C = \mathcal{F}^{-1}\bracks*{\overline{\mathcal{F}(A)} \odot \mathcal{F}(B)},
\end{equation}
where $\odot$ denotes the Hadamard product, or elementwise multiplication, and where the overline indicates complex conjugation. Thus, in general, this task calls for a two-dimensional fast Fourier transform, but for the $\Delta\omega = 0$ case we consider here, we use a one-dimensional fast Fourier transform. For $N = FT$ time-frequency coefficients, each of these (1D or 2D) fast Fourier transforms can be implemented in time $\bigOh{N\log{N}}$ using memory $\bigOh{N}$~\cite{cooley1965algorithm}.

\begin{figure}[tb]
    \centering
    \includegraphics[scale=0.6]{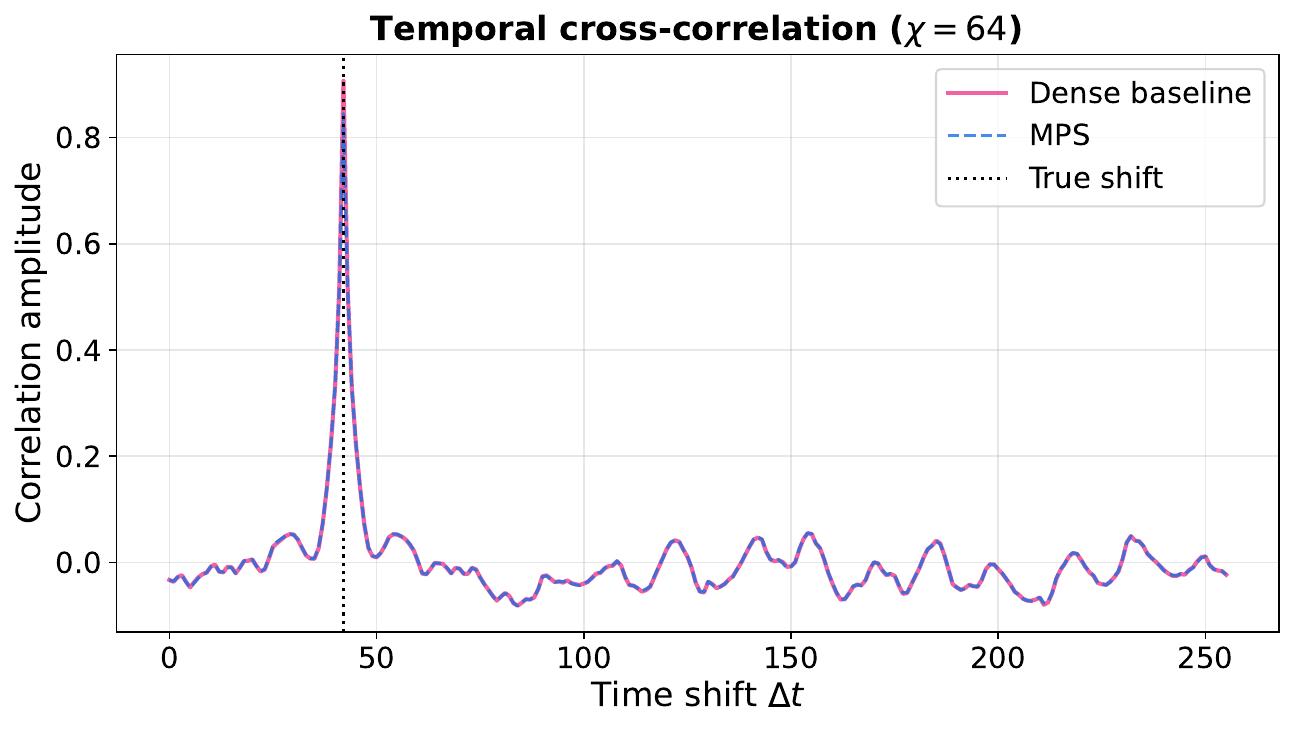}
    \caption{Centered, normalized temporal cross-correlation function using the exact, dense approach and the MPS-based approach. The peak indicates the true shift, which both approaches managed to find.}
    \label{fig:time-frequency-cross-correlation-spectrum}
\end{figure}

To do this using tensor networks, we use the same Fourier transform-based analysis but we carry out the calculation keeping all intermediate quantities compressed as MPS and MPO. We first encode the two STFT magnitude arrays $A[\omega,\tau]$ and $B[\omega,\tau]$ as MPS $\ket{A}$ and $\ket{B}$, respectively, using the quantics ordering\footnote{We consider the quantics ordering for the remainder of this work since it has largely outperformed the row-major ordering.}. Then, we apply the discrete Fourier transform, which we represent by an MPO~\cite{chen2023quantum,chen2026direct,dolgov2012superfast}, denoted $\mathcal{F}_\mathrm{MPO}$:
\begin{equation}
    \ket{\widehat{A}} = \mathcal{F}_\mathrm{MPO}\ket{A},\qquad \ket{\widehat{B}} = \mathcal{F}_\mathrm{MPO}\ket{B}.
\end{equation}
Next, we form the Hadamard product
\begin{equation}
    \ket{Z} = \overline{\ket{\widehat{A}}} \odot \ket{\widehat{B}},
\end{equation}
where the Hadamard product of two MPS can itself be represented as an MPS by taking tensor products of the corresponding local tensors. The bond dimensions multiply before compression, so truncation is again important for controlling the intermediate memory required. Finally, we apply the inverse Fourier transform MPO:
\begin{equation}
    \ket{C} = \mathcal{F}_\mathrm{MPO}^{-1}\ket{Z},
\end{equation}
which gives us a compressed representation of the cross-correlation.

The benefit of this approach lies in how small we can keep the bond dimensions throughout the calculation. Let $\chi$ denote the largest relevant bond dimension of the input, intermediate, and output tensors. Since the quantics representation contains $\bigOh{\log{N}}$ sites, the storage cost takes the general form $\bigOh{\chi^2\log{N}}$. With fixed Fourier-MPO bond dimension, the computational complexity scales as $\bigOh{\chi_{\max}^4\log{N}}$, where $\chi_{\max}$ is the retained MPS bond cap throughout the calculation. Thus, if the bond dimension remains small enough and does not grow appreciably with input size, then this tensor network approach in principle scales more favorably than the dense $\bigOh{N\log{N}}$-time and $\bigOh{N}$-space classical FFT approach. We explore this question and related questions in the following numerical experiments.

\begin{figure}[tb]
    \centering
    \subfloat[]{\includegraphics[width=0.5\textwidth]{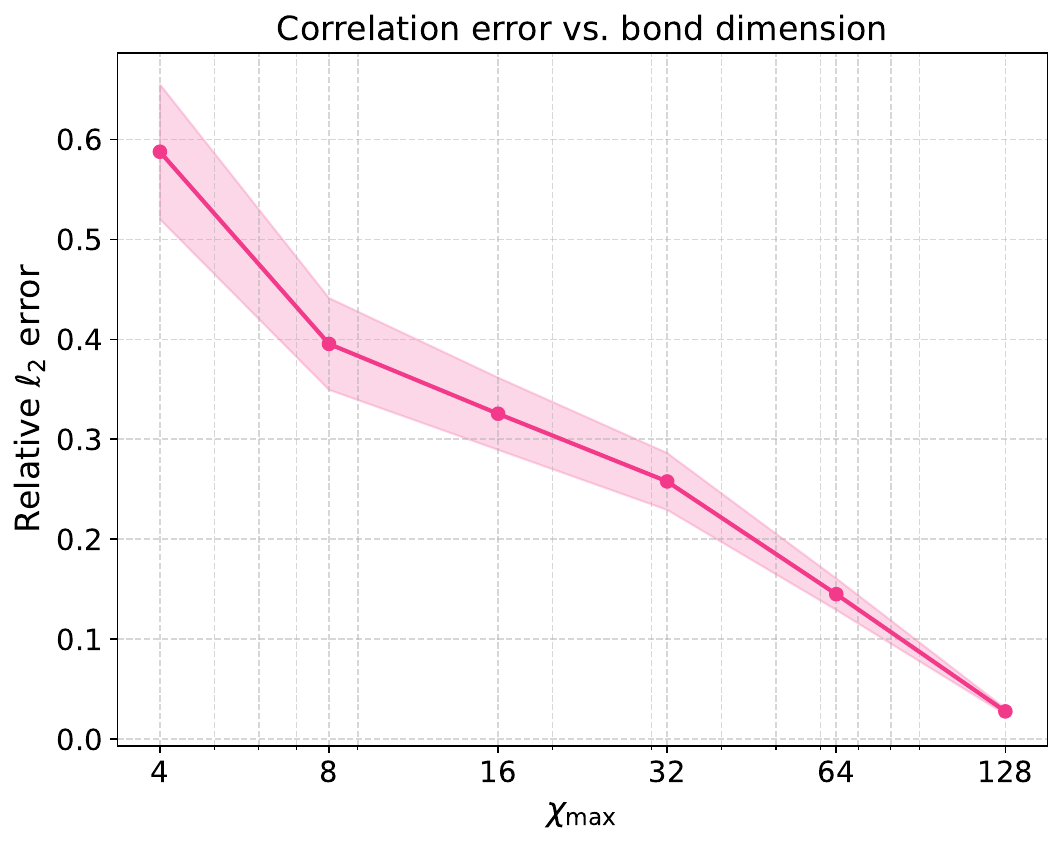}\label{subfig:tfcc-error-vs-memory}}
    \hfill
    \subfloat[]{\includegraphics[width=0.5\textwidth]{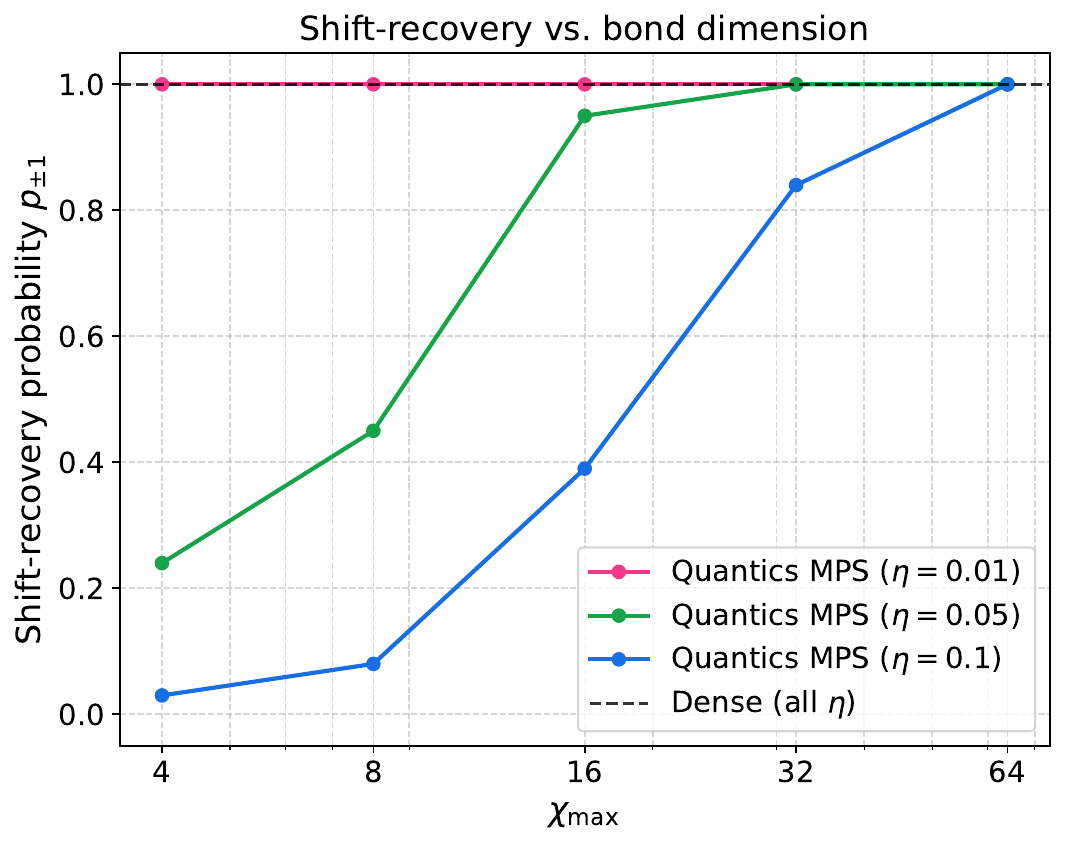}\label{subfig:tfcc-success}}
    \caption{(a) Relative $\ell_2$ error as a function of maximum allowed bond dimension $\chi_{\max}$ on temporal cross-correlation task, averaged over 100 audio samples of length $\geq 2^{16}$, where shading indicates one standard deviation away from the mean across the 100 samples. (b) Tracking the successful shift identification for three levels of noise $\eta = 0.01$, $\eta = 0.05$, and $\eta = 0.1$. The dense baseline successfully identifies the shift in all cases and is plotted as a horizontal dashed line.}
    \label{fig:tfcc-error-and-sucess}
\end{figure}

We first test whether the compressed calculation can accurately reproduce the dense cross-correlation function. We again consider the LibriSpeech dataset and we take a clean sample and make a noisy (again, using uniform white noise) copy that is time-shifted by a known temporal displacement, and we compare the dense and quantum-inspired approaches. An example is shown in~\cref{fig:time-frequency-cross-correlation-spectrum} for $\chi_{\max} = 64$, where, as we can see, the quantum-inspired calculation closely resembles the dense, exact approach. Note that here, we consider the \emph{centered, normalized} spectrum, obtained by standardizing each frequency band over time and normalizing:
\begin{equation}
    \Tilde{A}[\omega,\tau] = \frac{S_a[\omega,\tau] - \mu_a[\omega]}{\sigma_a[\omega] + \epsilon},\qquad A[\omega,\tau] = \frac{\Tilde{A}[\omega,\tau]}{\norm{\mathrm{vec}(\Tilde{A})}_2},
\end{equation}
where $S_a$ is the log-magnitude spectrogram, we take $\epsilon = 10^{-8}$, and
\begin{equation}
    \mu_a[\omega] = \frac{1}{T}\defsum{\tau=0}{T-1}{S_a[\omega,\tau]},\qquad \sigma_a[\omega]^2 = \frac{1}{T}\defsum{\tau=0}{T-1}{(S_a[\omega,\tau] - \mu_a[\omega])^2}.
\end{equation}
As such, we observe some negative amplitudes. Nevertheless, the raw amplitude values do not matter, only the relative peaks; in particular, both approaches exhibit the same dominant peak at the known, true displacement, indicating that the task of temporal shift identification has succeeded. Thus, the compressed MPS calculation can correctly identify the temporal shift, even if the raw cross-correlation amplitude is slightly lower than that of the dense, classical approach.

We quantify the approximation error systematically in~\cref{subfig:tfcc-error-vs-memory}. For each audio pair (i.e., the clean and the noisy, temporally shifted copy), we denote by $C_\mathrm{dense}$ the exact correlation function and by $C_\mathrm{MPS}$ the tensor network approximation. We measure the relative $\ell_2$ error as
\begin{equation}
    \epsilon_C = \frac{\norm{C_\mathrm{MPS} - C_\mathrm{dense}}_2}{\norm{C_\mathrm{dense}}_2},
\end{equation}
and we plot this as a function of the maximum allowed bond dimension, averaged over 100 randomly sampled LibriSpeech audio samples of length at least $2^{16}$. As expected, the error decreases monotonically as $\chi_{\max}$ is increased. At small bond dimension, the error is quite high, but for sufficiently high bond dimension, the error is quite small. This provides a direct accuracy-memory tradeoff that we would expect, and that we saw in~\cref{subsec:qi-audio-retrieval}.

For practical cross-correlation tasks, we do not need to accurately produce the complete correlation function with high numerical precision. As we saw in~\cref{fig:time-frequency-cross-correlation-spectrum}, the quantity we care about is the dominant peak:
\begin{equation}
    \widehat{\Delta\tau} = \arg\max_{\Delta\tau}{C[\Delta\tau]}.
\end{equation}
Thus, as long as we can identify this peak, the pointwise values can withstand an appreciable approximation error. We investigate this in~\cref{subfig:tfcc-success}, where we generate shifted pairs with a known displacement $\Delta\tau^\star$, add zero-mean Gaussian white noise with standard deviation $\eta \in \{0.01, 0.05, 0.1\}$, and define the shift-recovery probability as
\begin{equation}
    p_{\pm 1} = \Pr[\abs{\widehat{\Delta\tau} - \Delta\tau^\star} \leq 1],
\end{equation}
where we count the prediction as successful if it is within one time bin of the true result. This is analogous to the Recall@1 measure that we considered in~\cref{subsec:qi-audio-retrieval}. The results show a clear dependence on both the noise strength and the available bond dimension. For the lowest noise level, $\eta = 0.01$, the quantum-inspired approach recovers the correct shift with unit probability, but we see a gradual degradation in recovery for the same bond dimension as the noise increases. The dense baseline recovers all shifts at all noise levels considered. Thus, when the correlation peak is sharp and well-separated from the background, substantial MPS truncation can be tolerated, but if we have noisier signals, then we require a more accurate MPS representation.

\begin{figure}[tb]
    \centering
    \includegraphics[width=0.6\linewidth]{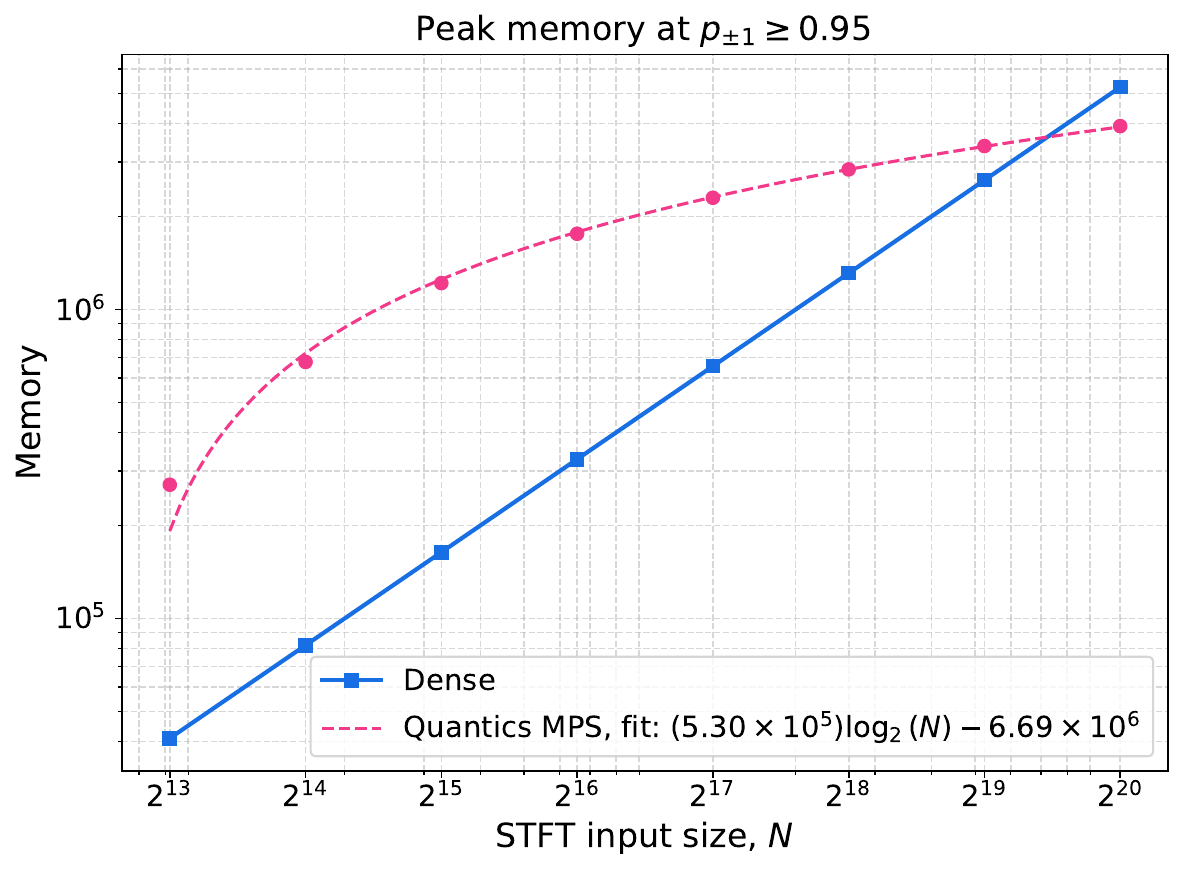}
    \caption{Memory (measured in the number of stored scalar entries) required to achieve success rate of $\geq 95\%$ in time shift identification task. Theoretical scaling: $\bigOh{\chi_{\min}^2\log{N}}$. Here, $\chi_{\min} = 8$ was the minimum bond dimension of the tested bond dimensions needed across 100 samples.}
    \label{fig:tfcc-resource-scaling}
\end{figure}

Finally, in~\cref{fig:tfcc-resource-scaling}, we investigate the memory needed to maintain a fixed task-level accuracy as the input size is increased. Thus, instead of fixing $\chi$ and allowing the accuracy to vary, we ask for the minimum bond dimension required to reach a threshold, such as $p_{\pm 1} \geq 0.95$. We do this analysis across 100 randomly sampled audio clips from the LibriSpeech dataset while increasing the STFT input size by taking longer and longer segments from each clip. Over the complete range of sizes investigated, we only require a bond dimension of $\chi = 8$ to maintain 95\% accuracy. As such, the size of the required MPS representation grows only through increasing the number of tensor sites: $n \sim \log{N}$, instead of through bond dimension. This produces the approximately logarithmic memory behavior that we see in the figure, in contrast with the linear growth of the dense, classical approach.

This result provides a more promising indication of an advantage in using these tensor network-based approaches, compared to the raw fidelity tasks in~\cref{subsec:qi-audio-retrieval}. There, we saw that a random projection can preserve the required inner products using a lot less memory compared to our MPS-based techniques because all we needed was a single similarity score. Here, in the cross-correlation task, the MPS representation preserves enough of the underlying time-frequency profile that the Fourier transform, elementwise product, inverse transform, and shift identification can all be performed in the same compressed format. Of course, there exist several classical alternatives including waveform cross-correlation and generalized cross-correlation methods such as GCC-PHAT~\cite{knapp1976generalized}. Our comparison therefore establishes the beneficial memory savings and comparatively good performance of MPS compression over the dense implementation, but it does not necessarily establish the superiority over specialized time-delay estimators. As such, a future, more comprehensive study into this task that considers all classical methods and further optimization of our MPS techniques is needed to firmly determine where tensor network approaches fit into the corpus of classical signal processing algorithms.

\subsection{Multi-step, quantum-inspired audio processing pipeline}\label{subsec:pipeline}
Thus far, we have alluded to the versatility of our MPS encoding of audio data; now, we perform a multi-step task demonstrating this versatility. In particular, we repeat the audio retrieval task from~\cref{subsec:qi-audio-retrieval}, where we ask which audio file in a database a noisy query audio clip corresponds to. Here, though, we first denoise the query audio clip, and then run the retrieval task. Effectively, we combine what we did in~\cref{subsec:qi-spectral-gate-denoising} and~\cref{subsec:qi-audio-retrieval} within one compressed representation.

Suppose again that we have a clean database of audio signals $\mathcal{D} = \curly*{x_1, \ldots, x_B}$ and a noisy query that is generated from one database item:
\begin{equation}
    y[t] = x_{j^\star}[t] + \eta[t],
\end{equation}
where $\eta$ is noise sampled according to some noise model. The task is again simply to compute $\widehat{j} = \arg\max_{i}{S(y,x_i)}$, where success means $\widehat{j} = j^\star$. Before we perform the identification task, we convert the database from storing clean waveforms to storing clean STFT magnitudes encoded as MPS,
\begin{equation}
    x_i[t] \to A[\omega,\tau] \coloneqq \abs{\mathrm{STFT}[x_i]} \to \ket{x_i}_\mathrm{MPS},
\end{equation}
using the quantics ordering considered in the preceding subsections. Then, for the noisy query, we similarly encode its STFT magnitude, applying the denoising gate, and then perform retrieval:
\begin{equation}
    y[t] \to A[\omega,\tau] \to \ket{a}_\mathrm{MPS} \to \mathcal{G}_\mathrm{denoise}\ket{a}_\mathrm{MPS} \to \ket{\Tilde{a}}_\mathrm{MPS} \to \mathrm{retrieval},
\end{equation}
where $\mathcal{G}_\mathrm{denoise}$ is the MPO encoding of the denoising spectral gate from~\cref{subsec:qi-spectral-gate-denoising} and $\ket{\Tilde{a}}_\mathrm{MPS}$ denotes the truncated and normalized output. The retrieval task is performed in the same way as in~\cref{subsec:qi-audio-retrieval}, where we measure
\begin{equation}
    S_i = \frac{\abs{\braket{x_i}{\Tilde{a}}}^2}{\braket{x_i}\braket{\Tilde{a}}}
\end{equation}
for each clean database signal. The predicted closest match is then $\widehat{j} = \arg\max_{i}{S_i}$. These overlaps and norms are evaluated by tensor contraction. Thus, the output from this task is a database index, and we do not need to apply an inverse STFT or reconstruct a full audio signal at the end. We note that initially we construct the STFT magnitude and spectral gain as dense arrays and then encode into the tensor network structure, after which all calculations are performed in a compressed format. This avoids reconstructing a dense, memory-intensive representation of the data in the middle of the pipeline.

\begin{figure}[tb]
    \centering
    \includegraphics[width=\linewidth]{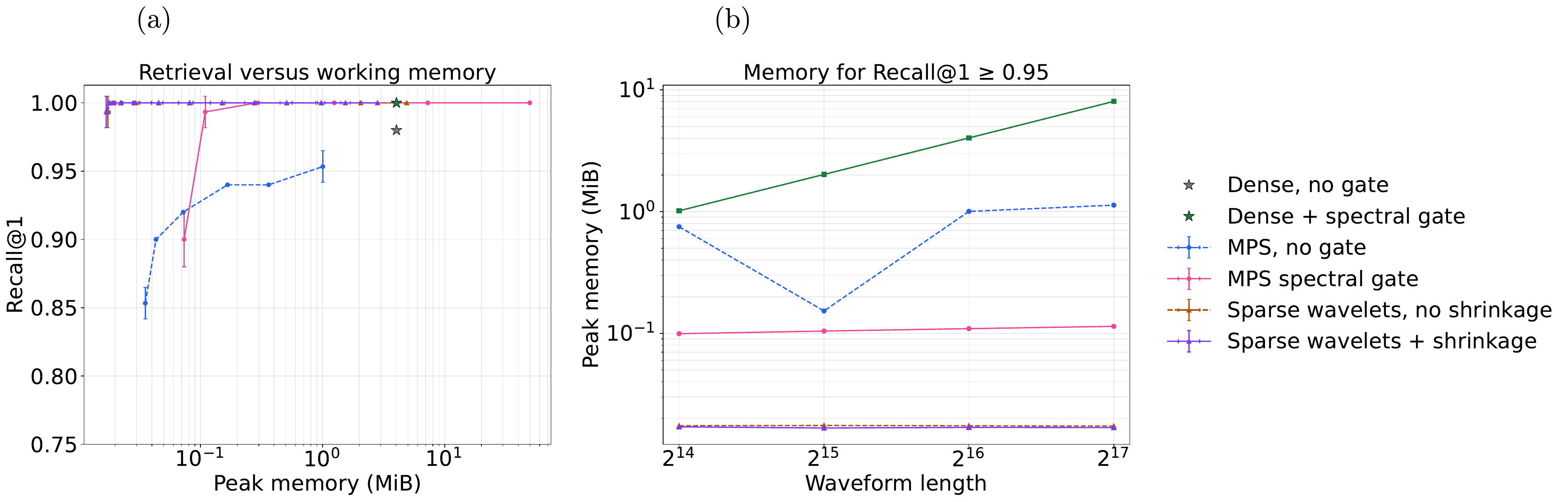}
    \caption{Denoising and audio retrieval pipeline using dense, MPS, and sparse-wavelet representations. Memory denotes the mean per-query peak memory during processing after initial encoding. (a) Achievable Recall@1 versus peak memory for waveforms of length $2^{16}$, varying the MPS bond dimension or number of retained wavelet coefficients. Vertical error bars denote one standard deviation away from the mean of Recall@1, where we average three different noise realizations per clip. (b) Mean peak memory required (measured in mebibytes (MiB), where $1 \text{ MiB} = 2^{20} \text{ bytes}$) to achieve Recall@1 accuracy of at least 95\% as a function of increasing waveform length. All analysis uses the same database of 50 clean LibriSpeech clips.}
    \label{fig:pipeline}
\end{figure}

We present numerical results for this experiment in~\cref{fig:pipeline}. Here, we compare six pipelines:
\begin{enumerate}
    \item Dense, exact classical audio retrieval without first denoising
    \item Dense, exact classical audio retrieval with denoising
    \item MPS audio retrieval without first denoising
    \item MPS audio retrieval with denoising.
    \item Sparse-wavelet audio retrieval without additional shrinkage.
    \item Sparse-wavelet audio retrieval with soft-threshold shrinkage.
\end{enumerate}
The wavelet~\cite{daubechies1988orthonormal,mallat1989theory} pipeline provides a classical comparison that also supports denoising and retrieval within one compressed representation, where we use a wavelet transform and retain the $k$ largest magnitude coefficients and their indices. Then, we apply a soft threshold to the retained coefficients~\cite{donoho1995de-noising}, which reduces the magnitudes of the retained detail coefficients and sets sufficiently small ones to zero. We then compare the resulting coefficients with those of the clean database clips using normalized squared inner products, which can be performed directly on the compressed coefficients without needing to reconstruct the waveform.

We take as our dataset $B = 50$ random audio clips from the LibriSpeech dataset~\cite{panayotov2015librispeech} that we have considered throughout this work, which we use to construct a clean database. Then, we choose a random element from this database, apply Gaussian white noise, and then send it through the pipeline, testing all six methods listed above. We include pipelines both with and without denoising to see the effectiveness of including this step to form a multi-step pipeline; given the versatility of our MPS encoding, this is only one such pipeline, and many other multi-step tasks can be conceived.

We consider two figures of merit. In panel (a) of~\cref{fig:pipeline}, we measure Recall@1 as a function of the memory required to store the data. For the dense methods, this memory is fixed, but for the MPS encodings, we tune the memory by changing the maximum bond dimension, and for the wavelet methods, we tune the memory through $k$, and then we convert the memory to bytes. As can be seen in the figure, while the dense approach achieves a high accuracy both with and without denoising, it requires substantially more memory to do so. The MPS pipeline with denoising reaches a comparable accuracy at a substantially smaller memory cost for suitable bond dimensions. Spectral gating thus improves the MPS retrieval accuracy over the tested bond dimensions, but the intermediate contractions become expensive at larger $\chi$. The sparse-wavelet pipelines achieve near-perfect retrieval with even lower memory, and the additional shrinkage step has little effect on the accuracy.

In panel (b) of~\cref{fig:pipeline}, we measure how the memory required to achieve a 95\% accuracy level changes as we allow the signal length to increase. Here, we consider the peak memory throughout the pipeline to encompass the various compressed data storage and operations we perform throughout. As expected, the dense classical approach (both with and without denoising) sees substantial growth in memory as the signal length is increased. For the MPS approaches, we find the minimum bond dimension that is required to allow us to achieve the 95\% accuracy threshold, and we see that, even as the signal length is increased, we require only a modest amount of memory for the MPS pipeline without denoising, where we see some fluctuation. For the MPS pipeline with denoising, though, we see almost a constant memory requirement, suggesting the denoising helps the minimum bond dimension remain the same. Both wavelet pipelines require even less memory and show little variation across the waveform lengths considered.

This task demonstrates the versatility of the MPS encoding of audio data that we have developed throughout this work. That is, we encode a noisy audio signal once into a compressed tensor network representation, and this representation can then be transformed and processed through various pipelines that we implement via native tensor network operations such as MPS truncation, application of an MPO, and inner product contraction. That is, we do not have to continually compress, decompress, recompress, etc. in order to achieve several tasks in a row. This gives us one encoding that can do several things. Schematically:
\begin{equation*}
    \text{audio} \to \text{STFT-MPS} \to
    \begin{cases}
        \text{denoising}\\
        \text{similarity/retrieval}\\
        \text{cross-correlation}\\
        \text{other MPS/MPO transformations}
    \end{cases}
\end{equation*}
The wavelet comparison shows that performing several calculations and manipulations within a compressed representation is also available to classical transform methods. Indeed, sparse wavelets give the most favorable measured memory–accuracy tradeoff for the particular retrieval experiment considered here. Nevertheless, MPS and sparse wavelet representations exploit different forms of structure, where MPS makes use of low ranks of the binary-index tensor and wavelets make use of sparsity in a chosen wavelet basis. These properties do not need to coincide; for example, sampled complex exponentials admit exact bond-dimension-one MPS representations~\cite{khoromskij2011quantics}, while the corresponding wavelet coefficient sparsity depends on the chosen basis. This motivates investigating signals and processing tasks for which the data and intermediate results retain small MPS ranks but require many wavelet coefficients at comparable accuracy. The results that we have presented in this paper establish the feasibility of successive operations within the compressed MPS representation, but they do not demonstrate an advantage over the wavelet baseline. We believe that this analysis opens up a new avenue for tensor network-based audio processing, where further optimization of relevant parameters could improve the methods we have introduced here and potentially demonstrate advantage over powerful, established techniques like wavelet analysis.

\section{Quantum-inspired video processing}\label{sec:quantum-inspired-video-processing}
We now consider video data, in analogy with how we considered audio data in the preceding section. To begin, we study the entanglement entropy of encoded video files, and we couple this with classical notions of the decay of the Fourier spectrum. This allows us to assess the potential of encoding video data using MPS. Then, we introduce one quantum-inspired video processing task, namely a spatiotemporal shift identification using a three-dimensional cross-correlation function, similar to the temporal shift identification task that we considered in~\cref{subsec:qi-temporal-shift-identification}.

\subsection{Entanglement entropy analysis}\label{subsec:video-entanglement-entropy}
We first study the entanglement entropy of video data that has been condensed from a 3D array down to a 1D MPS representation. The motivation for doing so is to find whether video data can admit a low bond-dimension representation under some meaningful one-dimensional ordering. We start with a video file, which is a tensor with shape (frames, height, width, channels), which we immediately convert to grayscale to get a 3D tensor (frames, height, width). Recall from~\cref{subsec:video-data-processing} that we denote the pixel intensity in frame $t$ at row $y$ and column $x$ by $V(t,y,x) \in \RR^{L \times H \times W}$.

We need to rewrite this 3D tensor as a 1D vector so that we can write it as an MPS, but we have a few options as to how we go from three dimensions to one. First, we resize it to make all three dimensions a power of two, specifically a $64 \times 64 \times 64$ cube. Thus, the total length of the linearized vector is $64^3 = 2^{18}$, which gives us an 18-qubit state after normalization. We consider two different linearization approaches: a spatial-first ordering and a temporal-first ordering. In the spatial-first ordering, we traverse each frame row-by-row before moving onto the next frame. On the other hand, in the temporal-first ordering, we traverse the intensity at the same pixel location across successive frames before moving onto the next pixel location. Thus, the spatial-first ordering preserves intra-frame spatial locality while the temporal-first ordering preserves inter-frame temporal locality.

\begin{figure}[tb]
    \centering
    \includegraphics[width=\linewidth]{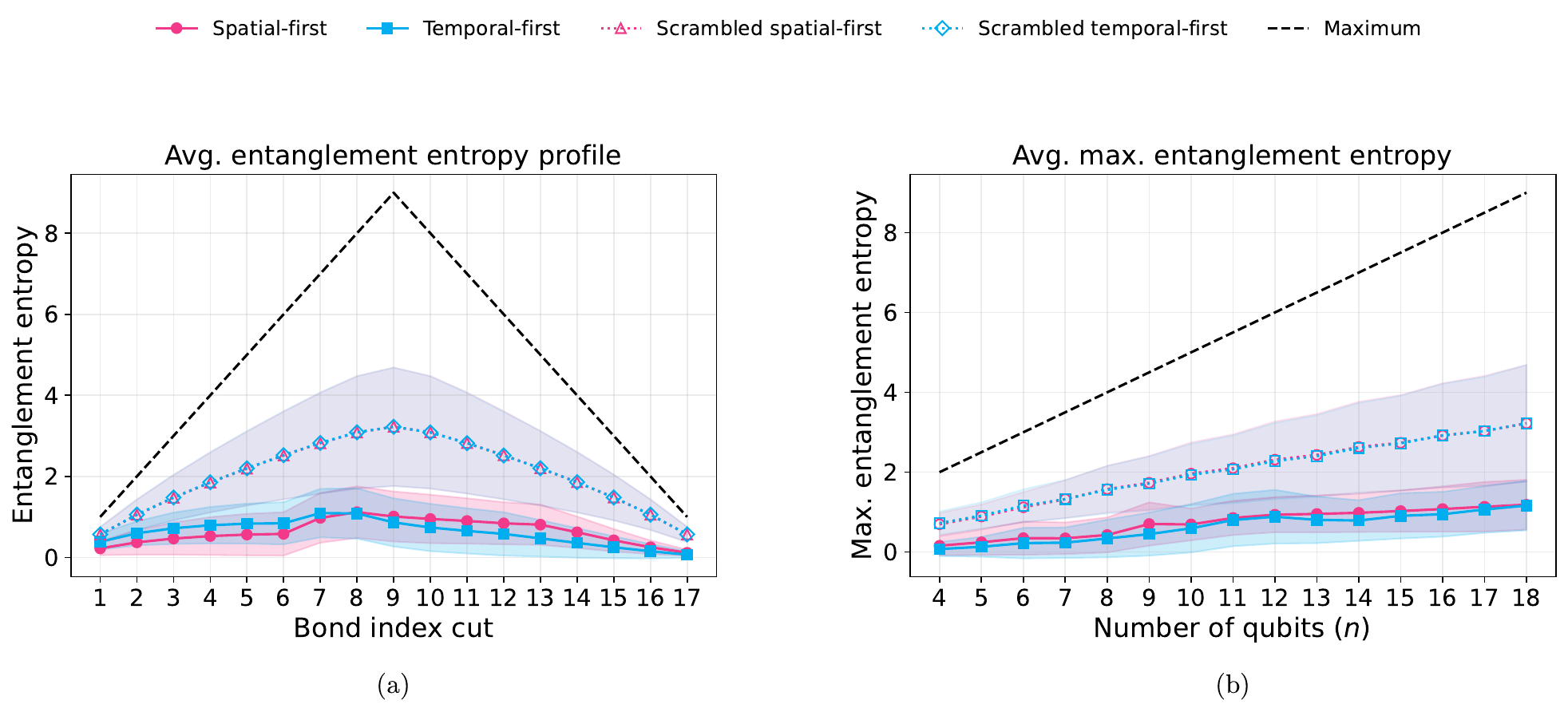}
    \caption{Entanglement entropy analysis of video data using two linearization techniques: spatial-first (pink) and temporal-first (blue). (a) Entanglement entropy as a function of the bond index cut, averaged across 100 different video files randomly sampled from the UCF101 dataset. (b) Maximum entanglement entropy from the entanglement entropy profile for different values of $n$ (number of qubits), averaged across the same 100 video files from the UCF101 dataset.}
    \label{fig:video-entropy-analysis}
\end{figure}

For each ordering, we calculate the entanglement entropy profile across all bond cuts. We present the results in panel (a) of~\cref{fig:video-entropy-analysis}, with shaded regions indicating one standard deviation away from the mean across 100 randomly sampled video files from the UCF101 dataset~\cite{soomro2012ucf101}. Both orderings give low entanglement entropies relative to the maximum possible values, with only modest differences between the two orderings. We also consider the effect of the organization of the video data on the entanglement entropy by scrambling the videos, where, after reshaping the video clips as mentioned above, we randomly permute the pixel intensities within each frame, independently for each frame, and then we repeat the analysis using both orderings. This preserves each frame's intensity distribution while disrupting spatial organization and, as expected, the scrambled videos show higher average entanglement entropies, indicating that the organization of the original videos does contribute to the low entanglement we observe.

Next, we study how the length of the video data affects the maximum entanglement entropy across all of the nontrivial bond cuts. Starting from the same $2^{18}$-length vector, we retain the first $2^n$ entries for $n = 4, 5, \ldots, 18$ and normalize the resulting vector. Then, for each value of $n$, we calculate the full entanglement entropy profile and take the maximum entanglement entropy across all cuts. We then average these maxima across the 100 video clips considered in the experiment, and we do so for both orderings and their scrambled counterparts; see panel(b) of~\cref{fig:video-entropy-analysis}. The original videos retain relatively low maximum entanglement entropies over the tested range, with both orderings showing more-or-less the same values for the entanglement entropy, while the scrambled videos show a markedly higher growth in the maximum entanglement entropy.

\subsection{Fourier spectrum decay of video data}\label{subsec:video-fourier-decay}
\begin{figure}[tb]
    \centering
    \subfloat[]{\includegraphics[width=0.5\textwidth]{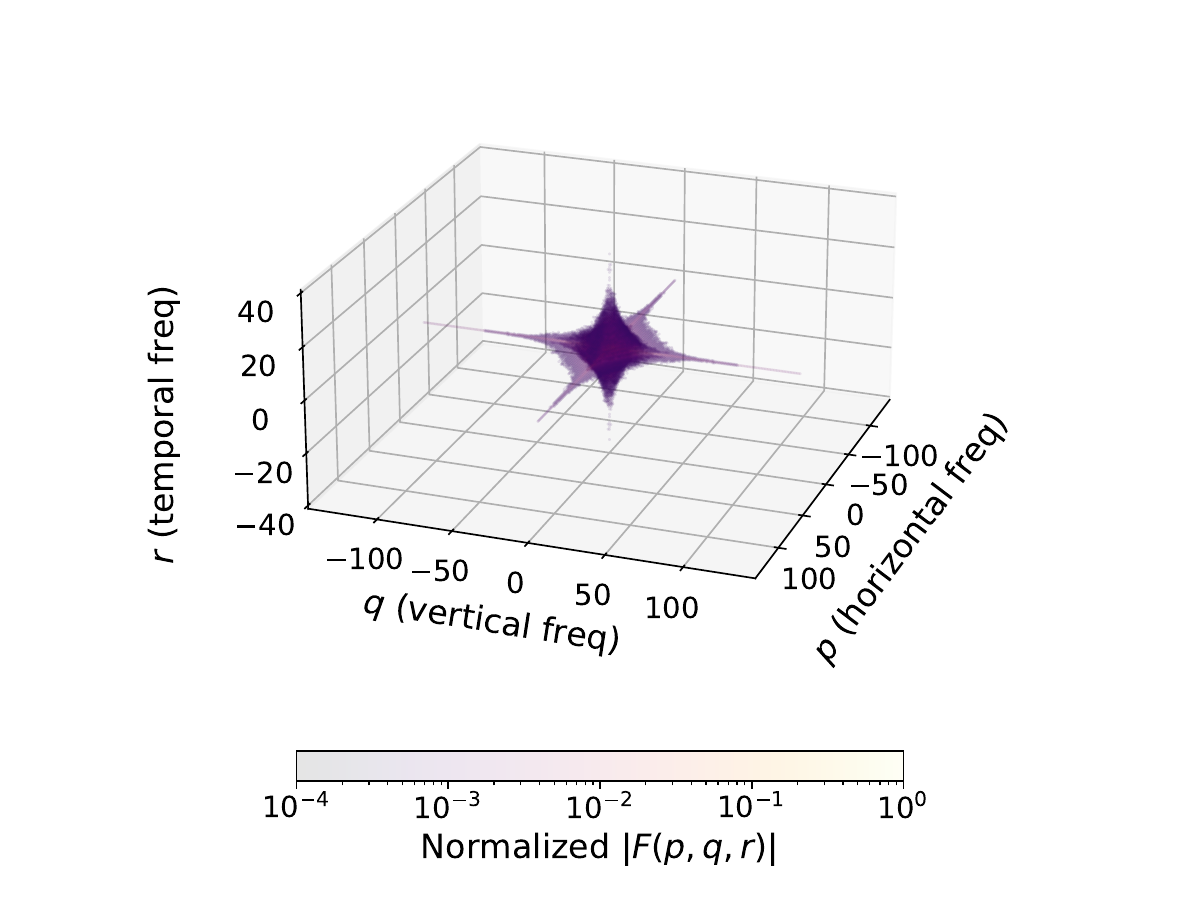}\label{fig:3d-fourier-spectrum}}
    \subfloat[]{\includegraphics[width=0.5\textwidth]{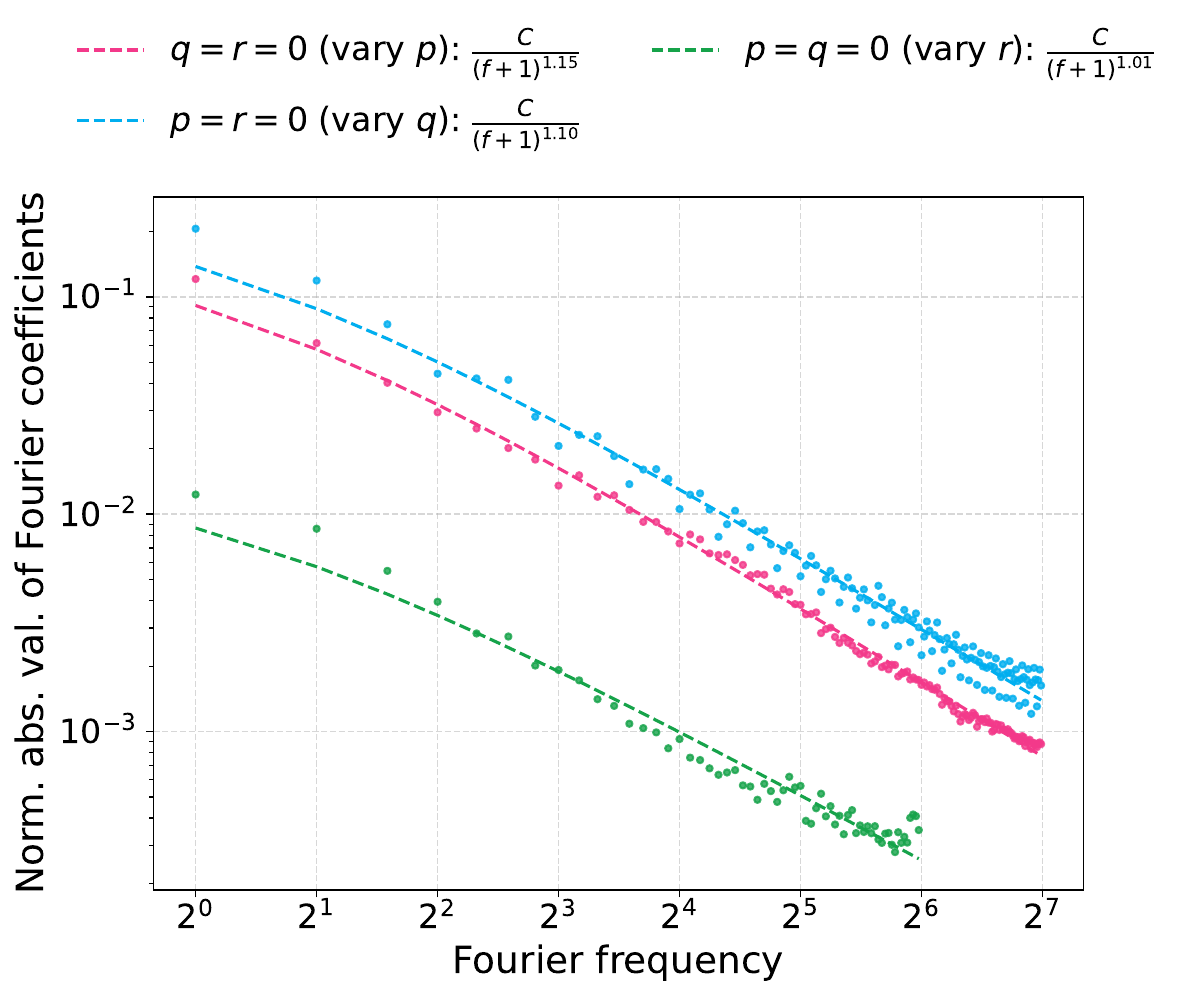}\label{fig:fourier-decay}}
    \caption{Fourier spectrum analysis of 100 videos from the UCF101 dataset~\cite{soomro2012ucf101}, using the first 128 frames of each video and resizing each grayscale frame to $256 \times 256$. Fourier magnitudes are normalized separately for each video and then averaged. (a) Averaged normalized magnitudes $\overline{S}(r,q,p)$, displaying coefficients at or above the 99.7\numth percentile for easy visualization. Colors indicate magnitude on a logarithmic scale. (b) Profiles along the horizontal, vertical, and temporal frequency axes through the origin. Dashed curves show fits to $C/(f+1)^\alpha$, where $f = 1, \ldots, 63$ for the temporal profile and $f = 1, \ldots, 127$ for the spatial profile.}
    \label{fig:fourier-analysis}
\end{figure}

We now investigate the decay of the three-dimensional (3D) Fourier spectrum of video data. Here, we follow the analysis done in Ref.~\cite{jobst2024efficient} for images and extend the numerical analysis to video data. This provides a complementary characterization of the structure of the data that we investigated in the previous subsection, motivated by the connection between sufficiently rapid Fourier decay and efficient MPS approximation established for images in Ref.~\cite{jobst2024efficient}. Again, we denote the grayscale video as a real-valued tensor by
\begin{equation}
    V(t,y,x),\quad t = 0, \ldots, L-1,\ y = 0, \ldots, H-1,\ x = 0, \ldots, W-1.
\end{equation}
In this analysis, we consider 100 randomly selected videos from the UCF101 dataset~\cite{soomro2012ucf101}, restricting to videos containing at least 128 frames. For each video, we retain the first $L = 128$ frames, convert them to grayscale, and resize each frame to $H = W = 256$ using bilinear interpolation, which is done using a function included with the \texttt{NumPy} Python package. We then calculate the 3D discrete Fourier transform as
\begin{equation}
    F(r,q,p) = \defsum{t=0}{L-1}{\defsum{y=0}{H-1}{\defsum{x=0}{W-1}{V(t,y,x)e^{-2\pi i(\frac{rt}{L} + \frac{qy}{H} + \frac{px}{W})}}}},\label{eqn:3d-discrete-fourier-transform-video}
\end{equation}
where $p$, $q$, and $r$ denote the horizontal, vertical, and temporal Fourier mode indices, respectively. For visualization, we arrange the frequency indices so that zero frequency lies at the center of each axis. We take the magnitude of each Fourier coefficient and normalize by the largest magnitude within each video to obtain
\begin{equation}
    S(r,q,p) = \frac{\abs{F(r,q,p)}}{\max_{r',q',p'}{\abs{F(r',q',p')}}} = \frac{\abs{F(r,q,p)}}{\abs{F(0,0,0)}}
\end{equation}
Since the grayscale intensities are nonnegative, the zero-frequency coefficient has the largest magnitude, so this normalization measures the coefficients relative to the zero-frequency component. We then average the normalized magnitudes across the 100 videos:
\begin{equation}
    \overline{S}(r,q,p) = \frac{1}{100}\defsum{i=1}{100}{S_i(r,q,p)}.
\end{equation}
We plot these results in~\cref{fig:3d-fourier-spectrum}, displaying only coefficients at or above the 99.7\numth percentile of $\overline{S}$ to make the dominant structure visible. In~\cref{fig:fourier-decay}, we examine the decay along the three frequency axes through the origin: $\overline{S}(0,0,p)$, $\overline{S}(0,q,0)$, and $\overline{S}(r,0,0)$, where for each axis, we average the magnitudes at positive and negative frequencies of equal absolute value and plot the resulting profile against the positive Fourier mode index $f$. We fit each profile to a curve
\begin{equation}
    \frac{C}{(f+1)^\alpha},
\end{equation}
where $C$ and $\alpha$ are fitted separately for each axis using regression in logarithmic coordinates. Here, the fitted exponents are $\alpha_p = 1.15$, $\alpha_q = 1.10$, and $\alpha_r = 1.01$, indicating an approximately algebraic decrease along the three axes over the sampled frequencies. These values are also comparable to those found in the analyses of Ref.~\cite{jobst2024efficient} for image data. The observed decay complements the entanglement analysis that we did in the previous subsection and suggests that MPS hold potential for well-approximating video data.

\subsection{Quantum-inspired video processing}\label{subsec:quantum-inspired-video-processing}
Now that we have established that video data admit low-entanglement representations in a similar way that we saw for audio data, we consider a quantum-inspired video processing task. We focus on \emph{spatiotemporal shift identification}~\cite{turin1960introduction}, which is effectively a three-dimensional version of the temporal shift identification task that we did for audio data in~\cref{subsec:qi-temporal-shift-identification}. The goal is to determine the relative displacement between two video samples in both space and time in the presence of noise.

\begin{figure}[tb]
    \centering
    \includegraphics[width=\linewidth]{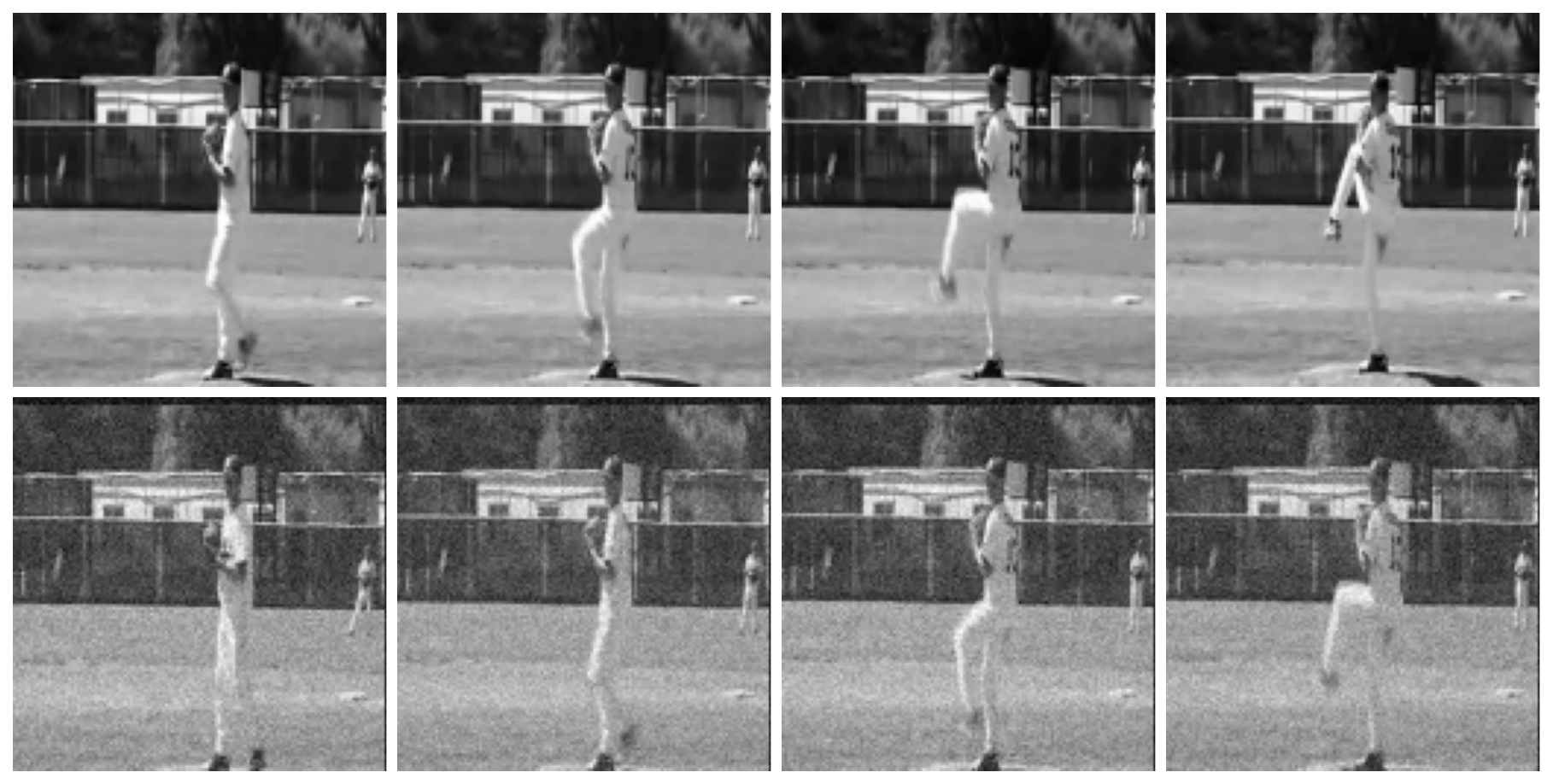}
    \caption{Representative frames illustrating the time and space offsets, where the top row contains four frames from the clean reference video and the bottom row contains shifted frames from the same video. Video is taken from the UCF101 dataset.}
    \label{fig:representative-frames-grid}
\end{figure}

We start with a reference video $R(t,y,x) \in \RR^{L \times H \times W}$ and a query video $Q(t,y,x) \in \RR^{L \times H \times W}$ that contains roughly the same spatiotemporal signal as the reference video, but has been corrupted by noise and is shifted in both time and space by a small amount. In our numerical experiments, we produce such a video as
\begin{equation}
    Q(t,y,x) = R(t - \tau_0, y - \Delta y_0, x - \Delta x_0) + \eta(t,y,x),
\end{equation}
where $(\tau_0, \Delta y_0, \Delta x_0)$ is an unknown spatiotemporal offset and where $\eta$ is additive uniform white noise. We visualize an example of such shifts in~\cref{fig:representative-frames-grid}, where frames from the clean reference video are on the top row and shifted, noisy frames from the query video are on the bottom row. The goal is to determine the displacement $(\tau_0, \Delta y_0, \Delta x_0)$, where we approach the problem in a similar way as we did for the audio task, namely by calculating the three-dimensional cross-correlation:
\begin{equation}
    C(\tau, \Delta y, \Delta x) = \defsum{t,y,x}{}{R(t,y,x)Q(t + \tau, y+ \Delta y, x + \Delta x)}.
\end{equation}
If the query video is a shifted copy of the reference video, then the cross-correlation should peak near the true displacement such that
\begin{equation}
    (\tau^\star, \Delta y^\star, \Delta x ^\star) = \arg\max_{\tau,\Delta y,\Delta x}{C(\tau, \Delta y, \Delta x)}.
\end{equation}
Again, directly computing all possible displacements would be computationally expensive, so we make use of the Fourier correlation theorem. Let $\Tilde{R} = \mathcal{F}[R]$ and $\Tilde{Q} = \mathcal{F}[Q]$ denote the three-dimensional Fourier transforms of $R$ and $Q$, respectively. Then, the correlation can be calculated as~\cite{lewis1995fast}
\begin{equation}
    C = \mathcal{F}^{-1}\bracks*{\overline{\Tilde{R}} \odot \Tilde Q},
\end{equation}
where $\odot$ denotes elementwise multiplication and the overline denotes complex conjugation. For $N = LWH$ pixel intensities, evaluating this takes time $\bigOh{N\log{N}}$ and space $\bigOh{N}$ using the fast Fourier transform (FFT)~\cite{cooley1965algorithm}.

Before applying above machinery to identify the shift, we subtract the global mean intensity from each video, normalize each tensor by its Euclidean norm. We then zero-pad both arrays from $L \times H \times W$ to $2L \times 2H \times 2W$. These dimensions exceed the minimum sizes $2L-1$, $2H-1$, and $2W-1$ needed to compute the full linear cross-correlation without wraparound along any axis, while retaining power-of-two FFT sizes.

\begin{figure}[tb]
    \centering
    \subfloat[]{\includegraphics[scale=0.55]{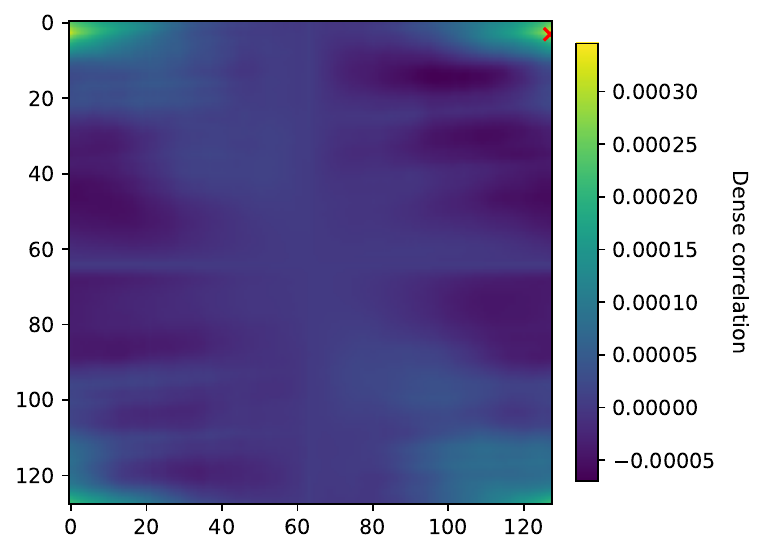}}
    \hfill
    \subfloat[]{\includegraphics[scale=0.55]{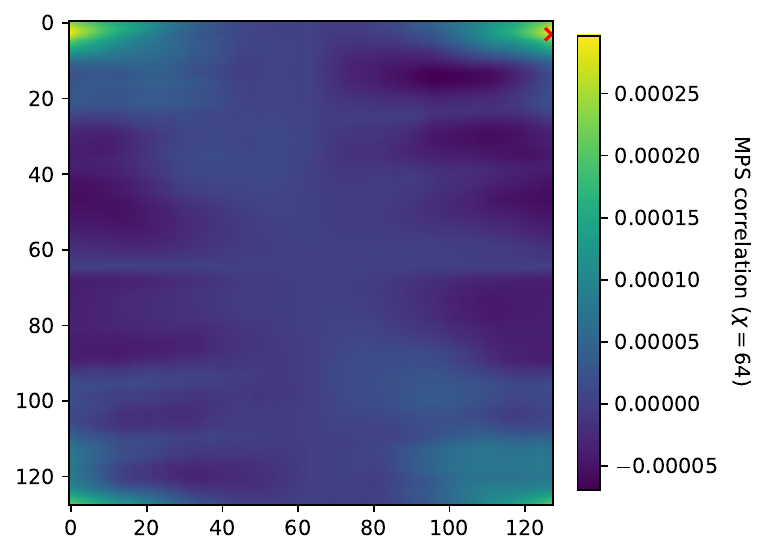}}
    \hfill
    \subfloat[]{\includegraphics[scale=0.6]{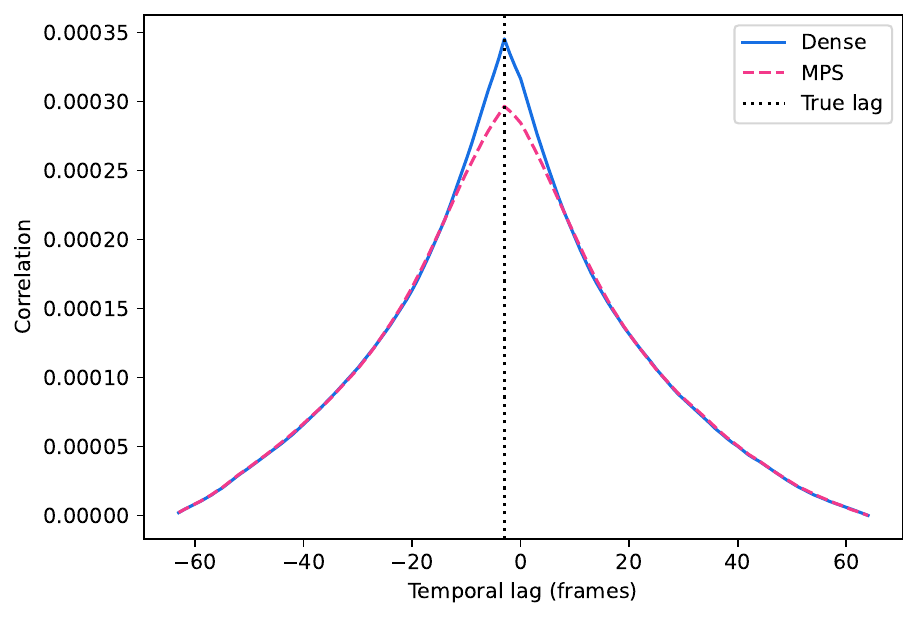}}
    \caption{Dense FFT and MPS-based spatiotemporal shift identification for a representative UCF101 video pair with $L = H = W = 64$, expected SNR of $5\,\mathrm{dB}$, and maximum MPS bond dimension $\chi = 64$. Spatial correlation slices from (a) the dense FFT and (b) the MPS calculation, evaluated at each method’s recovered temporal lag. Red crosses mark the identified spatial peaks. (c) Temporal line cuts at the dense peak’s spatial coordinates; the dotted line marks the imposed temporal lag. Both methods recover $(\tau_0, \Delta y_0, \Delta x_0) = (-3, 3, -1)$, despite differences in peak amplitude.}
    \label{fig:representative-peaks}
\end{figure}

We then do the same analysis, but using the tensor network techniques that we have built up throughout this work. Here, we take $L = 2^{n_t}$, $H = 2^{n_y}$, and $W = 2^{n_x}$, and so we reshape the video tensor into a tensor with
\begin{equation}
    n = n_t + n_y + n_x = \bigOh{\log_2(LWH)}
\end{equation}
binary indices, which we represent as an MPS with local physical dimension $d = 2$~\cite{oseledets2011tensor-train}. The initial dense-to-MPS encoding is performed using sequential singular value decompositions, after which we truncate the bond dimension to some maximum value $\chi$. As usual, $\chi$ then acts as the compression parameter. For an MPS with $n$ binary sites and bond dimension $\chi$, the number of stored elements scales as $\bigOh{n\chi^2} = \bigOh{\chi^2\log{N}}$, rather than the dense classical approach, which requires $\bigOh{N}$ memory~\cite{khoromskij2011quantics}. Thus, compression is a question of how $\chi$ scales as a function of $N$.

For the MPS calculation, we evaluate the cross-correlation directly using shift MPOs. Let $S_{\tau,\Delta y, \Delta x}$ act on a video by evaluating it at $(t+\tau, y+\Delta y, x+\Delta x)$. If $\ket{R_\chi}$ and $\ket{Q_\chi}$ denote the MPS approximation of the reference and query videos, respectively, then we calculate
\begin{equation}
    C_\chi(\tau, \Delta y, \Delta x) = \mel{R_\chi}{S_{\tau,\Delta y,\Delta x}}{Q_\chi} \approx C(\tau,\Delta y,\Delta x).
\end{equation}
Each one-dimensional shift admits an exact MPO representation with bond dimension at most two, where the auxiliary index records the carry in binary addition and the boundary conditions enforce the zero filling. We contract these operators with the input MPS, reuse partial contractions across candidate displacements, and retain the largest correlation value and its displacement. Thus, we search over the full shift domain without storing a dense spectrum. Note also that only the input encodings are truncated, where subsequent contractions introduce no additional truncation error.

We test this approach numerically using 20 randomly sampled videos from the UCF101 dataset~\cite{soomro2012ucf101}. In~\cref{fig:representative-peaks}, we first compare the dense FFT and MPS-based correlations for a single representative video pair with $L = H = W = 64$ and additive white noise at an expected SNR of $5\,\mathrm{dB}$. We then pad with zeros to prevent wraparound, yielding a new size 128 for each coordinate. Representative correlations and a temporal line cut through the peak are presented in~\cref{fig:representative-peaks}. Here, we present both the dense FFT calculation and the result from the MPS pipeline with a maximum bond dimension of $\chi = 64$, where we label the identified peak with a red "$\times$" in the top right corner. As we can see, both methods identify the same (and correct) displacement, which here was $(\tau_0, \Delta y_0, \Delta x_0) = (-3,3,1)$. We can see in the temporal peak in the third panel that the actual correlation value does not matter, as long as the relative peak is found; here, both the dense and MPS approaches find the same (again, correct) peak.

\begin{figure}[tb]
    \centering
    \subfloat[]{\includegraphics[width=0.5\textwidth]{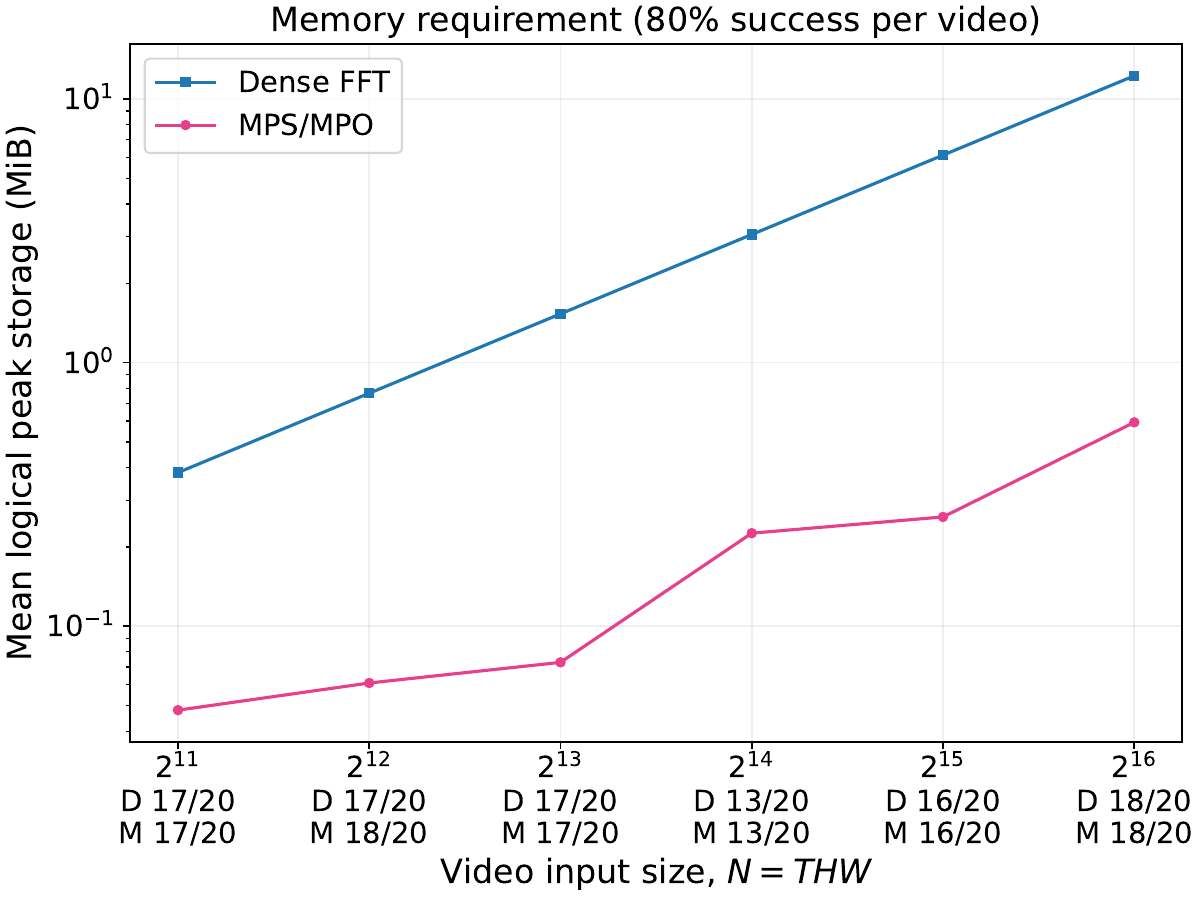}\label{subfig:spatiotemporal-shift-memory}}
    \hfill
    \subfloat[]{\includegraphics[width=0.5\textwidth]{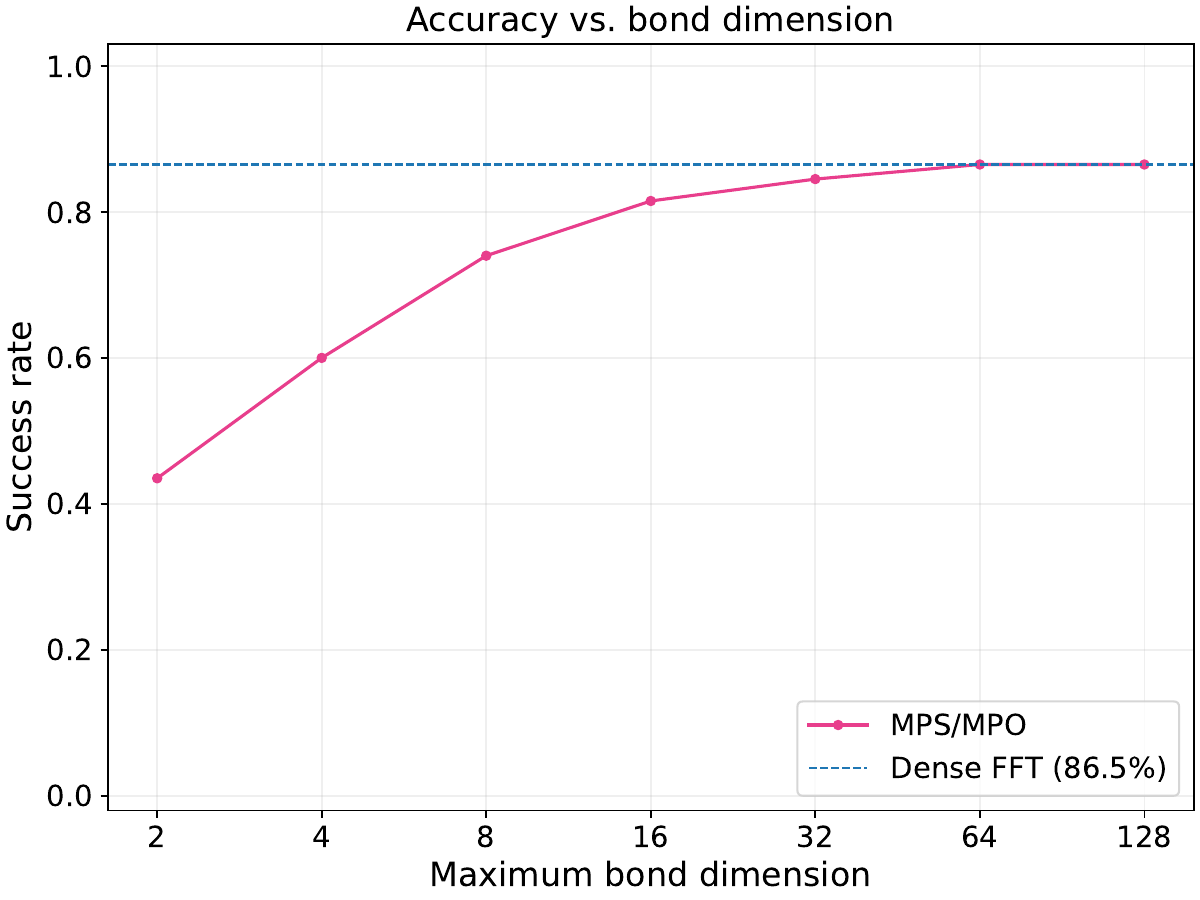}\label{subfig:spatiotemporal-shift-accuracy}}
    \caption{Accuracy-memory tradeoff for MPS-based spatiotemporal shift identification. (a) Mean peak storage vs. input size $N = LWH$, where $H = W = 32$. For each video and input size, the MPS calculation uses the smallest tested bond dimension achieving at least 80\% empirical success. Memory is averaged over all ten queries for each qualifying video and then over qualifying videos. The dense baseline uses the same success criterion. Counts labeled D and M indicate the number of qualifying videos for the dense and MPS methods, respectively. (b) Empirical success rate over all 200 queries at $L = H = W = 32$, as a function of the maximum MPS bond dimension. Success requires all three recovered displacement components to lie within one bin of the imposed values, and the dashed line shows the dense FFT success rate of $86.5\%$}
    \label{fig:success-memory}
\end{figure}

Finally, in~\cref{fig:success-memory}, we quantify the memory and accuracy required to perform this task. We first randomly sample 20 videos from the UCF101 dataset~\cite{soomro2012ucf101} and convert them to grayscale. In~\cref{subfig:spatiotemporal-shift-memory}, we look at the memory required by the dense and MPS calculations as the input size $N = LWH$ of the video is increased. We fix the size of each frame to be $32 \times 32$ and increase the number of retained frames $L$. For each video and input size, we increase $\chi$ through $\curly*{2, 4, 8, 16, 32, 64, 128}$ and select the smallest value that successfully identifies the displacement in at least $80\%$ of the queries. We then average the measured peak storage over those ten queries and then average these values over the videos that meet the target. The dense baseline is subject to the same success analysis. The counts beneath each input size denote how many of the 20 videos meet the target for each method. In the figure, we can see that the MPS method uses less memory than the dense baseline, suggesting that the MPS approach can achieve comparable performance while using less memory.

In~\cref{subfig:spatiotemporal-shift-accuracy}, we fix $L = H = W = 32$ and plot the shift-identification success rate across all 200 queries (10 queries across 20 videos) as a function of the maximum MPS bond dimension. The success rate generally increases with $\chi$, approaching the dense FFT success rate of 86.5\% at the largest tested bond dimensions. Taken together, these results provide a proof of principle for spatiotemporal shift identification using compressed video representations, with lower measured logical peak storage than the dense FFT baseline and comparable displacement-recovery accuracy. This complements the entanglement analysis in~\cref{subsec:video-entanglement-entropy} by showing that the observed compressibility can support a practical video processing task without constructing the full dense correlation function.

Relevant classical alternatives include three-dimensional wavelet video compression~\cite{kim2000low} and wavelet-based registration, including methods that operate directly on sparse transform coefficients~\cite{stone1999translation,aydin2017in-band}. Our results establish a reduction in the measured logical peak storage relative to the dense FFT baseline, not an advantage over these compressed alternatives. A possible advantage of the MPS approach arises when the video arrays admit small tensor ranks and translations can be evaluated through compact MPOs, and when accurate alignment requires many coefficients in a chosen wavelet basis. Whether this yields a favorable memory–accuracy tradeoff for realistic video alignment we leave to future work.

\section{Implications for data-loading}\label{sec:data-loading-implications}
We conclude the analysis and results part of our paper with some brief comments on the implications of our results on the data-loading problem, which we mentioned briefly in~\cref{sec:intro}. Let $N$ denote the size of the padded classical representation and $m = \log_2{N}$ be the number of qubits required for direct amplitude encoding. An MPS with maximum bond dimension $\chi$ can be prepared sequentially using a bond register of $q = \ceil*{\log_2{\chi}}$ auxiliary qubits~\cite{schon2005sequential}. Each step acts on this register and one physical qubit, and if we decompose these operations into elementary gates, we obtain a preparation cost of
\begin{equation}
    G_\mathrm{MPS} = \bigOh{m4^q} = \bigOh{\chi^2\log_2{N}}
\end{equation}
gates. This prepares the compressed MPS exactly, where the approximation error relative to the original data is determined by the preceding MPS truncation. Such constructions have been used for loading classical image data~\cite{jobst2024efficient}. In comparison, generic exact amplitude encoding requires $\Theta(N)$ elementary gates~\cite{plesch2011quantum-state}. If the bond dimension required at a desired accuracy is constant as the data size increases, the quantum preparation cost grows only logarithmically with $N$; a bond dimension growing polylogarithmically with $N$ likewise gives a polylogarithmic preparation cost. The low entanglement that we observed in~\cref{subsec:audio-entanglement,subsec:video-entanglement-entropy} motivates the above reduction in gate complexity. We observed that encoding the STFT of audio data into MPS yields states that have much lower entropy than the states that we get when encoding the amplitudes directly, and we also observed comparably low entanglement entropy of video data encoded into MPS.

For a concrete resource estimate, we consider the audio shift-identification experiment, which retains at least $95\%$ task accuracy with $\chi = 8$ up to $N = 2^{20}$. Sequential preparation then involves at most twenty four-qubit unitaries. Using a standard decomposition requiring at most 100 \textsc{cnot} gates per such unitary gives at most 2,000 \textsc{cnot}s, compared with approximately $10^6$ for a generic exact preparation circuit~\cite{plesch2011quantum-state}. For the $64^3 = 2^{18}$ video representation, if $\chi = 16$ suffices at the desired accuracy, the corresponding construction uses at most $18 \times 444 = 7,992$ \textsc{cnot}s, compared with approximately $2.5 \times 10^5$ for generic exact preparation. These estimates demonstrate substantial gate cost savings, highlighting the promise of tensor network-based techniques for audio and video data. The costs count ideal single-qubit rotations and \textsc{cnot}s, given an already constructed MPS; classical preprocessing remains part of the overall data-loading workflow.

The gate counts above are based on a general sequential preparation scheme and need not be optimal. More specialized constructions, such as the parallel-sequential circuits of Ref.~\cite{wei2025state}, may reduce the gate count for suitable MPS, while renormalization-group-based methods can substantially reduce circuit depth~\cite{malz2023preparation,scheer2025renormalization}. Applying these approaches to our multimedia encodings could yield further resource savings, provided that they achieve the required approximation accuracy.

Finally, we comment on the question of the need for loading the data into a quantum state and the subsequent quantum computation on the encoded data. The same low bond dimension that admits an efficient quantum state preparation also provides a compact classical representation that allows for the efficient tensor network operations we have utilized throughout this work. Indeed, a polynomial-sized circuit whose intermediate states retain MPS bond dimensions that are polynomial in the number of qubits can be simulated efficiently~\cite{vidal2003efficient}, but a low bond dimension of the input does not constrain the entanglement generated by downstream quantum operations. Thus, an efficiently preparable input does not necessarily imply an efficiently simulable computation on a classical computer. Our results therefore establish reduced state preparation costs, and we leave to future work identifying downstream quantum tasks that offer an advantage over classical methods exploiting the compressed representation.

\section{Discussion}\label{sec:discussion}
In this paper, we explored the use of tensor network techniques like matrix product states and matrix product operators on audio and video data. For each data type, we proposed MPS encodings, assessed the entanglement entropy of the resulting representations, and demonstrated several useful quantum-inspired data processing tasks. Our results suggest that tensor network representations can reduce memory requirements relative to the dense baselines considered while maintaining comparable task accuracy, however other compressed representations show more favorable tradeoffs in some of our experiments. For example, random projections outperform our MPS encodings for audio retrieval and sparse wavelets achieve the best measured memory-accuracy tradeoff for the denoising and retrieval combined pipeline. Nevertheless, our MPS encodings are still competitive with these specialized classical techniques. These results establish both the potential and the limitations of the MPS approach.

Thus, a central contribution of our work is the demonstration that an MPS representation of audio or video data can support a diverse array of downstream processing operations, all while the represented data and operations remain compressed. The denoising and retrieval pipeline in particular illustrates how these operations can be combined within a common tensor network framework. The usefulness of this approach depends on both the compressibility of the input and the bond dimensions required during subsequent processing.

We emphasize that our tensor network-based approaches are not the only way to retain a degree of versatility for the processing of audio and video data. Other representations, such as Fourier transforming the data and retaining only a small subset of frequencies or wavelet expansions and principal component analysis (PCA), can also support several downstream processing tasks. These methods exploit different, potentially overlapping structures. Truncated Fourier and wavelet expansions are effective when a relatively small number of coefficients capture enough of the signal, while PCA exploits concentration near a low-dimensional linear subspace. On the other hand, our MPS techniques make use of data that is low-entanglement. Thus, our work serves as another tool in the toolkit of multimedia processing, where, under the right conditions, it may be advantageous to make use of our tensor network techniques. The most suitable representation ultimately depends on both the structure of the data and the operations that one wishes to perform.

We identify several directions for future work. First, throughout the various quantum-inspired tasks that we considered, we used simple noise models, such as uniform and Gaussian white noise. More realistic experiments could consider other types of noise, such as colored noise (brown, pink etc.) or modeled environmental noise (domestic, office, street, forest, etc.). We also only considered a few well-known datasets primarily for proof-of-principle demonstrations, so future work could consider a more comprehensive, systematic, and large-scale analysis encompassing more diverse audio and video datasets. A further direction is joint audio–video processing (i.e., multimedia processing), where correlations between audio and visual data are incorporated into a single representation. It would be interesting to determine whether such joint encodings can improve compression or the accuracy of downstream tasks. Throughout our work, we also absorbed much of the cost of writing the data into MPS form; future work could analyze this step more closely, making use of techniques like tensor cross-interpolation to perform this step as efficiently as possible.

Placing our tensor network techniques---and any extensions of them---within the greater corpus of signal processing techniques would also be an interesting, though demanding, undertaking, where it would be useful to understand under exactly which conditions we expect our techniques to outperform other classical techniques and which classical techniques outperform ours. Furthermore, we only considered one-dimensional tensor network encodings in this work. It would be of great interest to assess the utility of representations with other geometries, such as projected entangled pair states (PEPS) and tree tensor networks. Such representations may capture different spatial, temporal, or multiscale structures, but their benefit must also be compared to the cost and accuracy of the contractions needed for processing. We hope that our work spurs further research into the adoption of tensor network techniques in the processing of both multimedia data and other classes of classical data.

\begin{acknowledgments}
    D.J.S.~acknowledges support from a graduate research fellowship from the Joint Quantum Institute (JQI) at the University of Maryland, College Park. D.J.S., Z.Y.W., and A.V.G.~acknowledge support from the U.S.~Department of Energy, Office of Science, Accelerated Research in Quantum Computing, Fundamental Algorithmic Research toward Quantum Utility (FAR-Qu). D.J.S., Z.Y.W., and A.V.G.~were also supported in part by the DoE ASCR Quantum Testbed Pathfinder program (award No.~DE-SC0024220), NSF STAQ program, NSF RQS (award No.~2553574), ONR MURI, AFOSR MURI, ARL (W911NF-24-2-0107), and NQVL:QSTD:Design:FTL. D.J.S., Z.Y.W., and A.V.G.~also acknowledge support from the U.S.~Department of Energy, Office of Science, National Quantum Information Science Research Centers, Quantum Systems Accelerator (award No.~DE-SCL0000121).

    \paragraph{Statement on AI usage.} This project was conceived of and progress was made before the widespread adoption of AI tools such as large language models (LLMs) in research, but was since pushed to completion with the assistance of LLMs, including Google's Gemini 3 models for coding assistance and OpenAI's ChatGPT 5.4--6.0 for literature searches, proof ideas, and proofreading and checking of mathematical correctness and consistency. All authors have checked the correctness of the results and have read over the manuscript, and all authors assume full responsibility for the statements and claims made in the paper.
\end{acknowledgments}

\printbibliography
\end{document}